\documentclass[aps,prx,onecolumn,10pt,superscriptaddress,nofootinbib,amsmath,amssymb]{revtex4-2}
\usepackage{graphicx}
\usepackage[T1]{fontenc}
\usepackage{xcolor,verbatim,upquote,needspace,accsupp}
\usepackage{iftex,newunicodechar}
\newcommand{\leanmath}[2]{\newunicodechar{#1}{\ensuremath{#2}}}
\leanmath{α}{\alpha}     \leanmath{β}{\beta}       \leanmath{γ}{\gamma}
\leanmath{δ}{\delta}     \leanmath{ε}{\varepsilon} \leanmath{η}{\eta}
\leanmath{θ}{\theta}     \leanmath{κ}{\kappa}      \leanmath{λ}{\lambda}
\leanmath{μ}{\mu}        \leanmath{ν}{\nu}         \leanmath{ξ}{\xi}
\leanmath{π}{\pi}        \leanmath{ρ}{\rho}        \leanmath{σ}{\sigma}
\leanmath{τ}{\tau}       \leanmath{φ}{\varphi}     \leanmath{ψ}{\psi}
\leanmath{ω}{\omega}     \leanmath{Γ}{\Gamma}      \leanmath{Φ}{\Phi}
\leanmath{Ω}{\Omega}     \leanmath{ℓ}{\ell}        \leanmath{𝓝}{\mathcal N}
\leanmath{ℕ}{\mathbb N}  \leanmath{ℤ}{\mathbb Z}   \leanmath{ℚ}{\mathbb Q}
\leanmath{ℝ}{\mathbb R}  \leanmath{ℂ}{\mathbb C}   \leanmath{𝔼}{\mathbb E}
\leanmath{∀}{\forall}    \leanmath{∃}{\exists}     \leanmath{∈}{\in}
\leanmath{∉}{\notin}     \leanmath{⊂}{\subset}     \leanmath{∪}{\cup}
\leanmath{∧}{\wedge}     \leanmath{∨}{\vee}        \leanmath{⊤}{\top}
\leanmath{≤}{\leq}       \leanmath{≥}{\geq}        \leanmath{≠}{\neq}
\leanmath{≈}{\approx}    \leanmath{−}{-}           \leanmath{∞}{\infty}
\leanmath{↔}{\leftrightarrow}
\leanmath{↪}{\hookrightarrow} \leanmath{⇔}{\Leftrightarrow}
\leanmath{⌈}{\lceil}     \leanmath{⌉}{\rceil}
\leanmath{∑}{\sum}       \leanmath{∏}{\prod}       \leanmath{∫}{\int}
\leanmath{∂}{\partial}   \leanmath{⨆}{\bigsqcup}   \leanmath{⨅}{\bigsqcap}
\leanmath{∘}{\circ}      \leanmath{⊗}{\otimes}     \leanmath{⋯}{\cdots}
\leanmath{₀}{{}_0}       \leanmath{₁}{{}_1}        \leanmath{₃}{{}_3}
\leanmath{₄}{{}_4}       \leanmath{ᵢ}{{}_i}        \leanmath{ⱼ}{{}_j}
\leanmath{ᵐ}{{}^m}       \leanmath{ᵃ}{{}^a}        \leanmath{ᵇ}{{}^b}
\leanmath{ʲ}{{}^j}       \leanmath{ᵝ}{{}^\beta}    \leanmath{ᶠ}{{}^f}
\leanmath{ᴴ}{{}^{\mathsf H}} \leanmath{ᶜ}{{}^{\mathsf c}} \leanmath{⁻}{{}^-}
\ifPDFTeX\else
  \leanmath{→}{\to}      \leanmath{‖}{\Vert}
  \newunicodechar{§}{\S} \newunicodechar{’}{\textquoteright}
  \newunicodechar{–}{\textendash} \newunicodechar{‐}{-}
  \leanmath{¬}{\neg}     \leanmath{·}{\cdot}       \leanmath{×}{\times}
  \leanmath{†}{\dagger}  \leanmath{•}{\bullet}     \leanmath{¹}{{}^1}
  \leanmath{²}{{}^2}     \leanmath{⟨}{\langle}     \leanmath{⟩}{\rangle}
  \newunicodechar{Ž}{\v Z} \newunicodechar{Š}{\v S} \newunicodechar{š}{\v s}
  \newunicodechar{č}{\v c} \newunicodechar{ć}{\'c}  \newunicodechar{ś}{\'s}
\fi

\usepackage{capt-of}
\usepackage[normalem]{ulem}
\graphicspath{ {./figures/} }
\usepackage{amsthm}
\usepackage[scr=rsfs]{mathalpha}
\usepackage[shortlabels]{enumitem}
\usepackage{mlmodern}
\DeclareSymbolFont{largesymbols}{OMX}{cmex}{m}{n} 
\usepackage{mathtools} 
\usepackage{stmaryrd} 
\usepackage{tikz}
\usetikzlibrary{decorations.pathreplacing,patterns,math,external,decorations.pathmorphing,arrows.meta}
\usepackage{upref} 
\usepackage[colorlinks]{hyperref}
\hypersetup{citecolor=blue,filecolor=blue,linkcolor=blue,urlcolor=navyblue}
\definecolor{navyblue}{rgb}{0.0, 0.0, 0.5}

\newcommand{\leanref}[1]{%
  \hyperref[lean:#1]{\textnormal{\scriptsize\sffamily[Lean]}}\nobreakspace\ignorespaces}
\DeclareMathOperator{\Disc}{Disc}

\newtheorem{thm}{Theorem}[section]
\newtheorem{prop}[thm]{Proposition}
\newtheorem{lem}[thm]{Lemma}
\newtheorem{cor}[thm]{Corollary}

\theoremstyle{definition}
\newtheorem{defn}{Definition}[section]
\newtheorem{rmk}{Remark}[section]
\newtheorem{ex}{Example}[section]

\newtheorem*{claim*}{Claim}

\newtheorem*{rmkno}{Remark}

\newcommand{\N}{\mathbb{N}}
\newcommand{\Z}{\mathbb{Z}}
\newcommand{\R}{\mathbb{R}}
\newcommand{\C}{\mathbb{C}}

\newcommand{\A}{\mathcal A}
\newcommand{\T}{\mathbb{T}}

\newcommand{\Bad}{\mathsf{Bad}}
\newcommand{\Good}{\mathsf{Good}}
\newcommand{\Pp}{\mathbb P}
\newcommand{\norm}[1]{\left\lVert#1\right\rVert}
\newcommand{\abs}[1]{\left\lvert#1\right\rvert}
\DeclareMathOperator{\gap}{gap}
\newcommand{\wt}{\widetilde}

\newcommand{\block}{Q} 
\newcommand{\cblock}{\mathcal Q} 

\newcommand{\E}{\mathbf{E}}

\renewcommand{\P}{\mathbb{P}}

\newcommand{\op}[1]{\operatorname{#1}}
\newcommand{\Unif}{\op{Unif}}
\newcommand{\dsim}{\sim}
\newcommand{\Tr}{\operatorname{Tr}}
\newcommand{\hs}{\mathrm{hs}}

\newcommand{\sans}[1]{\mathsf{#1}}
\newcommand{\Ex}{\sans{E}}

\newcommand{\qliom}{\texttt{qLIOM}}
\newcommand{\pliom}{\texttt{pLIOM}}

\newcommand\numberthis{\stepcounter{equation}\tag{\theequation}}
\numberwithin{equation}{section}

\setlist[1]{topsep=1.05pt plus 1.05pt, itemsep=0pt, parsep=0pt}
\setlist[2]{topsep=0pt, partopsep=0pt, itemsep=0pt, parsep=0pt}

\makeatletter
\renewcommand{\thesubsection}{\thesection\ifnum\value{subsection}>0 .\Alph{subsection}\fi}
\renewcommand{\thesubsubsection}{\thesubsection\ifnum\value{subsubsection}>0 .\roman{subsubsection}\fi}
\renewcommand{\p@subsection}{}
\renewcommand{\p@subsubsection}{}
\renewcommand{\p@paragraph}{}
\AtBeginDocument{\def\l@subsubsection#1#2{}}
\makeatother

\providecommand{\linftyliom}{\texorpdfstring{\ensuremath{L_{\infty}}\textup{-LIOM}}{L-infinity-LIOM}}

\providecommand{\wliom}{}
\renewcommand{\wliom}{\textup{WLIOM}}
\providecommand{\qliom}{}
\renewcommand{\qliom}{\textup{QLIOM}}
\providecommand{\pliom}{}
\renewcommand{\pliom}{\textup{PLIOM}}

\newcommand{\jqi}{Joint Quantum Institute, NIST/University of Maryland, College Park, MD 20742, USA}
\newcommand{\quics}{Joint Center for Quantum Information and Computer Science, NIST/University of Maryland, College Park, MD, 20742, USA}

\begin{document}

\title{Many-Body Localization in One-Dimensional Spin Chains}
\author{Dan S. Borgnia}
\affiliation{Department of Physics, University of California, Berkeley, California 94720, USA}

\author{Matthew Faust}
\affiliation{Department of Mathematics, Michigan State University, East Lansing, Michigan 48824, USA}

\author{Alexey V. Gorshkov}
\affiliation{\jqi}
\affiliation{\quics}

\author{Jessica K. Jiang}
\affiliation{Department of Physics and Institute for Quantum Information and Matter, California Institute of Technology, Pasadena, California 91125, USA}

\author{Wencai Liu}
\affiliation{Department of Mathematics, Texas A\&M University, College Station, Texas 77843, USA}

\author{Joel E. Moore}
\affiliation{Department of Physics, University of California, Berkeley, California 94720, USA}
\affiliation{Materials Sciences Division, Lawrence Berkeley National Laboratory, Berkeley, California 94720, USA}

\author{Pablo Sala}
\affiliation{Instituto de F\'isica Te\'orica UAM-CSIC, Universidad Aut\'onoma de Madrid, Cantoblanco, 28049, Madrid, Spain}
\affiliation{Quantum Advanced Research Center (QuARC), CSIC, Calle Serrano 113b, Madrid, 28006, Spain}

\author{Laura Shou}
\affiliation{\jqi}
\affiliation{\quics}

\author{Michael Sonner}
\affiliation{Department of Physics, University of California, Berkeley, California 94720, USA}

\begin{abstract}

We establish full-spectrum many-body localization (MBL) in one-dimensional interacting spin chains. Under the assumption of limited level attraction (LLA), we amend and formally verify in Lean Imbrie's multiscale argument [J. Z. Imbrie, J. Stat. Phys. 163, 998 (2016)] for the mixed-field Ising model (MFIM) at sufficiently weak transverse field. We extend this result to XXZ and XYZ chains with random longitudinal fields and random bond strengths at sufficiently weak transverse exchange. For the MFIM with a weak-link disorder distribution, we rigorously prove existence of full-spectrum MBL, without any assumption on level statistics.

We introduce a hierarchy of localization conditions for local integrals of motion (LIOMs) and relate them to characteristic properties of MBL, including eigenstate area laws, bounded energy transport, and logarithmic light cones. We connect this hierarchy to progressively weaker level-spacing assumptions. Finally, we characterize robust MBL, defined as the stability of LIOM localization under arbitrary nonlocal perturbations whose operator norm is exponentially small in system size. We establish a necessary and sufficient condition for this stability in terms of the distribution of the minimum many-body level spacing.

\end{abstract}

\maketitle
\tableofcontents

\section{Introduction} \label{sec:introduction}
It is a longstanding open question whether quenched disorder, responsible for Anderson localization~\cite{anderson_absence_1958} in non-interacting quantum systems, can also localize an \emph{interacting} quantum many-body system. Such a many-body localized (MBL) phase~\cite{nandkishore_many-body_2015,alet_many-body_2018,
abanin_colloquium_2019,sierant_many-body_2025} would provide a stable mechanism defying quantum thermalization and violating the eigenstate thermalization hypothesis (ETH)~\cite{deutsch1991eth,srednicki1994eth}. The existence of MBL has been investigated extensively, both numerically~\cite{oganesyan_localization_2007,znidaric_many-body_2008,
pal_many-body_2010,bardarson_unbounded_2012,bauer_area_2013,
de_luca_ergodicity_2013,kjall_many-body_2014,khemani_nonlocal_2015,
bera_many-body_2015,bar_lev_absence_2015,serbyn_criterion_2015,
khemani_critical_2017,doggen_many-body_2018,mace_multifractal_2019,
sierant_polynomially_2020,morningstar_avalanches_2022,
colbois_interaction-driven_2024} and analytically~\cite{gornyi_interacting_2005,basko_metalinsulator_2006, de_roeck_rigorous_2023, deroeck2025absencenormalheatconduction}. 
Notably, Imbrie~\cite{imbrie_many-body_2016} proposed a proof of many-body localization in a one-dimensional mixed-field Ising chain at sufficiently weak transverse fields under the assumption of limited level attraction (LLA). Yet, the existence and stability of MBL remain under debate~\cite{suntajs_quantum_2020,suntajs_ergodicity_2020, sels_dynamical_2021,panda_can_2020,sierant_thouless_2020, abanin_distinguishing_2021,sierant_challenges_2022, crowley_constructive_2022}.

A defining property of the MBL phase is the existence of a complete set of
mutually commuting, quasilocal conserved quantities known as \emph{local
integrals of motion} (LIOMs)~\cite{serbyn2013local,
huse_phenomenology_2014,PhysRevLett.114.140401}. The set of LIOMs is
complete, in the sense that every many-body eigenstate can be uniquely labeled by
their joint eigenvalues. The existence of LIOMs provides a microscopic explanation for much of the characteristic phenomenology of MBL~\cite{huse_phenomenology_2014}, including the absence of DC transport~\cite{znidaric_many-body_2008}, area-law entanglement of eigenstates~\cite{bauer_area_2013}, a logarithmic light cone for operator spreading~\cite{huang_outtimeordered_2017,swingle_slow_2017,
he_characterizing_2017,fan_out--time-order_2017}, and logarithmic growth of
entanglement following a quantum quench~\cite{bardarson_unbounded_2012}. 
Poisson level statistics are also commonly used as a numerical signature of MBL~\cite{pal_many-body_2010}.

A natural question is how localized these LIOMs must be to account for this phenomenology. 
In the conventional picture, LIOMs are exponentially localized around individual sites. 
However, as already anticipated in  Ref.~\cite{huse_phenomenology_2014}, many-body resonances can give rise to rare LIOMs that extend over much larger distances than typical ones. 
Such resonances occur when two many-body configurations, possibly differing on a very large spatial range of LIOMs, are hybridized by the presence of interactions. 
Understanding the prevalence and spatial extent of these resonances has been the subject of a considerable body of the MBL literature~\cite{gopalakrishnan_low-frequency_2015,garratt_local_2021,garratt_resonant_2022,morningstar_avalanches_2022,laflorencie_cat_2025,padhan_long-range_2025,jiang_charge_2026,vanoni_resonance_2026}.
In the conventional MBL phenomenology, the probability of occurrence of these resonances falls off exponentially with their spatial range \cite{garratt_local_2021}.
Additionally, in models with independently and identically distributed~(iid) site-disorder, there are rare regions of size $O(\log(L))$ where the disorder is exceptionally weak~\cite{griffiths1969Nonanalytic,gopalakrishnan_griffiths_2016,agarwal_rareregion_2017}. 
The existence of these rare regions is the central mechanism of the avalanche theory, which highlights the instability of MBL in certain regimes, notably in 2D or higher dimensions~\cite{de_roeck_stability_2017, agarwal_rareregion_2017}.

The presence of rare regions and many-body resonances makes it necessary to
distinguish between two aspects of LIOM localization. 
The first is the \emph{spatial profile} of the decay of a LIOM away from its localization center at site $i$. 
The second covers the \emph{statistical control} on the probability of LIOMs with unusually large spatial extents, which can be understood in terms of the distribution of the site- and
disorder-dependent prefactor of the spatial envelope function~\cite{huveneers2026manybodylocalizationintroductionmathematicians}. 
The second ingredient is crucial, since an unbounded prefactor would allow for any model to trivially be LIOM localized, while a uniform bound on the prefactor
excludes rare regions and may therefore be too restrictive to describe an MBL
phase in models with iid disorder. For the definition to be useful, the spatial profile $f(r)$ and the statistical control $g(M)$ must together be permissive enough to allow for rare regions and many-body resonances, yet restrictive enough to guarantee the physical properties associated
with MBL. We formalize these choices as a family of definitions [which we call $(f,g)$-LIOMs, see Sec.~\ref{def:fgliom}], and rigorously deduce MBL phenomenology from this family. 
In particular, we verify that the choices of $(f,g)$ in our \emph{infinite log-moment local integral of motion} (\linftyliom~) definition matches the definition of MBL proposed by Ref.~\cite{huveneers2026manybodylocalizationintroductionmathematicians}, and the properties Ref.~\cite{imbrie_many-body_2016} requires from a many-body localized system follow directly from \linftyliom.

\vspace{1mm}
Here, we report Lean-verified proofs of \linftyliom, under the assumption of limited level attraction (LLA),\footnote{See Eq.~5.8 in Ref.~\cite{imbrie_many-body_2016} for the original formulation.} for different classes of Hamiltonians describing 1D interacting spin chains in their corresponding ``strongly disordered'' regime. This class of Hamiltonians includes three that are important in the MBL literature: (1) the mixed-field Ising model (see Def.~\ref{def:intro-mfim}), originally studied in this context in Ref.~\cite{imbrie_many-body_2016}; (2) the U$(1)$-symmetric XXZ model (see Def.~\ref{def:intro-xxz}); and (3) the XYZ model (see Def.~\ref{def:intro-xyz}).
In particular, extensive numerical studies have been performed~\cite{znidaric_many-body_2008, luitz_many-body_2015} on the XXZ chain.
Our proofs under LLA build on Imbrie's original multiscale renormalization group (RG) scheme~\cite{imbrie_many-body_2016}. In formalizing his proof in Lean, we identified several estimates that require correction. In particular, we show that certain bounds on individual graphs can fail, although the corresponding amplitudes cancel upon summing over different orderings of the same spin flips. By reorganizing the perturbative expansion and modifying several estimates, we establish that Imbrie's original RG scheme closes under LLA. We then extend this approach to the XXZ and XYZ chains.

We next consider the possibility of removing the LLA assumption. For a heavy-tailed weak-bond spin chain, we give a simple unconditional proof of \linftyliom, in particular \emph{with no prior requirements on limited level attraction}.
While the random bond strengths are iid, strictly positive, and absolutely continuous, their probability density diverges near zero. 
The heavy tails at zero allow us to control the mixing of the eigenstates directly, even in the presence of small energy denominators. 
This proof method illustrates the central mechanism of the more complicated multiscale RG scheme, but in a much simpler to study setting.
The effect of heavy-tailed weak bonds and weak fields on operator spreading has previously been studied in the context of Lieb--Robinson bounds and slow operator growth in Refs.~\cite{baldwin2023disordered,baldwin2025subballistic}. For proving the MBL results here, we will end up taking a heavier-tailed distribution.

Exploiting a different type of singularity, we further avoid assuming LLA by considering spin chains with strong random fields whose distribution has a power-law tail (and potentially, diverging moments of the distribution). For these systems, we show the existence of a class of MBL in interacting XYZ chains. 
Their conservation error vanishes with increasing system size, while their localization length grows more slowly than the system itself. This is weaker than the exact localization described above, and whether these chains are many-body localized in the sense of \linftyliom\ remains open.

Overall, our work provides multiple contributions to the debate over MBL. First, we introduce a hierarchy of LIOM definitions and establish sufficient conditions on their spatial decay and statistical properties for several characteristic features of MBL to hold. We further characterize the stability of MBL against exponentially small perturbations in terms of the distribution of the minimum level spacing.
Second, we extend Imbrie's approach to the XXZ chain with bounded random fields and bond disorder. Under a suitable LLA assumption, we establish MBL at sufficiently weak exchange. This result is of particular interest given the extensive numerical studies of the random-field XXZ chain~\cite{oganesyan_localization_2007,znidaric_many-body_2008}. An important distinction is that our proof requires disorder in both the on-site fields and the exchange couplings.
Finally, we identify classes of interacting spin chains with strictly positive bond strengths for which MBL can be established without assuming LLA. These examples illustrate how the distribution of couplings can provide sufficient control over resonances to establish localization directly.

\subsection{Outline}

Section~\ref{subsec:background} introduces a hierarchy of definitions of LIOMs according to their spatial localization profiles and the probability of finding unusually extended LIOMs. Section~\ref{subsec:localization} then states various physical consequences of many-body localized systems that follow from these definitions and are summarized in Fig.~\ref{fig:intro-liom}. These include area law of eigenstates, bounded energy transport, and a logarithmic light cone. In Secs.~\ref{subsec:intro-main} and~\ref{subsec:main-beyond},
we introduce the models and state our main results for the
mixed-field Ising model (MFIM) and the XXZ and XYZ chains.
In Sec.~\ref{sec:weaklink}, we use multiscale block diagonalization to prove
localization without assuming LLA for a weak-link MFIM. We show that the
finite-volume LIOMs converge in norm to a complete set on the infinite chain. 
Section~\ref{sec:ir-rg} describes the required modifications
to Imbrie's original multiscale RG~\cite{imbrie_many-body_2016} used in our Lean proof. Under full LLA,
we obtain \linftyliom\ for the pinned MFIM at sufficiently weak transverse field.
In Sec.~\ref{sec:consequences}, we provide the proofs for the physical consequences stated in Sec.~\ref{subsec:localization}.
In Sec.~\ref{sec:robust-gap-proof}, we then characterize the stability of MBL against exponentially small perturbations in terms of the distribution of the minimum level spacing.
In Sec.~\ref{sec:numerics}, we numerically study the MFIM chain with open boundary conditions. We find that the crossings of the mean adjacent-gap ratio shift to weaker transverse fields as the chain length
increases. We also examine how the energy transport capacity (also defined in this section) varies with chain length. In both cases we find evidence of finite-size effects.
Finally, Section~\ref{sec:outlook} concludes with a summary of results and open questions.

\subsection{Background and Definitions} \label{subsec:background}

We propose a precise definition of MBL and then show that it implies the standard localization phenomenology. To this end, we build off of the existing work on local integrals of motion
(LIOMs)~\cite{serbyn2013local,imbrie2017local,huveneers2026manybodylocalizationintroductionmathematicians,de_roeck_rigorous_2023} and construct a hierarchy of MBL definitions, characterized by the spatial tails and statistics of the LIOMs. 

For concreteness, we focus on chains of $L$ spin-$1/2$ sites, with Hilbert space $\mathcal{H}_L=\bigotimes_{i=1}^L \C^2$. 
Indeed, any Hamiltonian on a chain of $L$ spin-$1/2$ sites admits a complete set of $L$ commuting integrals of motion (which are not necessarily quasilocal). To define MBL, we ask how local these IOMs can be made%
~\cite{serbyn2013local,huse_phenomenology_2014,imbrie2017local}.
The definitions below follow the Lean formalization closely. Each
\textsf{[Lean]} link leads to the corresponding definition or statement in Appendix~\ref{app:leandef} or~\ref{app:leanprop}.

\begin{defn}[Family of Hamiltonians on a finite spin chain]\label{def:famH}\leanref{def:famH}
Let $\boldsymbol\omega=(\omega_j)_{j\in\Z}$ be a sequence of
independent random variables uniform on $[0,1)$. We call a
realization of $\boldsymbol\omega$ a \emph{disorder configuration}.
For each $L\ge1$, the Hilbert space of the chain is
\[
 \mathcal H_L=\bigotimes_{i=1}^L\C^2 .
\]
A \emph{family of Hamiltonians} assigns to each $L$ and each
disorder configuration a Hermitian operator $H(\boldsymbol\omega,L)$
on $\mathcal H_L$ that depends measurably on $\boldsymbol\omega$.
\end{defn}

We write $H_L=H(\boldsymbol\omega,L)$ and omit $L$ when it is clear
from the context. The Pauli matrices are
\[
 \sigma^x=\begin{pmatrix}0&1\\1&0\end{pmatrix},\qquad
 \sigma^y=\begin{pmatrix}0&-\mathrm i\\ \mathrm i&0\end{pmatrix},\qquad
 \sigma^z=\begin{pmatrix}1&0\\0&-1\end{pmatrix}.
\]
On the chain, $\sigma^a_{i,L}$ acts as $\sigma^a$ at site $i$
and as the identity elsewhere,
\[
 \sigma^a_{i,L}=\mathbf1^{\otimes(i-1)}\otimes\sigma^a
             \otimes\mathbf1^{\otimes(L-i)},\qquad a\in\{x,y,z\}.
\]
A spin configuration $s\in\{\pm1\}^L$ specifies a product state
$|s\rangle$ by $\sigma^z_i|s\rangle=s_i|s\rangle$. And, we say a Hamiltonian is diagonalized if it is expressed as a diagonal matrix in this computational basis.

Any Hamiltonian on $\mathcal{H}_L$ can be expressed entirely in terms of mutually commuting operators, which also commute with the Hamiltonian, constructed from a unitary that diagonalizes it. 
\begin{defn}[Dressed spins and integrals of motion]\label{def:iom}\leanref{def:iom}
Let $H$ be a Hermitian operator on $\mathcal{H}_L$ and let $U$ be a unitary such
that $UHU^\dagger$ is diagonal. The \emph{dressed spins} associated with $U$ are
\begin{align}
\tau^a_i:=U^\dagger\sigma^a_iU,\qquad i\in\{1,\dots,L\},\ a\in\{x,y,z\}.
\end{align}
The $\tau^z_i$ commute with $H$, and we call them
\emph{integrals of motion}. Since these operators commute with the Hamiltonian, they correspond to conserved quantities.
\end{defn}
Such a $U$ exists for every Hermitian $H$. Expanding the diagonal matrix
$UHU^\dagger$ in products of the $\sigma^z_i$ and conjugating back gives
\begin{align}
H=\sum_{S\subseteq\{1,\ldots,L\}}c_S\prod_{i\in S}\tau^z_i,
\qquad c_S\in\R,
\label{eq:liomexpansion}
\end{align}
so every Hamiltonian, localized or not, is a function of its integrals of
motion. The choice of $U$ and hence the set of dressed spins, is not unique. For
nondegenerate $H$, the dressed spins are determined by the order of the
eigenstates and their relative phases. The eigenstate order assigns to each spin
configuration $s\in\{\pm1\}^L$ an eigenstate $|E_s\rangle:=U^\dagger|s\rangle$,
so that
\begin{align}
\tau^z_i=\sum_s s_i\,|E_s\rangle\langle E_s|.
\label{eq:iomlabels}
\end{align}
Thus $\tau^z_i$ depends only on the eigenstate order, while $\tau^x_i$ and
$\tau^y_i$ also depend on the relative phases. For an arbitrary choice, the
dressed spins may be operators acting on the whole chain. In a localized system,
we seek an eigenstate order and relative phases for which all three $\tau^a_i$,
$a\in\{x,y,z\}$, are well approximated by operators supported only on a small ball
around $i$. 

\begin{defn}[Spatial tails]\label{def:spatial-tail}\leanref{def:spatial-tail}
Let $B_r(i)$ be the sites $j\in\{1,\ldots,L\}$ with $|i-j|\le r$.
The \emph{tail weight} of an operator $O$ outside $B_r(i)$ is
\begin{equation}
 \operatorname{tail}(O,i,r,L)
 =\min_{A\in\A_{B_r(i)}}\|O-A\|,\qquad r=0,1,\ldots,
 \label{eq:spatial-tail}
\end{equation}
where $\A_{B_r(i)}$ denotes the operators supported on the ball $B_r(i)$ and
$\|\cdot\|$ is the operator norm.
\end{defn}

\begin{rmk}
Integrals of motion $\tau_i^z$ whose tails decay away from $i$
are called \emph{local integrals of motion} (LIOMs)%
~\cite{serbyn2013local,huse_phenomenology_2014,abanin_colloquium_2019}.
\end{rmk}

By requiring a bound on the tail weights for the dressed spins, $\tau^a_i$ we
can now attempt a first definition of MBL
\begin{defn}[Full LIOM localization]\label{def:intro-bounded-lioms}\leanref{def:intro-bounded-lioms}
A family is \emph{full LIOM localized} if there exist constants
$C_*,\xi>0$ such that for each $L$, almost surely there is a single
unitary $U$ with $U H_L U^\dagger$ diagonal such that
\begin{align}
 \operatorname{tail}(\tau^a_i,i,r,L)&\le C_*e^{-r/\xi}
 \qquad\text{for all }i,a,r .
 \label{eq:intro-bounded-lioms}
\end{align}
\end{defn}

A resonance or a rare region of weak disorder can delay the onset of exponential
decay by $r_0$ sites without changing the decay length $\xi$%
~\cite{garratt_local_2021,garratt_resonant_2022,gopalakrishnan_griffiths_2016,agarwal_rareregion_2017}.
For $r\ge r_0$ this amounts to a larger prefactor,
\begin{align}
 e^{-(r-r_0)/\xi}&=e^{r_0/\xi}e^{-r/\xi}.
\end{align}
A fixed $C_*$ excludes arbitrarily large delays, however rare.
An unrestricted prefactor makes the bound vacuous in a finite-size system since
$C_i=e^{L/\xi}$ works for any finite chain. We therefore use
$f(r)$ to describe how fast the tail decays and $g(M)$ to bound
the probability that the prefactor at a given site exceeds $M$%
~\cite{huveneers2026manybodylocalizationintroductionmathematicians}.

\begin{defn}[$(f,g)$-LIOM localization]\label{def:fgliom}\leanref{def:fgliom}
Let $f:\Z_{\ge0}\to[0,\infty)$ be nonincreasing and let
$g:(0,\infty)\to[0,1]$. A family is \emph{$(f,g)$-LIOM localized}
if for each $L$ there exist finite random prefactors
$C_i=C_i(\boldsymbol\omega,L)\ge0$ satisfying the following two conditions.
\begin{enumerate}
 \item Almost surely, there is a single unitary $U$ with
 $U H_L U^\dagger$ diagonal such that the dressed spins $\tau^a_i:=U^\dagger\sigma^a_iU$ satisfy
\begin{align}
\operatorname{tail}(\tau^a_i,i,r,L)\leq C_i\,f(r)
\end{align}
for all $i\in\{1,\dots,L\}$, $a\in\{x,y,z\}$ and $r\in\mathbb{N}_0$.
 \item For each site $i$ and all $M>0$,
 \begin{align}
  \P\{C_i>M\}&\le g(M).
  \label{eq:intro-prob}
 \end{align}
\end{enumerate}
\end{defn}
\begin{rmk}
We recover the definition of full LIOM localization by setting an exponential spatial profile $f(r)=e^{-r/\xi}$ and the indicator function as statistical bound $g(M)=\mathbf{1}_{M<C_*}$
\end{rmk}

We highlight two particular hierarchies of spatial profiles and statistical bounds below.

\begin{defn}[$L_k$-LIOM, \linftyliom, PLIOM, QLIOM, and WLIOM]\label{def:hierarchy}\leanref{def:hierarchy}
A family of Hamiltonians belongs to a class in
Table~\ref{tab:intro-spatial-test} if it is $(f,g)$-LIOM localized
for the corresponding $f$ and $g$. For \linftyliom\ we require
the $L_k$-LIOM bound for every $k>0$ with the same diagonalizers,
decay length $\xi$ and prefactors $C_i$. Only $K_k$ may depend
on $k$.
\end{defn}

\begin{table}[!htbp]
\caption{The two hierarchies of $(f,g)$-LIOM localization.
All constants are positive and independent of $L$ and $i$.
The bounds on $g$ are truncated at one. For \wliom\ the
prefactors may depend on $m$, while $U_L$ and $\alpha$ are fixed.}
\label{tab:intro-spatial-test}
\centering\small\renewcommand{\arraystretch}{1.23}
\begin{tabular*}{\linewidth}{@{\extracolsep{\fill}}lll@{}}
\hline\hline
Class & Spatial profile $f(r)$ & Statistical bounds $g(M)$\\
\hline
Full LIOM & $e^{-r/\xi}$ & $\mathbf1_{\{M<C_*\}}$\\
\pliom$(1)$ & $e^{-r/\xi}$ & $KM^{-\alpha}$\\
\linftyliom & $e^{-r/\xi}$ & $K_m/\log^m(1+M)$ for every $m>0$\\
$L_k$-LIOM & $e^{-r/\xi}$ & $K_k/\log^k(1+M)$ for fixed $k>0$\\
\hline
\pliom$(\beta)$, $0<\beta<1$ & $e^{-\mu r^\beta}$ & $KM^{-\alpha}$\\
\qliom & $e^{-\mu\log^2(1+r)}$ & $KM^{-\alpha}$\\
\wliom & $(1+r)^{-m}$ for every $m\ge1$ & $K_m M^{-\alpha}$\\
\hline\hline
\end{tabular*}
\end{table}

We focus on the $L_k$-LIOM hierarchy. Keeping the spatial
decay exponential lets us isolate the effect of rare, extended
LIOMs on each of the physical properties of MBL. Different measures of localization require differing control over rare, extended LIOMs. We use the two hierarchies (with either fixed spatial decay or statistical bound) in Table~\ref{tab:intro-spatial-test} to study how far we can weaken either the spatial decay or the statistical bound and still recover each of the physical properties of MBL defined in Sec.~\ref{subsec:localization}. 

\subsection{Properties of MBL}\label{subsec:localization}

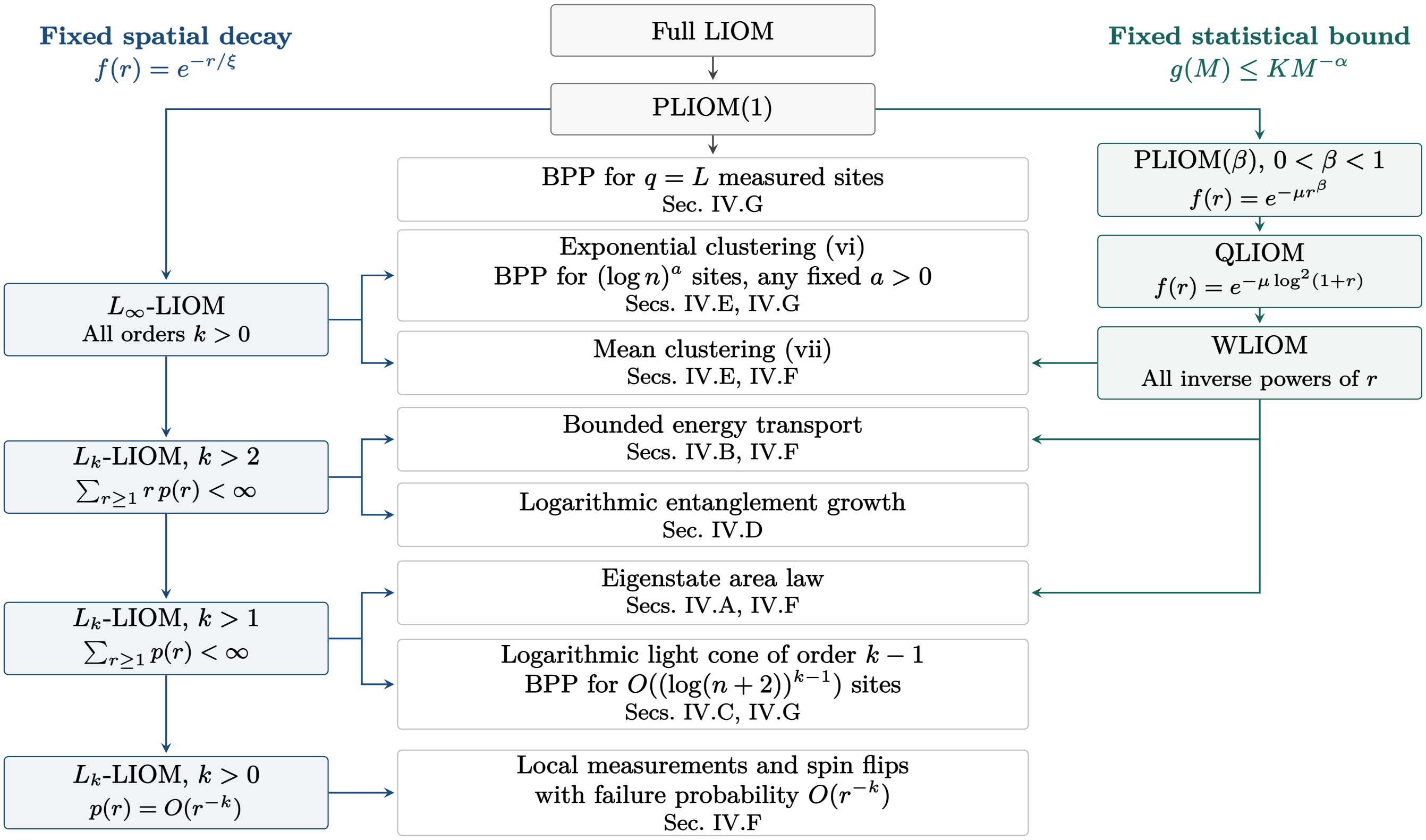
\begin{figure}[htbp]
\centering
\definecolor{orderink}{RGB}{26,74,124}
\definecolor{profileink}{RGB}{21,99,90}
\begin{tikzpicture}[
 x=.01\linewidth,y=1cm,>=stealth,
 every node/.style={align=center,font=\small,inner xsep=2pt,inner ysep=2pt},
 class/.style={draw=black!55,fill=black!3,rounded corners=1.5pt,
   minimum width=.225\linewidth,minimum height=.64cm},
 orders/.style={class,draw=orderink,fill=orderink!6,minimum height=.90cm},
 profiles/.style={class,draw=profileink,fill=profileink!6,minimum height=.90cm},
 prop/.style={draw=black!25,rounded corners=1.5pt,
   minimum width=.438\linewidth,minimum height=.79cm},
 line/.style={line width=.6pt,draw=black!75},
 go/.style={line,->,shorten >=1pt},
 leftgo/.style={go,draw=orderink},
 rightgo/.style={go,draw=profileink}]
 \node[class] (full) at (0,0) {Full LIOM};
 \node[class] (p) at (0,-.98) {\pliom$(1)$};
 \draw[go] (full)--(p);
 \node[text=orderink] at (-38,-.30)
   {\textbf{Fixed spatial decay}\\[1pt]$f(r)=e^{-r/\xi}$};
 \node[text=profileink] at (38,-.30)
   {\textbf{Fixed statistical bound}\\[1pt]$g(M)\le K M^{-\alpha}$};

 \node[orders] (inf) at (-38,-3.60)
   {\linftyliom\\[-1pt]{\footnotesize All orders $k>0$}};
 \node[orders] (two) at (-38,-5.56)
   {$L_k$-LIOM, $k>2$\\[1pt]{\footnotesize $\sum_{r\ge1}r\,p(r)<\infty$}};
 \node[orders] (one) at (-38,-7.57)
   {$L_k$-LIOM, $k>1$\\[1pt]{\footnotesize $\sum_{r\ge1}p(r)<\infty$}};
 \node[orders] (zero) at (-38,-9.49)
   {$L_k$-LIOM, $k>0$\\[1pt]{\footnotesize $p(r)=O(r^{-k})$}};
 \draw[leftgo] (p.west)-|(inf.north);
 \foreach \a/\b in {inf/two,two/one,one/zero}
   \draw[leftgo] (\a.south)--(\b.north);

 \node[profiles] (beta) at (38,-1.86)
   {\pliom$(\beta)$, $0<\beta<1$\\[1pt]{\footnotesize $f(r)=e^{-\mu r^\beta}$}};
 \node[profiles] (quasi) at (38,-3.00)
   {\qliom\\[1pt]{\footnotesize $f(r)=e^{-\mu\log^2(1+r)}$}};
 \node[profiles] (weak) at (38,-4.14)
   {\wliom\\[1pt]{\footnotesize All inverse powers of $r$}};
 \draw[rightgo] (p.east)-|(beta.north);
 \draw[rightgo] (beta.south)--(quasi.north);
 \draw[rightgo] (quasi.south)--(weak.north);

 \node[prop] (all) at (0,-1.98)
   {BPP for $q=L$ measured sites\\[-1pt]{\footnotesize Sec.~IV.G}};
 \draw[go] (p.south)--(all.north);
 \node[prop] (stat) at (0,-3.05)
   {Exponential clustering (vi)\\BPP for $(\log n)^a$ sites, any fixed $a>0$\\[-1pt]
    {\footnotesize Secs.~IV.E, IV.G}};
 \node[prop] (mean) at (0,-4.14)
   {Mean clustering (vii)\\[-1pt]{\footnotesize Secs.~IV.E, IV.F}};
 \node[prop] (flow) at (0,-5.09)
   {Bounded energy transport\\[-1pt]{\footnotesize Secs.~IV.B, IV.F}};
 \node[prop] (growth) at (0,-6.03)
   {Logarithmic entanglement growth\\[-1pt]{\footnotesize Sec.~IV.D}};
 \node[prop] (area) at (0,-7.00)
   {Eigenstate area law\\[-1pt]{\footnotesize Secs.~IV.A, IV.F}};
 \node[prop] (cone) at (0,-8.14)
   {Logarithmic light cone of order $k-1$\\BPP for $O((\log(n+2))^{k-1})$ sites\\[-1pt]
    {\footnotesize Secs.~IV.C, IV.G}};
 \node[prop] (sign) at (0,-9.49)
   {Local measurements and spin flips\\with failure probability $O(r^{-k})$\\[-1pt]
    {\footnotesize Sec.~IV.F}};
 \foreach \src/\destA/\destB in {inf/stat/mean,two/flow/growth,one/area/cone}{
   \draw[line,draw=orderink] (\src.east)--(-24.4,0 |- \src.east);
   \draw[leftgo] (-24.4,0 |- \src.east)|-(\destA.west);
   \draw[leftgo] (-24.4,0 |- \src.east)|-(\destB.west);
 }
 \draw[leftgo] (zero.east)--(sign.west);
 \draw[rightgo] (weak.west)--(mean.east);
 \draw[rightgo] (weak.south)|-(area.east);
 \draw[rightgo] (38,0 |- flow.east)--(flow.east);

\end{tikzpicture}
\caption{Sufficient LIOM bounds for the properties of MBL.
Follow either branch down from \pliom$(1)$ and read the arrows
toward the center. The left branch gives the order $k$ sufficient
for each conclusion. The right branch shows which conclusions
survive slower spatial decay. Both branches reach \wliom\ since
\linftyliom\ implies \wliom. Neither \linftyliom\ nor \qliom\
implies the other (Sec.~IV.F). The dynamical bounds assume
Eq.~\eqref{eq:intro-energy-density}. The BPP statements use
Definition~\ref{def:bpp} with uniform bounds over inputs.}
\label{fig:intro-liom}
\end{figure}

Below, we define each of these localization classes in detail. Moreover, while we defer theorem proofs to Sec.~\ref{sec:consequences}, Fig.~\ref{fig:intro-liom} summarizes the relevant physical implications. 

We write $\mathbb{E}[\cdot]$ for the disorder average.
For a fixed sample, the expectation of a measurement of $A$
in the chosen eigenstate $|E_s\rangle$ of Eq.~\eqref{eq:iomlabels} is
\begin{align}
 \mathbb{E}_s[A]&=\langle E_s|A|E_s\rangle .
 \label{eq:state-average}
\end{align}
We denote the time evolution of $A$ by
\begin{align}
 A(t)&=e^{\mathrm i tH_L} A e^{-\mathrm i tH_L}.
 \label{eq:heisenberg}
\end{align}

Local memory means that a bit stored in a finite region can
be read back from the same region at any later time.

\begin{defn}[Local memory]\label{def:intro-memory}\leanref{def:intro-memory}
Fix a disorder sample. For a traceless Hermitian observable
$A$ supported on $B_r(i)$ with $\|A\|\le 1$, define its
infinite-temperature autocorrelation by
\begin{align}
 C_A(t)&=2^{-L}\Tr[A(t)A].
 \label{eq:ib-local-correlation}
\end{align}
The ball $B_r(i)$ retains \emph{local memory} to accuracy
$\epsilon$ if there is such an $A$ satisfying
\begin{align}
 C_A(t)&\ge 1-\epsilon\qquad\text{for all }t\ge 0 .
 \label{eq:ib-local-memory}
\end{align}
\end{defn}

Encode the bit in the states $\rho_\pm=2^{-L}(I\pm A)$.
Measuring $A$ at time $t$ gives mean outcomes $\pm C_A(t)$.

\begin{prop}\label{prop:ib-memory}\leanref{prop:ib-memory}
Suppose $H_L$ satisfies $L_k$-LIOM for some $k>0$.
Fix $i$ before sampling the disorder. For each $r\ge 1$,
$B_r(i)$ retains local memory to accuracy $4e^{-r/(2\xi)}$
except with probability $O(r^{-k})$.
The bounds are uniform in $L$ and $i$.
\end{prop}

To see this, let $A=\Ex_{B_r(i)}[\tau_i^z]:=2^{-|B_r(i)^c|}\Tr_{B_r(i)^c}[\tau_i^z]$ be the normalized partial trace of $\tau_i^z$
over the complement of $B_r(i)$, equivalently the orthogonal projection onto operators supported in the ball $B_r(i)$. Outside the exceptional
event, we have $\|\tau_i^z-\Ex_{B_r(i)}[\tau_i^z]\|\le 2e^{-r/(2\xi)}$. 
Since $\tau_i^z$ is conserved, the same estimate holds for
$A(t)$. Replacing both factors in Eq.~\eqref{eq:ib-local-correlation}
by $\tau_i^z$ gives one, with an error of at most
$2e^{-r/(2\xi)}$ per factor.

For local memory, it sufficed to resolve one LIOM $\tau_i^z$.
For two distant measurements to be correlated in a product
state of the dressed spins, they must probe a common dressed
spin. Its center can lie anywhere along the chain.

\begin{defn}[Clustering in eigenstates]\label{def:intro-cluster}\leanref{def:intro-cluster}
Before sampling the disorder, fix Pauli products $A,B$ in disjoint
balls of radius $R$ with centers a distance $d$ apart. Their
connected correlation is
\begin{align}
 C_s(A,B)&:=\mathbb{E}_s[AB]-\mathbb{E}_s[A]\,\mathbb{E}_s[B] .
\end{align}
Imbrie's criterion (vi) bounds the largest correlation in any
eigenstate~\cite[Eq.~(1.5)]{imbrie_many-body_2016},
\begin{align}
 \P\!\left\{\max_s |C_s(A,B)|>C e^{-cd}\right\}
 &\le K_m(1+d)^{-m}.
 \label{eq:intro-cluster-prob}
\end{align}
Criterion (vii) bounds the mean absolute correlation%
~\cite[Eq.~(1.6)]{imbrie_many-body_2016},
\begin{align}
 2^{-L}\sum_s\mathbb{E}\!\left[|C_s(A,B)|\right]&\le K_m(1+d)^{-m}.
 \label{eq:intro-cluster-mean}
\end{align}
Each criterion requires its bound for every $m>0$. At fixed $R$
and disorder law, the positive constants $c,C,K_m$ are independent
of $L$, the centers and the choice of $A,B$. Only $K_m$ may
depend on $m$.
\end{defn}

\begin{thm}[Sec.~\ref{subsec:iv-cluster}]\label{thm:ib-cluster}\leanref{thm:ib-cluster}
For $k>1$, $L_k$-LIOM gives
Eqs.~\eqref{eq:intro-cluster-prob} and~\eqref{eq:intro-cluster-mean}
at order $m=k-1$. Thus \linftyliom\ gives both criteria at every
order.
\end{thm}

The general idea is to note the distance $r$ from the dressed spin to the farther ball is
at least $d/2-R$, and there are at most two possible centers for
each $r$, so summing $p(r)$ from this distance out gives
$O(d^{1-k})$ at fixed $R$.

Entanglement across a cut also detects correlations that
measurements on a few spins can miss.

\begin{defn}[Entanglement entropy]\label{def:intro-entropy}\leanref{def:intro-entropy}
For a normalized pure state $\psi$, let
$\rho_{\le x}=\Tr_{\{j>x\}}|\psi\rangle\langle\psi|$.
The entropy of the first $x$ spins measures their entanglement
with the rest of the chain~\cite[Eq.~(12)]{bauer_area_2013},
\begin{align}
 S(\psi;x)&:=-\Tr(\rho_{\le x}\log\rho_{\le x}),
 \label{eq:intro-entropy}
\end{align}
with $0\log0=0$.
\end{defn}

\begin{lem}[Sec.~\ref{subsec:iv-area}]\label{lem:ib-entropy}\leanref{lem:ib-entropy}
For each $s\in\{\pm1\}^\Lambda$, let $|E_s\rangle$ be a joint normalized eigenvector of the Hamiltonian and the LIOMs $\tau_i^z$ satisfying $\tau_i^z|E_s\rangle=s_i|E_s\rangle$ for all $i\in\Lambda$.
Under $L_k$-LIOM with $k>0$, summing over the spins on the left
at distances $r=x-i$ from the cut gives
\begin{align}
 \mathbb{E}\!\left[\max_s S(|E_s\rangle;x)\right]
 &\le K_k\sum_{r=0}^{x-1}(1+r)^{-k}.
 \label{eq:ib-entropy-sum}
\end{align}
\end{lem}

\begin{defn}[Eigenstate area law]\label{def:intro-area}\leanref{def:intro-area}
At a fixed cut we take the maximum over eigenstates before
averaging over disorder~\cite[Theorem~1.1, Eq.~(10)]{abdulrahman2015uniform}.
The eigenbasis obeys an area law if
\begin{align}
 \sup_{L,x}\mathbb{E}\!\left[\max_s S(|E_s\rangle;x)\right]&<\infty .
 \label{eq:intro-area}
\end{align}
For a related bound with resonances, see
Ref.~\cite[Corollary~II.2.1]{mozgunov2017arealawexactsolution}.
\end{defn}

\begin{thm}[Sec.~\ref{subsec:iv-area}]\label{thm:ib-area}\leanref{thm:ib-area}
For $k>1$ the sum in Eq.~\eqref{eq:ib-entropy-sum} converges,
so $L_k$-LIOM implies an eigenstate area law.
\end{thm}

For the next four results, assume $H_L=\sum_j\mathfrak h_j$,
with Hermitian local energies and fixed $\ell,J$ such that
\begin{align}
 \operatorname{supp}\mathfrak h_j&\subseteq B_\ell(j),\qquad
 \|\mathfrak h_j\|\le J .
 \label{eq:intro-energy-density}
\end{align}

Only the part of the energy on the left that is off diagonal
in the dressed basis can change with time. We bound its norm
by summing $\|[\tau_i^z,\mathfrak h_j]\|$ over pairs of sites
on opposite sides of the cut.

\begin{defn}[Bounded energy transport]\label{def:intro-current}\leanref{def:intro-current}
Let $H_{\le x}=\sum_{j\le x}\mathfrak h_j$. Its change measures
the net energy transferred across the cut%
~\cite[\S3.2, Eqs.~(3.3)--(3.4)]{de_roeck_rigorous_2023}.
Transport is bounded if the largest net transfer over all times
stays bounded on average as the chain grows,
\begin{align}
 \sup_{L,x}\mathbb{E}\!\left[\sup_{t\in\R}
 \|H_{\le x}(t)-H_{\le x}\|\right]&<\infty .
 \label{eq:intro-transport}
\end{align}
\end{defn}

\begin{thm}[Sec.~\ref{subsec:transport}]\label{thm:ib-transport}\leanref{thm:ib-transport}
For $k>2$, $L_k$-LIOM gives bounded energy transport
as in Eq.~\eqref{eq:intro-transport}.
\end{thm}

At separation $r$ there are up to $r$ such pairs in each
direction. The resulting sum $\sum_{r\ge1}r\,p(r)$ converges
for $k>2$.

Two dressed spins can dephase without exchanging energy%
~\cite[discussion following Eq.~(2)]{huse_phenomenology_2014}.
An interaction exponentially weak in their separation needs
an exponentially long time to produce an appreciable phase
shift, giving a logarithmic light cone%
~\cite[Sec.~IV.A, Eq.~(18)]{kim2014local}.

\begin{defn}[Logarithmic light cone]\label{def:intro-cone}\leanref{def:intro-cone}
Let $A$ act on sites $j\le x$ and $B$ on sites $j\ge x+d$.
We say the light cone is logarithmic of order $m>0$ if
\begin{align}
 \mathbb{E}\!\left[\|[A(t),B]\|\right]&\le
 \frac{K\|A\|\|B\|}{(1+[cd-\log(1+J|t|)]_+)^m}
 \label{eq:intro-cone}
\end{align}
for all $d\ge1$ and $t\in\R$, with uniform $c,K>0$ and
$[u]_+=\max\{u,0\}$. For exponential decay outside the cone,
see Ref.~\cite[Theorem~1, Eq.~(17)]{kim2014local}.
\end{defn}

\begin{thm}[Sec.~\ref{subsec:iv-cone}]\label{thm:ib-cone}\leanref{thm:ib-cone}
For $k>1$, $L_k$-LIOM gives a logarithmic light cone of order
$m=k-1$ in Eq.~\eqref{eq:intro-cone}.
\end{thm}

After time $t$, $O(\log(2+J|t|))$ spins on the left lie
within the light cone of the cut. Each contributes at most
$\log 2$ to the entropy bound. Outside the cone we sum the
tail of order $k-1$ over the remaining spins, which requires $k-1>1$ and leads to a logarithmic entanglement growth bound.

\begin{defn}[Logarithmic entanglement growth]\label{def:intro-growth}\leanref{def:intro-growth}
After a quench from any normalized product state $\varphi$
independent of the disorder, we require
\begin{align}
 \mathbb{E}\!\left[S(e^{-\mathrm i tH_L}\varphi;x)\right]&\le K\log(2+J|t|)
 \label{eq:intro-growth}
\end{align}
with $K$ uniform in $L,x,t,\varphi$. For derivations from
logarithmic light cones, see Refs.~\cite[Sec.~IV.C, Eq.~(24)]{kim2014local}
and~\cite[Theorem~1]{toniolo2026dynamicsmanybodylocalizedsystems}.
\end{defn}

\begin{cor}[Sec.~\ref{subsec:iv-quench}]\label{cor:ib-growth}\leanref{cor:ib-growth}
For $k>2$, $L_k$-LIOM implies the logarithmic growth
bound~\eqref{eq:intro-growth} for every such product state.
\end{cor}

The logarithmic light cone also has implication for the classical simulation of quantum dynamics. Suppose we want to predict the outcomes of spin measurements at $q$ distinct sites after an evolution time $t$. At times polynomial in the input length $n$ (which e.g., specifies initial conditions, the chain and the evolution time), the light cone suggests that we can approximate each measurement by simulating only $O(\log n)$ spins around each measured site%
~\cite[Sec.~IV.B, Eq.~(23)]{kim2014local}. Notice that the approximation must succeed at all $q$ sites for the same disorder realization.

\begin{defn}[A decision problem for spin measurements]\label{def:bpp}\leanref{def:bpp}
The input specifies a chain of polynomial length,
a product state, a polynomially bounded evolution time and Pauli
measurements on $q$ distinct sites. At fixed disorder let $v$ be
the mean of a score in $[-1,1]$ over the joint outcomes. For a
rational threshold $\theta$, decide which of the following holds,
with probability taken over the disorder:
\begin{align}
 \text{Yes}\quad &\P\{v\ge\theta+1/8\}\ge7/8,\qquad
 \text{No}\quad \P\{v\le\theta-1/8\}\ge7/8 .
 \label{eq:decision-promise}
\end{align}
The rational input data are fixed before sampling. The specification
and score are computable in polynomial time. The local terms can be
sampled jointly in time polynomial in $n,b$ with operator norm
error at most $2^{-b}$ per term. Recall that a problem is in $\mathrm{BPP}$ if a randomized classical
algorithm decides it in polynomial time with error at most
$1/3$ on every promised input.
\end{defn}

\begin{cor}[Sec.~\ref{subsec:iv-bpp}]\label{cor:ib-bpp}\leanref{cor:ib-bpp} Assume the
interaction and LIOM bounds are uniform over inputs. For $k>1$, $L_k$-LIOM puts
the problem in $\mathrm{BPP}$ for $q=O((\log(n+2))^{k-1})$. Thus \linftyliom\
allows any fixed power of $\log(n+2)$. Under \pliom$(1)$, the problem is in
$\mathrm{BPP}$ for every $q\le L$, including joint measurements on all $L$
sites. \end{cor}

With simulation radius $C\log(n+2)$, the light-cone estimate
bounds the failure probability at each site by
$O((\log(n+2))^{1-k})$. Increasing $C$ keeps the sum over
all $q$ sites small.
For \pliom$(1)$, Eq.~\eqref{eq:intro-prob} and a union bound give
\[
 \P\{\max_{1\le i\le L} C_i>(n+2)^a\}
 \le K L(n+2)^{-\alpha a}.
\]
Since $L$ is polynomially bounded in $n$, we can fix $a>0$ so
that this probability is uniformly small. On the complementary
event, both the prefactors and the evolution time are polynomially
bounded. Exponential spatial decay then lets us make the error
per site smaller than any prescribed inverse power of $n+2$
by increasing $C$. This controls the sum even for $q=L$.

Ref.~\cite[Problem~1 and Theorem~1]{ehrenberg2022simulationcomplexitymanybodylocalized}
studies sampling with access to the diagonalizing circuit and
the couplings in the diagonal basis.

\subsection{Models, Renormalization Algorithms, and Imbrie's Theorem}\label{subsec:intro-main}

So far we have assumed bounds on the tails of the dressed
spins. We now exhibit local, interacting spin chains for which we can prove these bounds. In particular, we give conditions under which the mixed-field Ising and XXZ chains satisfy \linftyliom. The eigenstate area law and bounded energy transport then follow from Fig.~\ref{fig:intro-liom}.

\subsubsection{Models and boundary conditions}\label{subsec:intro-models}

We write the  $H(\boldsymbol\omega,L;\gamma)$ to vary the strength
$\gamma$ of the spin flips in a fixed disorder sample. Each
$\gamma\in\R$ gives a family in the sense of
Definition~\ref{def:famH}.

\begin{defn}[Spin chain of range at most $R$]\label{def:intro-general-range}\leanref{def:intro-general-range}
Let $I$ run over the nonempty intervals of at most $R$ sites
in $\{1,\ldots,L\}$. Choose real fields $h_i$ and bounded Hermitian
operators $B_I,V_I$ supported on $I$, all measurable functions
of $\boldsymbol\omega$. Take $B_I$ diagonal in the computational
basis. On $\mathcal H_L$ set
\begin{align}
 H(\boldsymbol\omega,L;\gamma)
 &=\sum_{i=1}^L h_i\sigma_i^z+\sum_I B_I+\gamma\sum_I V_I .
 \label{eq:range-window}
\end{align}
The local terms may depend on the chain length. Where indicated,
we also allow $\gamma=\gamma_L$.
\end{defn}

In the following, we abbreviate $H_L(\gamma)=H(\boldsymbol\omega,L;\gamma)$.
To isolate the effect of the spin flips, we take $R=2$ and leave only the diagonal nearest neighbor hopping term,
\begin{align}
 B_{\{i,i+1\}}&=J_i(\mathbf{\omega})\sigma_i^z\sigma_{i+1}^z.
 \label{eq:intro-diagonal}
\end{align}
We write $H_{L}(0)$ for this chain at $\gamma=0$. Pinning the
two exterior spins to $+1$ adds a longitudinal field at each end,
\begin{align}
 H_{L}^{+}(0) = H_{L}(0)+J_0\sigma_{1}^z+J_{L}\sigma_{L}^z .
 \label{eq:intro-plus}
\end{align}
For either boundary condition it remains to specify the $V_I$
in Eq.~\eqref{eq:range-window}. We denote the open and pinned chains by $H_L(\gamma)$ and
$H_L^+(\gamma)$, respectively.

The goal is to show that a small local perturbation doesn't delocalize the chain. So, we separate the natural case when the perturbation is a transverse field, i. e., the mixed field Ising model.
\begin{defn}[Mixed-field Ising model (MFIM)]\label{def:intro-mfim}\leanref{def:intro-mfim}
At each site take a transverse field $V_{\{i\}}=g_i\sigma_i^x$ with the full Hamiltonian
\begin{align}
 H_{L}^{+}(\gamma) = \sum_{i=1}^{L-1} J_i\sigma_i^z\sigma_{i+1}^z +\sum_{i=1}^L (\gamma g_i\sigma_i^x + h_i\sigma_i^z) + J_0\sigma_{1}^z+J_{L}\sigma_{L}^z.
 \label{eqn:H}
\end{align}
This flips a single spin. If $s^{(i)}$ is obtained from $s$ by
reversing spin $i$, the transition amplitude is $\gamma g_i$.
\end{defn}
\begin{rmk}
    This is the model which Imbrie used to show many body localization, including the pinned boundary conditions~\cite[Eq.~(1.1)]{imbrie_many-body_2016}.
\end{rmk}
\begin{rmk}[Weak link MFIM]\label{rmk:weak-bond-mfim}\leanref{rmk:weak-bond-mfim}
We will pay particular attention to the MFIM with heavy-tailed bond disorder, where the probability density of $J_i(\boldsymbol\omega)$ diverges around $J_i\to0$. We call this a\emph{weak-bond} or \emph{weak link} MFIM, and will consider a specific distribution of the $J_i$'s in Section~\ref{sec:weaklink}.
\end{rmk}

We next consider a model with conservation of total magnetization. This still allows a sequence of nearest-neighbor exchanges to move a single down spin from one end of the chain to the other.

\begin{defn}[XXZ chain with bond disorder]\label{def:intro-xxz}\leanref{def:intro-xxz}
Keep the Ising energies of the MFIM and replace the transverse
fields by exchange on each internal bond,
\begin{align}
 V_{\{i,i+1\}}&=J_i\big(\sigma_i^x\sigma_{i+1}^x+
                          \sigma_i^y\sigma_{i+1}^y\big).
 \label{eq:intro-xxz}
\end{align}
 $J_i$ is chosen as in Eq.~\eqref{eq:intro-diagonal}.
The two terms cancel on parallel spins and add on opposite
spins, giving an exchange amplitude $2\gamma J_i$.
Thus $\sum_i\sigma_i^z$ is conserved.
\end{defn}

\begin{defn}[XYZ chain with on-site fields]\label{def:intro-xyz}\leanref{def:intro-xyz}
The XYZ chain allows both single-spin and two-spin flips.
Write $h_i^z=h_i$ and $J_i^z=J_i$ for the longitudinal fields
and Ising couplings already present at $\gamma=0$. An on-site
field $(\gamma h_i^x,\gamma h_i^y,h_i^z)$ corresponds to
\begin{align}
 V_{\{i\}}&=h_i^x\sigma_i^x+h_i^y\sigma_i^y .
 \label{eq:xyz-onsite}
\end{align}
On each internal bond we allow separate transverse couplings,
\begin{align}
 V_{\{i,i+1\}}&=J_i^x\sigma_i^x\sigma_{i+1}^x
               +J_i^y\sigma_i^y\sigma_{i+1}^y .
 \label{eq:exchange-bond}
\end{align}
All six coefficients may vary from site to site. We recover
the MFIM by taking $h_i^x=g_i$ and $h_i^y=J_i^x=J_i^y=0$.
The XXZ chain above has $h_i^x=h_i^y=0$ and $J_i^x=J_i^y=J_i$.
\end{defn}

For the general XYZ chain we can likewise use six independent
coordinates of $\boldsymbol\omega$ per site. Each theorem
specifies the disorder law it requires.

\subsubsection{Renormalization schemes}\label{subsec:intro-rg}
In order to show localization, our goal is to diagonalize the spin chain while
keeping the dressed spins local. We do this block by block, where a \emph{block}
is an interval of neighboring sites that we diagonalize as a unit, either with the
bonds to its surroundings cut or with the exterior spins held fixed. Suppose we
have diagonalized two neighboring blocks separately. When the blocks merge
nonresonantly, a small rotation of their product eigenbasis suffices. A dressed
spin in one block then acquires only a small tail in the other.

As the blocks grow, their level spacings shrink.
Table~\ref{tab:intro-rg} shows how the two renormalization
group (RG) schemes keep the couplings small. The Block Diagonalization
RG restores bonds in order of decreasing strength. In our
weak-bond variant of Imbrie's Multiscale RG we join successively
larger intervals across a single weak bond. In the weak-field
version we keep all bonds from the start. Small couplings then
arise at high orders in the transverse field. We give the
cutoffs in Sec.~\ref{sec:finite-vol}.

\begin{table}[htbp]
\caption{The five steps of the RG for the MFIM.}
\label{tab:intro-rg}
\centering\small\renewcommand{\arraystretch}{1.2}
\setlength{\tabcolsep}{3pt}
\begin{tabular*}{\linewidth}{@{\extracolsep{\fill}}lccc@{}}
\hline\hline
 & Block Diagonalization RG & \multicolumn{2}{c}{Imbrie's Multiscale RG}\\
\cline{3-4}
Step & Without LLA (Thm.~\ref{thm:wl})
 & Without LLA (Thm.~\ref{thm:main-rare})
 & With LLA (Thm.~\ref{thm:intro-dyadic})\\
\hline
1. Initial basis & One-site eigenstates & Eigenstates of short blocks & Ising configurations\\
2. Terms selected & Bonds of similar strength & One weak bond per merger & Terms of a given order\\
\textbf{3. Resonance test}\footnotemark[1] & Minimum product gap & Minimum product gap & Gap of each coupled pair\\
4. Basis change & Diagonalize merged blocks & Diagonalize joined interval & Small rotations and block rotations\\
5. Next scale & Weaker bonds & Longer intervals & Higher orders in $\gamma$\\
\hline\hline
\end{tabular*}
\footnotetext[1]{In the first two constructions we estimate the
minimum spacing of the product energies before restoring the
bonds. In the last column step~3 tests individual transitions.
LLA controls the minimum spacing on the enlarged block in step~4.}
\end{table}

\begin{defn}[Block Diagonalization RG]\label{def:frozen-rg}
Consider the open chain with positive bonds.
\begin{enumerate}[itemsep=.3\baselineskip]
 \item \emph{Choose the initial basis.}
 Cut every bond. Diagonalize $h_i\sigma_i^z+b_i\sigma_i^x$
 at each site and take the product of the one-site eigenbases.

 \item \emph{Select the terms.}
 Restore the bonds in groups, starting with the strongest.
 They join adjacent blocks. Write $V_C$ for the interaction
 restored on a newly formed block $C$.

 \item \emph{Test for resonances.}
 Before the merger, the product energies $E_s$ on $C$ are
 sums of the constituent block energies. Compare $\|V_C\|$
 with the smallest spacing in this spectrum,
 \begin{align}
  \Delta_C&=\min_{s\ne t}|E_s-E_t|.
  \label{eq:intro-block-test}
 \end{align}
 At fixed block size, the merger is nonresonant if $\|V_C\|$
 is sufficiently small compared with $\Delta_C$.

 \item \emph{Change the basis.}
 Diagonalize $C$ exactly. On a nonresonant block, match old
 and new eigenstates in energy order and choose phases to give
 positive overlap. This keeps the new basis close to the old
 one. On a resonant block, allow arbitrary mixing within $C$
 and choose a measurable eigenbasis.

 \item \emph{Pass to the next scale.}
 Keep the bases of unchanged blocks. Use the new block levels
 and eigenstates in the next merger. After the last merger we
 have an exact eigenbasis of $H_L(\gamma)$.
\end{enumerate}
\end{defn}

To approximate the final dressed spin at $i$, stop just before
the first merger that takes its block outside $B_r(i)$. The spin at this stage
is supported on $B_r(i)$. Summing the changes in this spin over all subsequent
mergers bounds $\operatorname{tail}(\tau^a_i,i,r,L)$. We therefore need these
changes to decrease rapidly once the block is large.

Both weak-bond constructions use $\Delta_C$ in step~3.
A single close pair among the $2^{|C|}$ levels can spoil
the estimate for all of $C$ even if $V_C$ does not couple
the pair. In the weak-field version of Imbrie's Multiscale RG
we test each transition separately. This is particularly
effective at first order, where the transverse field connects
each Ising configuration to at most $L$ of the $2^L$ configurations.

\begin{defn}[Imbrie's Multiscale RG at weak transverse field]\label{def:intro-imbrie-rg}
Consider the pinned chain at weak transverse field. We follow
Imbrie~\cite[Secs.~2 and 4]{imbrie_many-body_2016} with the
modifications of Sec.~\ref{sec:ir-rg}.
\begin{enumerate}[itemsep=.3\baselineskip]
 \item \emph{Choose the initial basis.}
 Set $\gamma=0$ and keep every bond. The Ising configurations
 diagonalize $H_L^{z,+}$.

 \item \emph{Select the terms.}
 Collect the transitions at the current order in $\gamma$.
 The first are single-spin flips of amplitude $\gamma g_i$.
 Higher orders can connect more distant spins, but each
 additional power of $\gamma$ suppresses the amplitude unless
 a small energy denominator offsets this gain.

 \item \emph{Test for resonances.}
 Compare each amplitude $V_{st}$ with the spacing of the two
 levels it couples. For a nonresonant transition, the generator
 of the rotation has matrix element
 \begin{align}
  A_{st}&=\frac{V_{st}}{E_s-E_t}.
  \label{eq:intro-rg-generator}
 \end{align}
 If the gap is too small or the rotation too large, set
 $A_{st}=0$ and freeze the affected region.

 \item \emph{Change the basis.}
 Conjugate by $e^A$ to cancel the nonresonant transitions to
 leading order. Inside a resonant block the states can mix
 strongly. To confine this mixing, surround each small isolated
 block with a layer of spins. At the corresponding scale, test
 the minimum spacing on the enlarged interval. If the test
 passes, diagonalize the interior at fixed exterior spins.
 Otherwise enlarge the frozen region and revisit it later.

 \item \emph{Pass to the next scale.}
 Update the energies with the diagonal corrections and the
 new block levels. Use these energies to test the higher-order
 transitions generated by the rotation. Once all blocks are
 resolved, the remaining off-diagonal terms vanish in the limit.
\end{enumerate}
\end{defn}

To see how a single-spin flip generates a two-spin transition,
consider the denominator in Eq.~\eqref{eq:intro-rg-generator}. With
$s_0=s_{L+1}=1$,
\begin{align}
 E_s-E_{s^{(i)}}&=2s_i(h_i+J_{i-1}s_{i-1}+J_i s_{i+1}).
 \label{eq:intro-flip-gap}
\end{align}
The generator of the rotation at $i$ depends on the spin at
$i+1$. Its commutator with a flip at $i+1$ can therefore flip
both spins. Step~3 tests only the pairs coupled at the current order.
A block rotation in step~4 can couple new pairs, and a small gap
that was harmless at one scale can therefore produce a large
rotation at the next.

\subsubsection{Localization in the MFIM with and without a spacing assumption}\label{subsec:main-results}

For the first two theorems concern the weak-link MFIM with all $h_i,g_i,J_i$ independent and $h_i, g_{i}$ uniform $[-1,1]$. We benchmark the two RG algorithms by finding the least singular distribution $J(\omega_{i})$ for which convergence guarantees \linftyliom~localization. 

\begin{thm}[Block Diagonalization RG without LLA]\label{thm:wl}
In the open weak link MFIM, see Remark~\ref{rmk:weak-bond-mfim}, set $\gamma =1$ and take iid bonds
$0<J_i\le e^{-1}$. Suppose that for some $c>0$, and for all sufficiently small $x>0$
\begin{align}
 \P\{|J_i|\le x\}&\ge c\vert\log(\log(1/x))\vert^{-1/4}.
 \label{eq:intro-cut-frozen}
\end{align}
Then the chain satisfies \linftyliom\ and \pliom$(1/2)$.
\end{thm}

Imbrie's Multiscale RG estimates the product gap in step~3 of
Table~\ref{tab:intro-rg} from the spectra on either side of the
cut. This allows us to use much rarer weak bonds.

\begin{thm}[Imbrie's Multiscale RG without LLA]\label{thm:main-rare}\leanref{thm:main-rare}
In the open or pinned weak-link MFIM, see Remark~\ref{rmk:weak-bond-mfim},
fix $0<|\gamma|\le1$. Suppose that for some $c,C>0$, 
$0<\sigma<1$, and for all sufficiently small $x$,
\begin{align}
 \P\{|J_i|\le x_t\}&\ge c\, \exp\left( -C\vert\log(\log(1/x))\vert^{\sigma}\right).
 \label{eq:intro-cut-recursive}
\end{align}
Then the chain satisfies \linftyliom.
\end{thm}

Let $u_i\sim\Unif(0,1)$ and $v_i\sim\Unif[-1,1]$ be independent
of one another and of the fields, with independent draws at each site.

\begin{cor}[Double-exponential bonds]\label{cor:intro-frozen-law}
Theorem~\ref{thm:wl} applies to
\begin{align}
 J_i&=\exp[-\exp(u_i^{-4})].
 \label{eq:intro-weak}
\end{align}
which satisfies Eq.~\eqref{eq:intro-cut-recursive}
\end{cor}

\begin{cor}[Quasi-polynomial scale]
\label{cor:intro-recursive-law}
For all sufficiently large $q$,
Theorem~\ref{thm:main-rare} applies to
\begin{align}
 J_i&=v_i\exp[-\exp((\log(1/u_i))^q)].
 \label{eq:main-rare}
\end{align}
which satisfies Eq.~\eqref{eq:intro-weak}
\end{cor}

While Imbrie's Multiscale Rg produces sharper estimates, in both algorithms require singularly small bonds. For bonds with uniformly bounded densities, the probability of finding even one bond of strength below $e^{-sn}$ among
$n$ bonds is $O(ne^{-sn})$. We therefore return to Imbrie's
Multiscale RG in Definition~\ref{def:intro-imbrie-rg},
keeping all bonds and taking $|\gamma|$ sufficiently small. To control resonant blocks in step~4, Imbrie assumes
Full limited level attraction (LLA).

\begin{defn}[Minimum level spacing]\label{def:intro-gap}\leanref{def:intro-gap}
For an integer offset $o\in\Z$ and a length $n\ge1$, consider the Hamiltonian on the $n$ consecutive sites $\{o+1,\ldots,o+n\}$. Order its eigenvalues $E_1\le\cdots\le E_{2^n}$ with multiplicity across all symmetry sectors. The minimum spacing is
\begin{align}
 \Delta_{o,n}&=\min_{1\le j<2^n}(E_{j+1}-E_j).
 \label{eq:intro-gap}
\end{align}
We bound the probability of a spacing smaller than $\delta$
uniformly over the position of the interval. Write
\begin{align}
 F(n,\delta)&=\sup_{o\in\Z}\P\{\Delta_{o,n}<\delta\}.
 \label{eq:intro-gap-probabilities}
\end{align}
For offsets $o\ge0$ only, we write $F_+$.
\end{defn}

Ref.~\cite{imbrie_many-body_2016} defines a strong version of the LLA conditon:
\begin{defn}[Full limited level attraction]
\label{def:strong-lla}
Following Imbrie~\cite[Eq.~(1.3)]{imbrie_many-body_2016},
we say that full LLA holds if there exist $C\ge1$
and $\nu>0$ such that
\begin{align}
 F(n,\delta)&\le C^n\delta^\nu
 \qquad(n\ge1,\ \delta>0).
 \label{eq:intro-lla}
\end{align}
\end{defn}J

In the pinned MFIM take independent $h_i,g_i,J_i$, including
both exterior bonds, with uniformly bounded densities on $[-1,1]$.
At $\gamma=0$ each Ising configuration is a product state with
every spin pointing up or down. Imbrie proves that under the full LLA conditon, much of this picture survives a weak $\gamma\neq0$:
\begin{thm}[Imbrie~{\cite[Theorem~1.1]{imbrie_many-body_2016}}]\label{thm:intro-lla-infty}\leanref{thm:intro-lla-infty}
Under full LLA and for sufficiently small $|\gamma|$, the
pinned MFIM satisfies both clustering bounds in
Definition~\ref{def:intro-cluster}. For some $\kappa>0$,
the mean absolute polarization at each site satisfies
\begin{align}
 2^{-L}\sum_s\mathbb E\!\left[|\mathbb E_s[\sigma_i^z]|\right]
 &=1-O(|\gamma|^\kappa)
 \label{eq:intro-imbrie-polarization}
\end{align}
uniformly in $L$ and $i$.
\end{thm}

Table~\ref{tab:main-results} summarizes the bond laws for
the two RG schemes. In the Block Diagonalization RG a spacing bound
allows us to replace the double exponential by a single
exponential. 

\begin{table}[htbp]
\centering\small\renewcommand{\arraystretch}{1.17}
\caption{Sufficient bond laws for \linftyliom\ in the MFIM.
Each entry gives $J_i$ and the boundary condition.
The Block Diagonalization RG uses Eq.~\eqref{eq:intro-weak-lla} in the
right column. Imbrie's Multiscale RG uses weak bonds in the
left column and $\mathrm{LLA}_\infty(s)$ at weak transverse
field in the right column. The variables
$u_i\sim\Unif(0,1)$ and $v_i\sim\Unif[-1,1]$ are independent of
one another and of the fields. Take $q>1$ and $D$ sufficiently
large.}
\label{tab:main-results}

\setlength{\tabcolsep}{4pt}
\begin{tabular*}{\linewidth}{@{\extracolsep{\fill}}lll@{}}
\hline\hline
RG scheme & Without LLA & With LLA\\[3pt]
\hline
Block Diagonalization RG
 & $e^{-\exp(u_i^{-4})}$, open
 & $e^{-u_i^{-4}}$, open\\[3pt]
Imbrie's Multiscale RG
 & $v_i e^{-D\exp(\log^q(1/u_i))}$, open or pinned
 & Bounded density, pinned\\
\hline\hline
\end{tabular*}
\end{table}

\subsection{Main Results Beyond Imbrie}\label{subsec:main-beyond}
The formalization of Imbrie's Theorem settles the long-standing debate on the existence of MBL up to the LLA assumption, but the definition hierarchies we constructed along the way actually provide more:

\subsubsection{Matching the LLA and LIOM hierarchies}\label{subsec:main-imbrie}
The Full LLA condition in Theorem~\ref{thm:intro-lla-infty} controls gaps
at every resolution. However, in step~4 of Table~\ref{tab:intro-rg}
we need only decide whether the gap is large enough to
diagonalize a block without appreciably mixing it with its
surroundings, and suggests a possible weakening of the LLA condition. Indeed, Imbrie~\cite[Eq.~(5.8)]{imbrie_many-body_2016} proposed
replacing Full LLA by the bound by a weaker quasi-polynomial bound,
\begin{align}
 F(n,v^n)&\le v^{\nu(1+c_4\log^2 n)}
 \qquad(n\ge1,\ 0<v\le v_0)
 \label{eq:intro-weak-lla}
\end{align}
for some $\nu,c_4>0$ and $0<v_0<1$.

Motivated by the $L_{k}$-LIOM hierarchy above, we consider the more flexible set of conditions,
\begin{defn}[Limited level attraction (\texorpdfstring{$\mathrm{LLA}_k(s)$}{LLA\string_k(s)})]\label{def:intro-lla}\leanref{def:intro-lla}
At length $n$ the resolution $\delta_n>0$ sets the gap below
which a block fails the test. The envelope $\eta(n)$ bounds
how often this happens. We require, for all large $n$,
\begin{align}
 F_+(n,\delta_n)&\le\eta(n).
 \label{eq:intro-lla-envelope}
\end{align}
For $s,k>0$ we write $\mathrm{LLA}_k(s)$ if, for some $K,n_0$,
\begin{align}
 F_+(n,e^{-sn})&\le K n^{-k}\qquad(n\ge n_0).
 \label{eq:intro-llap}
\end{align}
We write $\mathrm{LLA}_\infty(s)$ if this holds for every $k>0$
at the same $s$. Only $K,n_0$ may depend on $k$.
\end{defn}

Indeed, in Imbrie's proof the order in $\gamma$ grows
in proportion to the length $n$ of the enlarged interval.
For fixed $s>0$ and sufficiently small $|\gamma|$, the
remaining coupling $u(n)$ is exponentially smaller than
$e^{-sn}$. If the gap is at least $e^{-sn}$, the mixing
ratio in Eq.~\eqref{eq:intro-rg-generator} is at most
$u(n)e^{sn}$, still exponentially small. If the gap is
smaller, we enlarge the block, and its precise value no longer
enters the decision.

Each enlargement can delay the onset of exponential decay.
A delay of $n$ sites at decay rate $s$ costs a factor $e^{sn}$
in $C_i$. At $M=e^{sn}$ the $L_k$-LIOM bound on
$\P\{C_i>M\}$ is of order $n^{-k}$. This suggests allowing
the spacing test to fail with that same probability.

\begin{thm}[Imbrie's Multiscale RG with LLA]\label{thm:intro-dyadic}\leanref{thm:intro-dyadic}
In the pinned MFIM take independent $h_i,g_i,J_i$ with uniformly
bounded densities on $[-1,1]$. For $s>0$ and sufficiently small
$0<|\gamma|$,
\begin{align}
 \mathrm{LLA}_\infty(s)&\Longrightarrow \linftyliom .
 \label{eq:intro-imbrie-infty}
\end{align}
\end{thm}
This is the all-orders case of Theorem~\ref{thm:intro-bounded}.
To choose $|\gamma|$, it suffices to fix the spacing bound in
Eq.~\eqref{eq:intro-llap} at $k=1$. And, at each scale a bounded number of test intervals suffice to cover the blocks that can reach $i$. The test lengths grow
geometrically, so summing the failure probabilities over all
scales of length at least $n$ still gives $O(n^{-k})$.

\begin{thm}[Matching the LLA and LIOM orders]\label{thm:intro-bounded}\leanref{thm:intro-bounded}
For the pinned MFIM with the disorder law of
Theorem~\ref{thm:intro-lla-infty}, fix $s>0$ and $0<k\le\infty$.
For sufficiently small $0<|\gamma|$,
\begin{align}
 \mathrm{LLA}_k(s)&\Longrightarrow L_k\text{-LIOM}
 \quad\text{with }\xi=1/s .
 \label{eq:intro-forward}
\end{align}
\end{thm}

We fix $K,n_0$ before choosing $|\gamma|$. At $k=\infty$ it
suffices to fix them at order one. In the notation of
Definition~\ref{def:fgliom}, $f(r)=e^{-sr}$ and at finite $k$
\begin{align}
 \P\{C_i>M\}&\le \frac{K_k}{\log^k(1+M)}.
 \label{eq:intro-matched-prefactor}
\end{align}
Thus a spacing bound with $k>1$ suffices for the eigenstate
area law and $k>2$ suffices for bounded energy transport
(Sec.~\ref{subsec:localization}).

At $n=L$ the single test in Eq.~\eqref{eq:intro-llap}
controls \emph{every} pair of levels, including pairs that
no local term couples. We can thus control perturbations to the chain:
\begin{defn}[Robust MBL]\label{def:intro-robust}\leanref{def:intro-robust}
For $a>0$ and $0<k\le\infty$, a family of Hamiltonians $(H_L)$ satisfies
$RL_k$-LIOM$(a)$ if $(H_L+V_L)$ satisfies $L_k$-LIOM for
every measurable family of Hermitian perturbations with
\begin{align}
 \|V_L\|&\le e^{-aL}\qquad\text{almost surely for every }L.
 \label{eq:intro-perturbation}
\end{align}
The perturbation may depend on the disorder. Each perturbed
family may have its own diagonalizers and locality bounds.
\end{defn}

When the test passes, the ratio of the perturbation to the
smallest gap is at most $e^{-(a-s)L}$. For $a>s$ the change of
eigenbasis is exponentially small. We only need LLA for the
unperturbed chain.

\begin{cor}[Robust localization in the MFIM]\label{thm:intro-robust-mfim}\leanref{thm:intro-robust-mfim}
Under the hypotheses of Theorem~\ref{thm:intro-bounded},
for every $a>s$,
\begin{align}
 \mathrm{LLA}_k(s)&\Longrightarrow RL_k\text{-LIOM}(a)
 \qquad(0<k\le\infty).
 \label{eq:intro-robust-mfim}
\end{align}
\end{cor}

\subsubsection{Spin exchange and finite-range interactions}\label{subsec:intro-spin-exchange}

In the MFIM a single resolution suffices because we can
match the order in $\gamma$ to the length of the interval.
We can freeze a spin next to the block by turning off its
transverse field and still retain the Ising field it exerts.
In the XXZ chain the same $J_i$ sets both the Ising energy
and the exchange amplitude $2\gamma J_i$. Cutting the bond
changes the spacings we want to test.

Two opposite spins can exchange repeatedly on the same bond.
In our XXZ proof the same interval of length $n$ can enter the
spacing test at successively higher orders in $\gamma$. A gap
that allows strong mixing at one order may be harmless at the
next, when the coupling is smaller.

At fixed $n$, however, $\mathrm{LLA}_k(s)$ gives only the
same bound $K n^{-k}$ for every $\delta<e^{-sn}$. To sum
over orders we need a bound that improves as $\delta$ decreases.
It suffices to impose Imbrie's power law for large blocks and
small gaps. For fixed $C,D\ge1$, $\nu>0$ and $n_0\ge1$, we assume
\begin{align}
 F(n,\delta)&\le C^n\delta^\nu
 \qquad(n\ge n_0,\ 0<\delta<D^{-n}).
 \label{eq:intro-exchange-lla}
\end{align}

\begin{thm}[XXZ with bond disorder]\label{thm:intro-exchange}\leanref{thm:intro-exchange}
In the pinned XXZ chain take independent $h_i,J_i$, including
both exterior bonds, with uniformly bounded densities on $[-1,1]$.
Under Eq.~\eqref{eq:intro-exchange-lla}, sufficiently weak
exchange gives \linftyliom\ with $\tau_i^z$ commuting with
the total magnetization.
\end{thm}

\begin{rmk}
Numerical evidence against localization in the random-field
XXZ chain~\cite{sels_dynamical_2021} concerns uniform exchange.
Our proof uses randomness on every bond.
\end{rmk}

For iid fields and iid bonds with $0<\nu\le1$, it suffices to
test for a close pair within a magnetization sector, taking
the union over sectors. Averaging over the fields controls
pairs in different sectors. The localization conclusion also
holds for the anisotropic exchange
$(J_i^x,J_i^y)=J_i(\lambda_x,\lambda_y)$ with fixed
$\lambda_x,\lambda_y\in[-1,1]$ and $h_i^x=h_i^y=0$, under the
full-spectrum bound~\eqref{eq:intro-exchange-lla}.

\emph{XYZ at arbitrary range.}
We now allow all three on-site fields of
Definition~\ref{def:intro-xyz} and arbitrary Pauli products
on intervals of at most $R$ sites in Eq.~\eqref{eq:range-window}.
This includes terms of full Hamming weight, such as
$\prod_{j\in I}\sigma_j^x$, which flips all $R$ spins when $|I|=R$.

At fixed coupling we can separate two steps. We first need
approximately conserved spins on long intervals. A spacing
bound on the original chain then lets us make them exact.

\begin{defn}[Approximate conservation on longer intervals]\label{def:intro-extensions}\leanref{def:intro-extensions}
Fix $0<k\le\infty$ and extend the chain past one end at a time,
keeping the same bounded interaction and disorder sample. On arbitrarily long
extensions $I$ of each kind, require a unitary $U_I$ whose
dressed spins obey the spatial and prefactor bounds of
$L_{k+1}$-LIOM at rate $b=1/\xi$, uniformly in $I$.
At each fixed distance from the retained end require
\begin{align}
 \|[H_I,\tau_i^z]\|&\xrightarrow[|I|\to\infty]{\mathbb P}0.
 \label{eq:intro-xyz-approx}
\end{align}
For $k=\infty$ all orders must use the same $U_I$ and $b$.
\end{defn}

For each spin we extend the chain past the farther end.
The conservation error on the extension can be made arbitrarily
small. Cutting back to the original chain costs a tail of order
$C_i e^{-bL/2}$. Dividing by the gap costs at most $e^{sL}$
when the test passes, leaving exponential decay for $2s<b$.

\begin{thm}[Exact LIOMs at range $R$]\label{thm:intro-xyz-upgrade}\leanref{thm:intro-xyz-upgrade}
Suppose the chain admits the approximately conserved spins
of Definition~\ref{def:intro-extensions}. For $0<2s<b$,
$\mathrm{LLA}_k(s)$ gives exact $L_k$-LIOM and
$RL_k$-LIOM$(a)$ for every $a>s$.
\end{thm}

If $|\gamma_L|$ decreases sufficiently fast, we can construct
the LIOMs directly. In Eq.~\eqref{eq:range-window} take independent,
uniformly bounded $h_i$ with uniformly bounded densities.
Let the $B_I,V_I$ be uniformly bounded in norm and jointly
independent of the fields. They may be mutually correlated and
depend on $L$.

\begin{thm}[Range $R$ without LLA]\label{thm:range-window}\leanref{thm:range-window}
For fixed $R$ and $|\gamma_L|=O(L^{-\rho})$, the chain
satisfies \linftyliom\ with $\xi=1$ if $2\rho>29R+11$.
\end{thm}

For any $\rho>0$ we still obtain the same locality bounds
with approximate conservation. For $0<\beta\le1$ such that
$(29R+11)\beta<2\rho$, one choice of dressed spins satisfies
almost surely for all $i,L$,
\begin{align}
 \|[H_L(\gamma_L),\tau_i^z]\|&\le 2e^{-L^\beta/96}.
 \label{eq:intro-range-error}
\end{align}

\subsubsection{The converse for robust MBL}\label{subsec:main-sharpness}

The role of the spacing assumption is clearest at $\gamma=0$.
The $\sigma_i^z$ are strictly local integrals of motion however
small the gaps. But a perturbation of norm $\Delta|\sin\theta|$
can rotate two eigenstates of spacing $\Delta$ by an angle
$\theta$. If the gap is small enough, even a perturbation
of norm $e^{-aL}$ can spoil locality. In
Sec.~\ref{sec:robust-gap-proof} we detect this rotation at
opposite ends of the chain for every labeling of the eigenstates.

\begin{thm}[Robustness and the minimum gap]\label{thm:main-robust}\leanref{thm:main-robust}
For stationary disorder with fixed boundary conditions,
$a>0$ and $0<k\le\infty$,
\begin{align}
 RL_k\text{-LIOM}(a)
 &\Longleftrightarrow L_k\text{-LIOM}\quad\text{and}\quad
 \mathrm{LLA}_k(s)\ \text{for some }0<s<a .
 \label{eq:intro-stationary-robust}
\end{align}
\end{thm}

Without stationarity we replace $\mathrm{LLA}_k(s)$ by the
bound on the minimum spacing $\Delta_L$ of $H_L$ itself,
\begin{align}
 \P\{\Delta_L<e^{-sL}\}&\le B_k(1+L)^{-k}.
 \label{eq:main-robust-gap}
\end{align}
At $k=\infty$ the same $s$ must work at every finite order.

Table~\ref{tab:intro-robust} compares the three applications.
In the XXZ row, substituting $\delta=e^{-sn}$ in
Eq.~\eqref{eq:intro-exchange-lla} gives exponential decay in
$n$ as soon as $s>s_*=\max\{\log D,(\log C)/\nu\}$.

\begin{table}[!htbp]
\caption{Spacing assumptions and localization at fixed coupling.
The last column gives the perturbation exponents $a$ for which
the same LIOM order survives.}
\label{tab:intro-robust}
\centering\small
\renewcommand{\arraystretch}{1.35}
\setlength{\tabcolsep}{3pt}
\begin{tabular*}{\linewidth}{@{\extracolsep{\fill}}lccc@{}}
\hline\hline
\textbf{Model} & \textbf{LLA law} & $\boldsymbol{L_k}$\textbf{-LIOM}
 & $\boldsymbol{RL_k}$\textbf{-LIOM}\\
\hline
MFIM & $\mathrm{LLA}_k(s)$ & Order $k$, $\xi=1/s$ & Order $k$, $a>s$\\
XXZ, all bonds random & $F(n,\delta)\le C^n\delta^\nu$
 & All orders & All orders, $a>s_*$\\
XYZ, range $R$\textsuperscript{*} & $\mathrm{LLA}_k(s)$, $2s<b$
 & Order $k$ & Order $k$, $a>s$\\
\hline\hline
\end{tabular*}
\par\smallskip
\begin{minipage}{\linewidth}
\footnotesize
MFIM and XXZ use the pinned, weak-coupling hypotheses of
Theorems~\ref{thm:intro-bounded} and~\ref{thm:intro-exchange},
respectively. For XXZ the bound holds for $n\ge n_0$ and $0<\delta<D^{-n}$.\\
\textsuperscript{*}XYZ also requires the approximately conserved
spins of Theorem~\ref{thm:intro-xyz-upgrade} at rate $b$ and order $k+1$.
\end{minipage}
\end{table}

For $k=\infty$ the first row explains why even the weaker
spacing bound may ask too much of the MFIM. Proving it would
establish stability against arbitrary perturbations at every
$a>s$. The following example shows that \linftyliom\ alone
need not give this stability.

\begin{ex}[A localized Anderson chain with zero minimum gap]\label{ex:intro-anderson}\leanref{ex:intro-anderson}
Let $h_L^{(1)}$ be the open one-particle Anderson Hamiltonian with
unit hopping and iid potentials $v_i$ uniform on $[-W,W]$,
$W>0$. Its localized orbitals, ordered by their spatial medians,
give a number-conserving diagonalizer of the free fermion chain
with \linftyliom. 

Subtract the sample mean $\bar v_L=L^{-1}\sum_i v_i$ from
each potential. This shifts the many-body Hamiltonian by
$-\bar v_L N$, where $N$ is particle number, leaving the
diagonalizer and all its spatial tails unchanged. Yet the
energy difference between the filled chain and the vacuum is
\begin{align}
 E_{\mathrm{full}}-E_{\mathrm{vac}}
 &=\Tr(h_L^{(1)}-\bar v_L\mathbf 1)=0 .
 \label{eq:intro-anderson-gap}
\end{align}
The centered fields are correlated and depend on $L$.
The chain still satisfies \linftyliom. Since
Eq.~\eqref{eq:main-robust-gap} fails for every $s,k>0$, it
fails $RL_\infty$-LIOM$(a)$ for every $a>0$.
\end{ex}

Even the orbitals can be sensitive to changes in the potential.
Avila and Ulliana~\cite[Theorem~3.8.5]{ulliana2026instanceschaosdeterministicquantum}
show that for fixed $\delta,\epsilon>0$ and sufficiently large
$L$, a change of sup norm below $\delta$ can make the weight of
every orbital at most $\epsilon$ at all but $\delta L$ sites.
The time-averaged return probability there is then at most
$\epsilon$. Their result fixes $\delta$ before taking $L$ large
and leaves stability at scale $e^{-aL}$ open.

\subsubsection{Finite-size bounds and numerical benchmarks}\label{subsec:main-finite-size}

In numerical studies of disordered spin chains, crossings of
the mean adjacent-gap ratio drift toward stronger disorder
as $L$ increases~\cite[Fig.~4]{sierant_many-body_2025}.
For the MFIM we can give an explicit disorder strength
that suffices to localize the dressed spins at a given $L$.

Consider the open MFIM with independent random variables
\begin{align}
 h_i&\sim\Unif[-1/2,1/2],\qquad J_i\sim\Unif[0.4,0.6],
 \qquad g_i\sim\Unif[9/11,1].
 \label{eq:intro-finite-law}
\end{align}
This is the disorder law used in Sec.~\ref{sec:numerics}.
The mean transverse field is $10\gamma/11$. We measure disorder
by $W=1/|\gamma|$ for $\gamma\ne0$.

\begin{prop}[Finite chains without LLA]\label{prop:intro-twenty}\leanref{prop:intro-twenty}
Fix $1\le L\le20$. For $L\ge4$, assume that
\begin{align*}
 |\gamma|&\le\frac{4.962\times10^{-6}}{L}
 \quad\text{or}\quad
 L\le10\ \text{ and }\ |\gamma|\le\frac{1.2054\times10^{-4}}{L}.
\end{align*}
For $L\le3$ there is no restriction on $\gamma$.
The open MFIM~\eqref{eq:intro-finite-law} admits an exact
diagonalizer with $\xi=2$ and nonnegative measurable prefactors $C_i$ satisfying
\begin{align}
 \P\!\left\{\max_{1\le i\le L} C_i>2\right\}&\le0.05.
 \label{eq:intro-twenty}
\end{align}
\end{prop}

Thus, with probability at least $95\%$, one eigenbasis gives
tails at most $2e^{-r/2}$ for every site, Pauli axis and radius.
At $L=10$ and $L=20$ the Lean bounds on $|\gamma|$ are
$1.2054\times10^{-5}$ and $2.481\times10^{-7}$, respectively.

A separate analytic estimate with rational arithmetic checks extends
Eq.~\eqref{eq:intro-twenty} to $|\gamma|\le0.00298/L$ for $L\le20$.
For $L\le10$ it gives $|\gamma|\le\max\{0.000435,0.00424/L\}$.
Thus $W\ge L/0.00298$ suffices through $20$ sites, with
$|\gamma|=0.000149$ at the endpoint for $L=20$.
These sufficient bounds leave the critical disorder open.

For the entropy benchmark we keep the same fields $h_i$
and bonds $J_i$ but take signed multipliers $g_i\sim\Unif[-9/11,1]$.
At $L=12$ we average the half-chain entropy over the middle
$32$ eigenstates and the disorder. We locate the first positive
$\gamma$ at which this average reaches a quarter of the Page
estimate, $(6\log 2-1/2)/4$ nats. From $20{,}949$ samples we
obtain the $95\%$ Monte Carlo confidence interval
$[0.57814,0.60831]$.

To study drift in a family known to localize, one can take
$|\gamma_L|=\gamma_* L^{-0.1/\sqrt{\log\log L}}$. The field
changes by only $3.45\%$ from $12$ to $24$ sites, yet we prove
\linftyliom\ without LLA along this sequence.

\emph{A benchmark for XXZ.}
Theorem~\ref{thm:intro-exchange} proves \linftyliom\ for
random bonds at weak exchange under
Eq.~\eqref{eq:intro-exchange-lla}. The uniform-bond case
remains open. A natural benchmark is to compare the drift
of the gap-ratio crossings for $J_i\sim\Unif[0.4,0.6]$ and
$J_i=0.5$. Using the same on-site fields, boundary conditions
and magnetization sector in both chains isolates the effect
of bond disorder on this signal of MBL.

\section{Weak Link MFIM and Multiscale Block Diagonalization}\label{sec:weaklink}

In this section, we prove a version of Theorem~\ref{thm:wl} on unconditional MBL for the MFIM with weak links, which we state as follows.
\begin{thm}[weak link model LIOMs]\label{thm:wl2}
Consider the Hamiltonian
\begin{align}
H_\Lambda=\sum_{i\in\Lambda}(h_iZ_i+g_iX_i)+\sum_{i\in\Lambda_e}J_iZ_iZ_{i+1},
\end{align}
on a finite interval $\Lambda\subset\Z$ with 
\begin{itemize}
\item i.i.d. $J_i\dsim \exp[-\exp(u_i^{-4})]$ for independent $u_i\dsim\Unif(0,1)$,

\item independent random variables $h_i$ supported in $[-1,1]$ with densities bounded by a constant $M<\infty$,
\item $g_i$ supported in $[-1,1]$, either deterministic or independent random variables.
\end{itemize}
Let $\Ex_{B_r(i)}$ denote the orthogonal projection onto operators supported in the ball $B_r(i)$ (equivalently the normalized partial trace over sites outside the ball).
There exists a unitary $U_{\Lambda}$ such that $U_{\Lambda}^\dagger H_\Lambda U_\Lambda$ is diagonal in the $Z$-basis, and finite random variables $C_i=C_i(\omega)$, $i\in\Z$, satisfying \linftyliom, such that the following hold simultaneously with probability one:
\begin{enumerate}[(i)]
\item Finite-volume LIOMs/l-bits: For the conserved operators $\tau_{i,\Lambda}:=U_\Lambda Z_iU_{\Lambda}^\dagger$, $i\in\Lambda$, and any $r\ge1$,
\begin{align}\label{eqn:local}
\|\tau_{i,\Lambda}-\Ex_{B_r(i)}\tau_{i,\Lambda}\|\le C_ie^{-cr}.
\end{align}

\item Infinite-volume LIOMs/l-bits: There is a $*$-automorphism $\alpha$ on the space of quasi-local observables for which $\tau_i:=\alpha(Z_i)$ are conserved by the infinite-volume dynamics on $\Z$ and satisfy $\tau_i^*=\tau_i$, $\tau_i^2=I$, $[\tau_i,\tau_j]=0$ for $i\ne j$, and
\begin{align}
\|\tau_i^{\pm1}-\Ex_{B_r(i)}\tau_i^{\pm1}\|&\le C_ie^{-cr},
\end{align}
for any $r\ge1$.
Additionally, $\tau_{i,\Lambda}\to\tau_i$ in norm as $\Lambda\uparrow\Z$, and the family $(\tau_i)_{i\in\Z}$ is complete in the sense that
\begin{equation}\label{eq:complete}
 C^*(\tau_i:i\in\Z) =\{O\in\mathcal A:[O,\tau_i]=0\ \forall i\in\Z\}
 \cong C(\{-1,1\}^{\Z}).
\end{equation}
i.e. every quasi-local observable $O\in\mathcal A$ commuting with all $\tau_i$'s lies in the $C^*$ algebra (norm closure of polynomials in the $\tau_i$) generated by the $\tau_i$.
Also, along every increasing exhaustion by finite intervals and any $O\in\A$,
\begin{align}\label{eq:limits}
 \alpha_\Lambda^\pm(O):=U_\Lambda^{\pm1} O U_\Lambda^{\mp1}
 \ &\xrightarrow[\Lambda\uparrow\Z]{\ \norm{\cdot}\ }\ \alpha^{\pm1}(O). 
\end{align}
\end{enumerate}
\end{thm}
We note that the $J_i$'s are always strictly positive and lie between 0 and $e^{-e}$. They are strongly concentrated near zero, so represent extremely weak (but always nonzero) bond strengths. Since the largest values of the $J_i$ are order $\Theta(1)$, arbitrarily long sequences of $\Theta(1)$ bond strengths occur in the chain. 
The cumulative distribution function for a $J_i$ is $\P[J_i\le x]=[\log\log(1/x)]^{-1/4}$ for $0\le x\le e^{-e}$, so there is a density function for $J_i$ which is integrable but unbounded near $0$.

The choice of $J_i$ distribution removes any need for a limited level attraction assumption. We use a simple but weak estimate on the eigenvalue gaps. The $J_i$'s are then taken typically so small that we can tolerate the possibly extremely small gaps in the required perturbation estimates, without any LLA assumption.

\subsection{Finite-volume LIOMs}\label{sec:finite-vol}

We first prove Theorem~\ref{thm:wl2}(i).
We construct the LIOMs using a simplified multiscale block diagonalization of $H_\Lambda$, using a variant of established multiscale frameworks for LIOMs \cite{serbyn2013local,imbrie2017local}.

\begin{figure}[htb]
\begin{tikzpicture}
\def\length{10.5cm}
\draw[->] (0,0)--(\length,0) node[right] {$i$};
\draw[->] (0,0)--(0,3) node[left] {$J_i$};
\def\vals{1,2.5,.5,2.1,.1,.25,2,1.2,.2,.23}
\foreach \v [count=\i] in \vals{
\draw[gray!50] (\i,0)--++(0,\v);
\fill[black] (\i,\v) circle (2pt);
}
\foreach\x in {2,4,7}{ 
\draw[line width=5, blue!40,xshift=-.5cm] (\x,1.7)--++(1,0);}
\foreach\x in {1,2,3,4,7,8}{
\draw[line width=5,blue!80,xshift=-.5cm] (\x,.4)--++(1,0);}

\begin{scope}[color=red]
\foreach\x in {1,3,5,6,8,9,10}{
\node at (\x,1.7) {$\times$};}
\foreach\x in {5,6,9,10}{
\node at (\x,.4) {$\times$};}
\foreach\x in {1,...,10}{
\node at (\x,2.75) {$\times$};}
\end{scope}

\node[blue,above] at (7.75,1.7) {$\cblock_1$};
\node[blue,above] at (8.75,.4) {$\cblock_2$};

\foreach \y/\i in {2.75/0,1.7/1,.4/2}{
\draw[black!70,dotted] (0,\y)--++(\length,0) node[right,black] {$a_\i$};
}
\end{tikzpicture}
\caption{For a scale $a_k$, we construct $H_k$ by setting all bonds with $J_i\le a_k$ to zero (marked with red $\times$). This separates $H_k$ into a block sum of Hamiltonians on a collection of disjoint intervals $\cblock_k=\cup_j \block_{k,j}$. 
Note that each $\block_{k,j}$ contains a collection of intervals $\block_{k-1,j'}$, so we think of intervals in $\cblock_k$ as formed from merging smaller adjacent intervals in $\cblock_{k-1}$.}\label{fig:scales}
\end{figure}
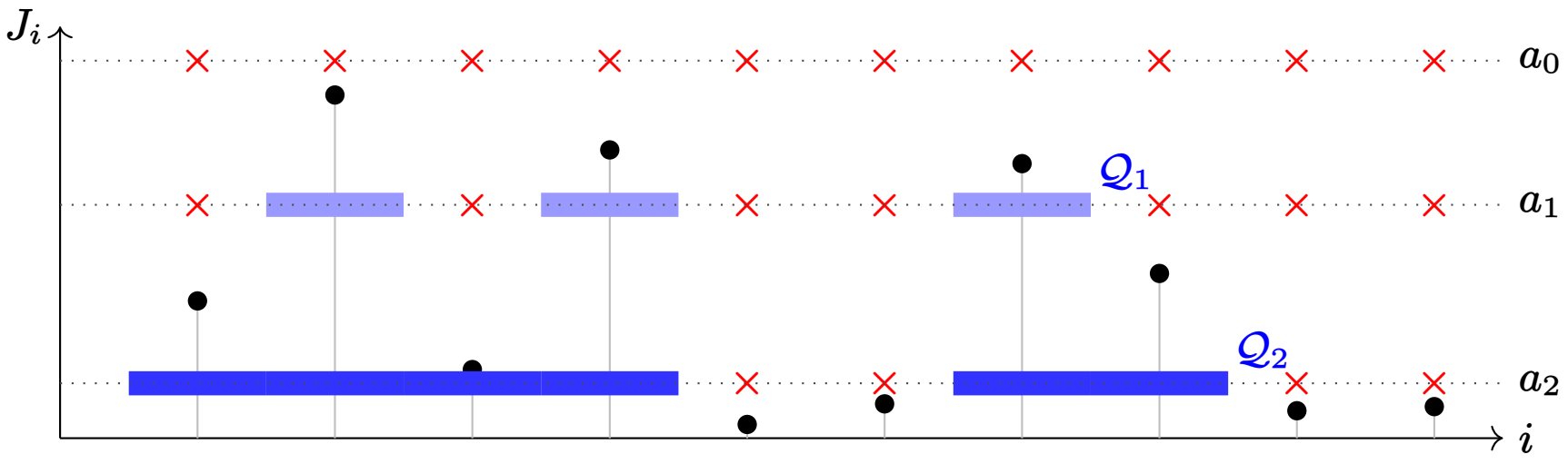

For a sequence of scales $a_0>a_1>\cdots>0$ with $a_k\to0$ to be determined in Section~\ref{subsec:parameters}, let $D_k:=\{i:J_i\le a_k\}$, and define the Hamiltonian
\begin{align}\label{eqn:Hk}
H_k:=\sum_{i\in\Lambda}(h_iZ_i+g_iX_i)+\sum_{i\in \Lambda_e\setminus D_k}J_iZ_iZ_{i+1},
\end{align}
which deletes all the bonds in $D_k$. This separates $H_k$ into a sum of Hamiltonians acting on disjoint intervals $\cblock_k=\cup_j\block_{k,j}$ (Figure~\ref{fig:scales}). Starting from $H_0$ with $a_0$ chosen larger than any $J_i$, which produces a non-interacting Hamiltonian since $D_0=\Lambda_e$, we gradually restore more and more interaction terms $J_i$ until we reach the full model $H$ in \eqref{eqn:H}. 
We will choose the scales $a_k$, along with the bond distribution $J_i$, in such a way that a perturbation estimate and probability bound can ensure going from $H_{k-1}$ to $H_k$ does not change the eigenvectors that much on average.
Since $H_0$ starts with its eigenbasis the $Z$-basis product states, this will be enough to show the localization bounds \eqref{eqn:local}.

When adding bonds to go from $H_{k-1}$ to $H_k$, there are two bad events which can make it difficult to control how much the eigenvectors change as we merge blocks: a very large block $\block_{k,j}$, since it gives large block Hilbert space dimension, and a very small eigenvalue gap for the Hamiltonian on a block, which can make the eigenvectors very sensitive to perturbations \cite{davis1970rotation,bhatia1997matrix}: 
\begin{lem}\label{lem:perturbation}
Let $A$ and $B$ be $N\times N$ self-adjoint matrices, and let $\op{gap}A:=\min_{i\ne j}|\lambda_i-\lambda_j|$ be the smallest gap between two eigenvalues of $A$, including multiplicities, and suppose that
\begin{equation}\label{eq:match-assumptions}
  \gap A=\min_{i\ne j}|\lambda_i-\lambda_j|
 \ge\delta>0,\qquad
 \norm{A-B}\le\frac{\delta}{4}.
\end{equation}
Then there is a unitary $W$ mapping an ordered (by eigenvalue) eigenbasis $\{|u_j\rangle\}_{j=1}^N$ of $A$ onto an ordered eigenbasis $\{|w_j\rangle\}_{j=1}^N$ of $B$ such that
\begin{align}\label{eq:match}
\|W-I\|\le \frac{2\sqrt{N}\|A-B\|}{\op{gap}A}.
\end{align}
Note also $W^\dagger BW$ is diagonal in an eigenbasis of $A$.
\end{lem}

\begin{proof}[Proof of Lemma~\ref{lem:perturbation}]
The proof combines Weyl's inequality and the Davis--Kahan $\sin\Theta$ theorem \cite{davis1970rotation,bhatia1997matrix}. 
Let the eigenvalues of $A$ be $\lambda_1\le\cdots\le\lambda_N$ and those of $B$ be $ \mu_1\le\cdots\le\mu_N$. We will show that for any orthonormal eigenbasis $\{|u_j\rangle\}_{j=1}^N$ of $A$ with
$A|u_j\rangle=\lambda_j|u_j\rangle$, that there
exists a unique orthonormal eigenbasis $\{|w_j\rangle\}_{j=1}^N$ of $B$
such that
\[
 B|w_j\rangle=\mu_j |w_j\rangle,\qquad
 \langle u_j|w_j\rangle>0,\qquad 1\le j\le N.
\]

Set $\gamma:=\gap A$ and $v:=\|A-B\|$.
By Weyl's inequality (or the min--max principle), 
\begin{align}
|\lambda_j-\mu_j|\le v,\quad 1\le j\le N.
\end{align}
Since $\gamma=\gap A\ge\delta$ and $v=\|A-B\|\le\delta/4$, then $\gap B\ge\delta/2$, so the ordered eigenbases are unique up to phases. 
Applying the triangle inequality also gives
\begin{equation}\label{eq:separation}
 \begin{aligned}
 |\lambda_\ell-\mu_j|
 &\ge|\lambda_\ell-\lambda_j|
 -|\lambda_j-\mu_j|\ge \gamma-v
&&(\ell\ne j).
 \end{aligned}
\end{equation}

Fix any normalized eigenvector $|\widetilde w_j\rangle$ of $B$
corresponding to the eigenvalue $\mu_j$. Since
$(A-\mu_j I)|\widetilde w_j\rangle=(A-B)|\widetilde w_j\rangle$,
by \eqref{eq:separation} we obtain a special case of the Davis--Kahan $\sin\Theta$ theorem \cite{davis1970rotation}, via
\begin{equation}\label{eq:angle}
 \begin{aligned}
 \norm{(I-|u_j\rangle\langle u_j|)\widetilde w_j}^2 =\sum_{\ell\ne j}
 |\langle u_\ell|\widetilde w_j\rangle|^2
 \le\sum_{\ell\ne j}\left\vert\frac{\lambda_\ell-\mu_j}{\gamma-v}\right\vert^2
 |\langle u_\ell|\widetilde w_j\rangle|^2
 \le\left(\frac{\norm{(A-\mu_j I)\widetilde w_j}}{\gamma-v}\right)^{2}
 \le \left(\frac{v}{\gamma-v}\right)^2.
 \end{aligned}
\end{equation}
Combining this with the hypothesis $v\le \gamma/4$ gives
\begin{equation}\label{eq:overlap}
 \begin{aligned}
 |\langle u_j,\widetilde w_j\rangle|^2
 =1-\norm{(I-|u_j\rangle\langle u_j|)\widetilde w_j}^2 \ge 1-\left(\frac{v}{\gamma-v}\right)^2
 \ge\frac89.
 \end{aligned}
\end{equation}
Since the overlap is nonzero, there is a unique normalized eigenvector $w_j$ of $B$ with eigenvalue $\mu_j$ satisfying $\langle u_j|w_j\rangle>0$. 
By \eqref{eq:overlap}, we thus obtain
\begin{equation}\label{eq:columns}
 \begin{aligned}
 \norm{w_j-u_j}^2
 =2(1-\langle u_j|w_j\rangle) \le 2(1-|\langle u_j|w_j\rangle|^2) \le\frac{2v^2}{(\gamma-v)^2}
 \le\frac{4v^2}{\gamma^2}.
 \end{aligned}
\end{equation}

Set $W:=\sum_{j=1}^N|w_j\rangle\langle u_j|$. 
Since $\{u_j\}_{j=1}^N$ and $\{w_j\}_{j=1}^N$
are orthonormal bases and $W|u_j\rangle=|w_j\rangle$, $W$ is unitary.
Moreover,
$W|u_j\rangle\langle u_j|W^\dagger =|w_j\rangle\langle w_j|$,
so $B=\sum_{j=1}^N\mu_j|w_j\rangle\langle w_j|$ is diagonal in the eigenbasis $\{u_j\}_{j=1}^N$ of $A$.
By \eqref{eq:columns}, we obtain
\begin{equation}\label{eq:HS}
 \begin{aligned}
 \norm{W-I}^2\le \|W-I\|_\hs^2
 \leq \sum_{j=1}^N\norm{(W-I)u_j}^2 =\sum_{j=1}^N\norm{w_j-u_j}^2
 \le\frac{4Nv^2}{\gamma^2},
 \end{aligned}
\end{equation}
which completes the proof of \eqref{eq:match}.
\end{proof}

For an interval $\block\in\cblock_k$, consider $H_k|_\block$ and $H_{k-1}|_\block$. Since $\block$ is formed from merging adjacent intervals in $\cblock_{k-1}$ (Figure~\ref{fig:scales}), we see that $H_{k-1}|_\block$ is a clean block sum of Hamiltonians on intervals in $\cblock_{k-1}$. Since all the bonds added in $H_k$ are $\le a_{k-1}$, then
\begin{align}\label{eqn:op-bound}
 H_k|_\block-H_{k-1}|_\block
 =\sum_{\substack{\{j,j+1\}\subset A\\a_k<J_j\le a_{k-1}}}J_jZ_jZ_{j+1},
 \qquad
\|H_k|_\block-H_{k-1}|_\block\|&\le |\block|a_{k-1}.
\end{align}
For some scales $L_k$ and $\delta_k$ to be determined in Section~\ref{subsec:parameters}, call an interval $\block\in\cblock_k$ \emph{good} or \emph{bad} as
\begin{equation}\label{ggood}
 \Good_k(A)=\{\abs \block\le L_k,\ \gap H_{k-1}|_\block\ge\delta_k\},
 \qquad \Bad_k(i)=\Good_k(\block_k(i))^c.
\end{equation}
On a good interval $\block\in\cblock_k$ and if $L_ka_{k-1}\le \delta_k/4$, Lemma~\ref{lem:perturbation} with \eqref{eqn:op-bound} gives a unitary $W_{k,\block}$ which maps an eigenbasis of $H_{k-1}|_\block$ to one of $H_k|_\block$ and such that
\begin{align}\label{eqn:W-good}
\|W_{k,\block}-I\|&\le 2\cdot 2^{L_k/2}L_ka_{k-1}/\delta_k=:\varepsilon_k.
\end{align}

For bad intervals, we will check (and later choose parameters so that) they do not occur often:
\begin{prop}[bad interval probability]\label{prop:bad}
Let $\block_k(i)$ denote the interval (which may be empty) in $\cblock_k$ containing $i$, and recall an interval $\block_k(i)$ is bad if $|\block_k(i)|>L_k$ or $\gap H_{k-1}|_{\block_k(i)}<\delta_k$.
Let $p_k=\P[J_i\le a_k]$. Then there is a constant $C_M$ and such that
\begin{align}\label{eqn:prob-bad2}
\P[|\block_k(i)|>L_k]\le 2e^{-p_kL_k/2},\quad\text{and}\quad \P[|\block_i(i)|\le L_k,\text{ and }\gap H_{k-1}|_{\block_k(i)}\le\delta_k]&\le C_M^{L_k}\delta_k^{2\cdot 4^{-L_k}},
\end{align}
and
\begin{align}\label{eqn:prob-bad}
\P[\block_k(i)\text{ is bad for \emph{some} finite $\Lambda\ni i$}]&\le 2e^{-p_kL_k/2}+L_k^2C_M^{L_k}\delta_k^{2\cdot 4^{-L_k}}.
\end{align}
\end{prop}

We postpone the proof of Proposition~\ref{prop:bad} to Section~\ref{subsec:bad}.

Now we iteratively exactly diagonalize the $H_k$, keeping track of the relations between the diagonalizing unitaries $U_k$. 
Starting with $H_0=\sum_{i\in\Lambda}(h_iZ_i+g_iX_i)$, we can diagonalize it in the $Z$-basis with a unitary $U_0$ which is a tensor product of single-site unitaries, i.e. $U_0^\dagger H_0U_0$ is diagonal.
Suppose we have a diagonalizing unitary $U_{k-1}$ which decomposes (as tensor product) over blocks in $\cblock_{k-1}$,
\begin{equation}\label{eq:old-basis}
 U_{k-1} =\bigotimes_{T\in\cblock_{k-1}}U_{k-1,T},\quad\text{with $U_{k-1}^\dagger H_{k-1}U_{k-1}$ diagonal in the $Z$ basis.}
\end{equation}
We then construct as follows a $U_k$ which decomposes over blocks in $\cblock_k$ and diagonalizes $H_k$. If $H_k|_\block=H_{k-1}|_\block$, then take $W_{k,\block}=I$.
Otherwise,
\begin{itemize}
\item On a good block $\block$ and if $k$ is large enough so that $L_ka_{k-1}\le \delta_k/4$, take $W_{k,\block}$ mapping the ordered eigenbasis of $H_{k-1}|_\block$ given by $U_{k-1}$ to one of $H_k|_\block$ as guaranteed by Lemma~\ref{lem:perturbation} and \eqref{eqn:W-good}.
\item On any other block, choose any measurable unitary $W_{k,\block}$ which maps the ordered eigenbasis of $H_{k-1}|_\block$ given by $U_{k-1}$ to one of $H_k|_\block$, without any concern for closeness to $I$. For use in Section~\ref{sec:infinite}, one can choose $W_{k,\block}$ in a fixed way: one can fix relative phases, and for degenerate eigenspaces, one can choose a deterministic rule for ordering the eigenbases, for example by projecting the computational basis ($Z$-product basis) in order onto the eigenspace and applying Gram--Schmidt orthonormalization.
\end{itemize}
For each block $A$, define
\begin{equation}\label{eq:kstep-basis}
 U_{k,\block}
 :=W_{k,\block}\bigotimes_{\substack{T\in\cblock_{k-1}\\T\subset \block}}U_{k-1,T},\quad\text{and}\quad W_k:=\bigotimes_{\block\in\cblock_k}W_{k,\block}.
\end{equation}
Then we can take
\begin{equation}\label{eq:kstep-diagonal}
 U_k:=\bigotimes_{\block\in\cblock_k}U_{k,\block}=W_kU_{k-1},\quad\text{and}\quad  U_k^\dagger H_kU_k\text{ is diagonal},
\end{equation}
since $H_k=\sum_{\block\in\cblock_k}H_k|_\block$ is a block matrix and $U_{k,\block}$ diagonalizes each block by $W_{k,\block}$ construction.
If there are enough good blocks so that $W_k\approx I$ in some sense, then $U_k$ will not be that different from $U_{k-1}$.
On any finite $\Lambda$, we will eventually reach $H_{k'}=H_\Lambda$, with corresponding final diagonalizing unitary $U_\Lambda$.

We use the bounds on good and bad blocks to show the conserved operators $\tau_{i,k}:=U_kZ_iU_k^\dagger$ at any scale $k$ are localized.
Note that $\tau_{i,k}^2=I$, $[\tau_{i,k},\tau_{j,k}]=0$, and $\op{supp}(\tau_{i,k})\subseteq \block_k(i)$, the latter since $U_k$ factors as a tensor product over the disjoint intervals in $\cblock_k$.
Since $U_k=W_kU_{k-1}$, we have
\begin{align}
\tau_{i,k}=W_k\tau_{i,k-1}W_k^\dagger.
\end{align}
If $L_ka_{k-1}\le\delta_k/4$, then \eqref{eqn:W-good} implies for a good block $\block_k(i)$,
\begin{align}\label{eqn:good-k}
\|\tau_{i,k}-\tau_{i,k-1}\|&\le 2\|I-W_{k,\block_k(i)}\| \le 2\varepsilon_k,
\end{align}
where we also used that $\|\tau_{i,k-1}\|=1$ and $\op{supp}(\tau_{i,k-1})\subseteq \block_{k-1}(i)$.

Let $\block_k(i)=\block_{k,\Lambda}(i)$ denote the block containing $i$ in $\Lambda$, and define the bad event
\begin{align}
\mathcal B_{k,i}:=\{\block_{k,\Lambda}(i)\text{ is bad in \emph{some} finite interval }\Lambda\ni i\}.
\end{align}
For a fixed scale $k_0$ to be chosen later in Section~\ref{subsec:parameters}, choose the first scale $m_i^*=m_i^*(\omega)\in\N\cup\{+\infty\}$ with $m_i^*\ge k_0$ so that $\block_{k,\Lambda}(i)$ is good for all $k\ge m_i^*$ and all finite $\Lambda\ni i$. After choosing parameters, we will show this is a.s. finite.
If $r\ge L_{m^*_i}$, take $m$ so that $L_m\le r<L_{m+1}$.
Then $m\ge m^*_i$, so $|\block_m(i)|\le L_m$ and $\block_m(i)\subseteq B_r(i)$, and so $\Ex_{B_r(i)}(\tau_{i,m})=\tau_{i,m}$; in this case then 
\begin{align}\label{eqn:tau-exp}
\|\tau_{i,\Lambda}-\Ex_{B_r(i)}\tau_{i,\Lambda}\|\le \|\tau_{i,\Lambda}-\tau_{i,m}\|+\|\Ex_{B_r(i)}\tau_{i,m}-\Ex_{B_r(i)}\tau_{i,\Lambda}\|\le 2\|\tau_{i,\Lambda}-\tau_{i,m}\|,
\end{align}
using that orthogonal projection can only decrease the norm. 
Equations~\eqref{eqn:good-k} and \eqref{eqn:tau-exp} then imply for $r\ge L_{m_i^*}$,
\begin{align}\label{eqn:4epsilon}
\|\tau_{i,\Lambda}-\Ex_{B_r(i)}\tau_{i,\Lambda}\|\le 4\sum_{k>m}\varepsilon_k.
\end{align}
If $r<L_{m^*_i}$, then we use the trivial bound $\|\tau_{i,\Lambda}-\Ex_{b_r(i)}\tau_{i,\Lambda}\|\le2$.

\subsubsection{Choosing parameters and the distribution}\label{subsec:parameters}

We finally choose the parameters $a_k,L_k,\delta_k$, and derive the choice for the distribution of the $J_i$'s.
To bound $\P[\block_k(i)\text{ bad}]$ via Proposition~\ref{prop:bad}, we need (1) $p_kL_k$ large and $C_M^{L_k}\delta_k^{2/4^{L_k}}$ small. From Eq.~\eqref{eqn:W-good}, we need (2) $\varepsilon_k=2\cdot 2^{L_k/2}L_ka_{k-1}/\delta_k$ small, as well as $L_ka_{k-1}\le\delta_k/4$.

Let $s_k=1/p_k$ represent the average length of intervals in $\cblock_k$, to be chosen at the end.
\begin{enumerate}
\item To get $L_kp_k=L_k/s_k\gg1$ as $s_k\to\infty$, take for example $L_k=s_k^2$, which gives $\P[|\block_k(i)|>s_k^2]\le 2e^{-s_k/2}$ by \eqref{eqn:prob-bad2}.
For the remaining term in \eqref{eqn:prob-bad}, take $\delta_k=\exp[-c_1^{L_k}]$ with $c_1>4$, so 
\begin{align}
L_k^2C_M^{L_k}\delta_k^{2\cdot 4^{-L_k}}=L_k^2\exp\left[L_k\log C_M-2(c_1/4)^{L_k}\right]\to0.
\end{align}

\item For $\varepsilon_k=o(1)$, we need $\log\log(1/a_{k-1})\gg L_k=s_k^2$. We may take $\log\log(1/a_{k-1})=s_{k-1}^4$, i.e. $a_{k-1}=\exp[-\exp(s_{k-1}^4)]$, as long as $s_{k-1}^4\gg s_k^2$. This makes $\varepsilon_k$ extremely small and summable over $k$. 

\item Finally, we need to make the error bound \eqref{eqn:4epsilon} summable with sufficiently small tails. Since we also need $s_{k-1}^4\gg s_k^2$, we take a simple choice $s_k=k+1$, the $+1$ just so $s_1>1$ so not all bonds are simply deleted.
This gives in total
\begin{align}\label{eqn:parameters}
p_k=\frac{1}{k+1},\quad L_k=(k+1)^2,\quad \delta_k=\exp[-c_1^{(k+1)^2}],\quad a_k=\exp[-e^{(k+1)^4}],
\end{align}
and
\begin{align}\label{eqn:epsilonk}
\varepsilon_k&=2\cdot 2^{(k+1)^2/2}(k+1)^2\exp[c_1^{(k+1)^2}-e^{k^4}]\le e^{-L_k},
\end{align}
for sufficiently large $k$ (the last inequality is very weak but will be sufficient). Define (deterministic) $k_0$ so that for $k\ge k_0$ we have $\varepsilon_k\le e^{-L_k}$ and $L_ka_{k-1}\le\delta_k/4$.
\end{enumerate}

The exponential LIOM decay and tail probability bound on $C_i$, and $J_i$ distribution choice follow from the parameter choices as follows.
\begin{itemize}[leftmargin=*]
\item Equation~\eqref{eqn:4epsilon}, with $m$ chosen so that $L_m=s_m^2=(m+1)^2\le r$ and $L_{m+1}>r$, becomes for $m$ sufficiently large
\begin{align}
\|\tau_{i,\Lambda}-\Ex_{B_r(i)}\tau_{i,\Lambda}\|\le 4\sum_{k>m}e^{-L_k}\le Ke^{-L_{m+1}}\le Ke^{-r},\quad \text{for}\quad r\ge L_{m_i^*}.
\end{align}
Recalling $m_i^*\ge k_0$ so \eqref{eqn:epsilonk} holds, combining the cases $r\ge L_{m_i^*}$ and $r<L_{m_i^*}$ gives 
\begin{align}
\|\tau_{i,\Lambda}-\Ex_{B_r(i)}\tau_{i,\Lambda}\|\le C_ie^{-r},\quad C_i=\max\{K,2e^{L_{m_i^*}}\}.
\end{align}

\item For the tail bounds on the $C_i$, note from 1 and 2 and the parameter choices, we have
\begin{align}\label{eqn:bad-exp-final}
\P[\block_k(i)\text{ is bad for \emph{some} finite $\Lambda\ni i$}]&\le Ke^{-c\sqrt{L_k}}\le K'e^{-ck}.
\end{align}
The probabilities are summable, so Borel--Cantelli implies there is a scale $m_i^*=m_i^*(\omega)<\infty$ so that all $\block_k(i)$ are good for all finite $\Lambda$ and all $k\ge m_i^*$ a.s. 
Then
\begin{align}\label{iv:radius}
\P[C_i>t]&\le \P[2e^{L_{m_i^*}}>t] \le \P[m_i^*+1>\sqrt{\log(t/2)}]\le  C'e^{-c'\sqrt{\log t}},
\end{align}
using a union bound with \eqref{eqn:bad-exp-final} since if $m_i>t'$ then some scale $\ge t'$ is bad.
\end{itemize}
Since $\P[J_i\le a_k]=p_k$ for $k=0,1,2,\ldots$, we can take the cumulative distribution function (CDF) $\P[J_i\le x]=[\log\log(1/x)]^{-1/4}$, which is the CDF for $\exp[-\exp(u_i^{-4})]$ with $u_i\dsim\Unif(0,1)$. Modulo the proof of Proposition~\ref{prop:bad} in the next section, this finishes the proof of \eqref{eqn:local}.  
\qed

\subsubsection{Proof of Proposition~\ref{prop:bad}}\label{subsec:bad}

In this section, we prove Proposition~\ref{prop:bad} on the probability of a bad interval $\block\in\cblock_k$.

\begin{lem}[block size estimate]\label{lem:blocksize}
Consider the Hamiltonian $H_k$ defined in \eqref{eqn:Hk} with i.i.d. bond strengths $J_i$. Let $p_k:=\P[J_i\le a_k]$, and let $\block_k(i)$ denote the interval (which may be empty) in $\cblock_k$ containing $i$. Then for any integer $L\ge1$ and $i\in\Lambda$,
\begin{align}
\P[|\block_k(i)|>L]&\le 2e^{-p_kL/2}.
\end{align}
\end{lem}
\begin{proof}
An interval $\block_k(i)$ of length $>L$ implies there are at least $L/2$ bonds on either the left or right of $i$ which are all $>a_k$. Thus
$\P[|\block_k(i)|>L]\le 2(1-p_k)^{L/2}\le 2e^{-p_kL/2}$. Note this event is bounded the same way for any $\Lambda$.
\end{proof}

The following gap estimate follows standard methods used for random operators.
\begin{lem}[gap estimate]\label{lem:gap-first}
Let $K(h)=\sum_{i=1}^nh_iZ_i+K_0$ on $\mathcal H_{[1,n]}$, for independent $h_i\in[-1,1]$ with densities bounded by $M$, and $K_0$ hermitian and independent of the $h_i$, with $\|K_0\|\le2n$. Let $\op{gap}K:=\min_{i\ne j}|\lambda_i-\lambda_j|$ be the smallest gap between two eigenvalues of $K$, including multiplicities. Then for $0<\delta\le 1$,
\begin{align}\label{eqn:gap}
\P[\op{gap}K\le\delta|K_0]&\le\min\{1,5e^2n4^n(4M)^n\delta^{2/4^n}\}\le C_M^n\delta^{2/4^n}. 
\end{align}
\end{lem}
\begin{proof}
Fix $K_0$. We compare $K(h)$ for general random $h$ in the lemma to a random Hamiltonian $K(\tilde h)$ with a specific $\tilde h$ which is easy to analyze. The Hamiltonian $K(\tilde h)$ will be chosen so that the discriminant $\Delta:=\prod_{i<j}(\lambda_i-\lambda_j)^2$ of its characteristic polynomial is easy to bound away from zero, which gives a bound on the eigenvalue gaps. 

Let $u_i$ be i.i.d. $\Unif[-2,2]$ random variables and independent of $t\dsim\Unif[-1,1]$, and set $\tilde h_i:=u_i+2^{-i}t$, which produces the Hamiltonian 
\begin{align}
K(\tilde h)=\sum_{i=1}^nu_iZ_i+K_0+t\sum_{i=1}^n2^{-i}Z_i.
\end{align}
Define the event $E:=\{\op{gap}K\le\delta\}\subseteq[-1,1]^n$, so we want to compare $\P_h[E]$ for the random $h$ in the lemma to $\P_{\tilde h}[E]$. First, since $h_i$ are independent with densities bounded by $M$, then $\P[E]\le M^n|E|$. For $\tilde h_i$, note that for fixed $t$, $\tilde h\in E$ iff $u\in E-(2^{-1}t,\ldots,2^{-n}t)\subset[-2,2]^n$, and the joint density of $u=(u_1,\ldots,u_n)$ is just $4^{-n}$ on $[-2,2]^n$. Thus conditioning on $t$,
\begin{align}
\P[\tilde h\in E|t]=\P[u\in E-(2^{-1}t,\ldots,2^{-n}t)|t]=4^{-n}|E|,
\end{align}
which implies
\begin{align}\label{eqn:gapK-h}
\P_h[\op{gap}K\le\delta]&\le (4M)^{n}\P_{\tilde h}[\op{gap}K\le\delta].
\end{align}

To bound $\P_{\tilde h}[\op{gap}K\le\delta]$, condition on $u$, and consider
\begin{align}
K_t:=A+tD,\quad\text{for}\quad A:=\sum_{i=1}^nu_iZ_i+K_0,\quad D:=\sum_{i=1}^n2^{-i}Z_i.
\end{align}
The matrix $D$ has $Z$-basis eigenvectors $\otimes_{i=1}^n|s_i\rangle$ for $s_i\in\{\pm1\}^n$, and $2^n$ distinct eigenvalues $\sum_{i=1}^n2^{-i}s_i$, which are evenly spaced by $2^{-n+1}$ since $\{\sum_i2^{n-i}(1-s_i)/2\}=\{0,\ldots,2^n-1\}$.
Next we estimate the discriminant of $K_t$, $\Delta(t)=\prod_{i<j}(\lambda_i(t)-\lambda_j(t))^2$, which is a polynomial in $t$ since $\det(\lambda-K_t)$ is a polynomial in $t$.
We claim the degree of $\Delta(t)$ is $N:=2^n(2^n-1)$.
For a Hermitian matrix $T$, let
\begin{equation}\label{eq:discriminant}
 \Disc T:=\prod_{1\le j<l\le 2^n}(\lambda_j(T)-\lambda_l(T))^2,
\end{equation}
so that $\Delta(t)=\Disc K_t$.
Since $\Disc T$ is a homogeneous polynomial of degree $N$ in the entries of $T$, for $t\ne0$,
\begin{align}
\Delta(t)=t^N\Disc(t^{-1}A+D),
\end{align}
with $\Disc(D+t^{-1}A)$ a polynomial in $t^{-1}$ with constant term ($t^{-1}=0$) just $\Disc D$.
Thus the coefficient on $t^N$ is 
\begin{align}
 a=\Disc D
 =\prod_{m=1}^{2^n-1}\left(\frac{2m}{2^n}\right)^{2(2^n-m)}>0,\label{eq:lead-product}
\end{align}
using the explicit eigenvalues of $D$.
In particular, $a>0$ so the degree of $\Delta(t)$ is $N=2^n(2^n-1)$.

If $\Delta(t)=a\prod_{i=1}^N(t-z_i)$ over $\C$ and $|\Delta(t)|\le\eta$ for some $t$, then there is some $i$ so that $|t-z_i|\le(\eta/a)^{1/N}$. Each $z_i$ thus allows an interval of length $2(\eta/a)^{1/N}$ where $|\Delta(t)|$ can be small, so a union bound over the $N$ $z_i$'s shows
\begin{align}\label{eqn:small-discr}
|\{t:|\Delta(t)|\le\eta\}|&\le 2N\left(\frac{\eta}{a}\right)^{1/N}.
\end{align}
So we want to lower bound the leading order coefficient $a$ of $\Delta(t)$ from \eqref{eq:lead-product} and choose an appropriate $\eta$.

Since $\log(2^n)!\ge\int_1^{2^n}\log x\,dx$,
\begin{align}
 \sum_{m=1}^{2^n-1}\log(2^n/m)&=2^n\log 2^n-\log(2^n!)\le 2^n-1,\label{eq:factorial}\\
 \frac{\log a}N&=\log2-\frac2N\sum_{m=1}^{2^n-1}(2^n-m)\log(2^n/m)
              \ge\log2-2.\label{eq:lead-bound}
\end{align}

Now we choose $\eta$.
For $|t|\le1$, $\norm{A+tD}\le 2n+2n+1\le5n$. Thus
\begin{equation}\label{eq:pair-bound}
 |\lambda_j(A+tD)-\lambda_\ell(A+tD)|
 \le 2\norm{A+tD}\le 10n,\qquad 1\le j<\ell\le 2^n.
\end{equation}
If $\gap(A+tD)\le\delta$, at least one pair of eigenvalues differs by at most
$\delta$. Then by \eqref{eq:pair-bound}, we obtain
\begin{equation}\label{eq:discgap}
|\Disc(A+tD)|\le \delta^2(10n)^{2^n(2^n-1)-2} =\delta^2(10n)^{N-2}=:\eta.
\end{equation}
Since $t$ is uniform on $[-1,1]$, by \eqref{eq:discgap} and \eqref{eqn:small-discr},
we obtain
\begin{equation}\label{eq:conditional-t}
 \begin{aligned}
 \Pp_t(\gap(A+tD)\le\delta|u)\le\frac12|\{t:|\Delta(t)|\le\eta\}|\le N(\eta/a)^{1/N}.
 \end{aligned}
\end{equation}
Applying the lower bound on $a$ from \eqref{eq:lead-bound}, we obtain
\begin{equation}\label{eq:root-bound}
 N(\eta/a)^{1/N}
 \le \frac{e^2}{2}N(10n)^{1-2/N}\delta^{2/N}
 \le 5e^2 nN\delta^{2/N}.
\end{equation}
Recall $E=\{x\in[-1,1]^n:\gap K(x)\le\delta\}$. Integrating
\eqref{eq:conditional-t} over the random $u$ and using \eqref{eq:root-bound} gives
\begin{equation}\label{eq:aux-gap}
\P(\widetilde h\in E)\le \P_{\tilde h}[\op{gap}K\le\delta]\le 5e^2 nN\delta^{2/N}.
\end{equation}
Applying \eqref{eqn:gapK-h} and $N\le4^n$ for $0<\delta\le1$, we obtain \eqref{eqn:gap}.
\end{proof}

The proof of Proposition~\ref{prop:bad} then follows by taking a union bound. The large block bound in Lemma~\ref{lem:blocksize} applies to all $\Lambda$. For the gap probability bound Lemma~\ref{lem:gap-first}, consider the event $\block\ni i$ is bad for some finite $\Lambda$ and $|\block|\le L_k$, i.e. $\gap H_{k-1}|_\block<\delta_k$ for some finite $\Lambda$. There are at most $\sum_{n\le L_k}n\le L_k^2$ intervals containing $i$ of length at most $L_K$, so applying Lemma~\ref{lem:gap-first} with $n=|\block|\le L_k$ to each of these intervals gives the $L_k^2$ factor on the second term in \eqref{eqn:prob-bad}.

\subsection{Infinite-volume LIOMs}\label{sec:infinite}
In this section, we prove Theorem~\ref{thm:wl2}(ii) concerning infinite-volume LIOMs. The construction is obtained by taking the limit $\Lambda\uparrow\Z$ for the finite-volume LIOMs from Section~\ref{sec:finite-vol}. We define finite-volume maps $\alpha_\Lambda(O)=U_\Lambda OU_\Lambda^\dagger$ and $\alpha^{-1}_\Lambda(O)=U_\Lambda^\dagger OU_\Lambda$ for self-adjoint operators $O$, and show the sequences are Cauchy as $\Lambda\uparrow\Z$, which gives infinite-volume maps $\alpha,\beta$ which are inverses. We then prove completeness of the infinite-volume LIOMs $\tau_i=\alpha(Z_i)$.

We consider the Hamiltonian \eqref{eqn:H} with random weak links.
For finite $S\subset\Z$, let
\begin{equation}\label{iv:algebra}
 \mathcal A_S=\mathcal B\Big(\bigotimes_{i\in S}\C^2\Big),\qquad
 \mathcal A_{\rm loc}
 =\bigcup_{\substack{S\subset\Z\\ |S|<\infty}}\mathcal A_S,
 \qquad
 \mathcal A=\overline{\mathcal A_{\rm loc}}^{\,\norm{\cdot}},
\end{equation}
so $\mathcal A_S$ consists of observables supported in $S$, $\mathcal A_{\rm loc}$ consists of local observables supported on some finite set, and $\mathcal A$ is the quasi-local algebra of observables.
For $S\subseteq T$, identify $O\in\mathcal A_S$ with
$O\otimes I_{T\setminus S}$. Let $B_r(S)=\bigcup_{i\in S}([i-r,i+r]\cap\Z)$.

Set $R_i:=L_{m_i^*}$ for $m_i^*\ge k_0$ as in Section~\ref{subsec:parameters}; then a.s. $Q_{k,\Lambda}(i)$ is good for all $k\ge m_i^*$ and all finite $\Lambda\ni i$, and
\begin{align}\label{iv:regular}
|\block|\le L_k,\quad\text{and}\quad\|W_{k,\block}-I\|\le\varepsilon_k\le e^{-L_k}.
\end{align}

\subsubsection{Cauchy estimate}

Fix $O\in\mathcal A_S$, $\varnothing\ne S\subseteq\Lambda$.
Write $U_{k,\Lambda}$ for $U_k$ in \eqref{eq:kstep-diagonal}, and define the finite-volume maps
\begin{equation}\label{iv:maps}
 \alpha_{k,\Lambda}^\pm(O)
 =U_{k,\Lambda}^{\pm1}OU_{k,\Lambda}^{\mp1},
 \qquad
 \alpha_\Lambda^\pm(O)
 =U_\Lambda^{\pm1}OU_\Lambda^{\mp1}.
\end{equation}
For fixed $\Lambda$, $a_{k-1}<J_j$
for all $j\in\Lambda_e$ and all sufficiently large $k$.
Then $H_{k-1}=H_k=H_\Lambda$, $W_k=I$
and $\alpha_{k,\Lambda}^\pm=\alpha_\Lambda^\pm$.
From \eqref{eq:kstep-diagonal}, we see
\begin{align}
 \alpha_{k,\Lambda}^+(O)
 &=W_k\alpha_{k-1,\Lambda}^+(O)W_k^*,
 \label{iv:forward}\\
 \alpha_{k,\Lambda}^-(O)
 &=\alpha_{k-1,\Lambda}^-(W_k^*OW_k).
 \label{iv:backward}
\end{align}
Also by \eqref{eq:kstep-diagonal},
$\alpha_{k-1,\Lambda}^+(O)$ is supported on
the $(k-1)$-blocks meeting $S$.
Each such block is contained in a $k$-block meeting $S$.
Hence
\[
 [W_{k,\block},O]
 =[W_{k,\block},\alpha_{k-1,\Lambda}^+(O)]=0
 \qquad\text{if }\block\cap S=\varnothing.
\]
Let $L_k\ge\max_{i\in S}R_i$.
Using
$\norm{VXV^*-X}=\norm{[V-I,X]}\le2\norm{V-I}\norm X$
for each remaining factor $V$,
by \eqref{iv:regular}, \eqref{iv:forward}
and \eqref{iv:backward} we obtain
\begin{equation}\label{iv:step}
 \norm{\alpha_{k,\Lambda}^\pm(O)
 -\alpha_{k-1,\Lambda}^\pm(O)}
 \le 2\norm O
 \sum_{\substack{\block\in\cblock_k\\ \block\cap S\ne\varnothing}}
 \norm{W_{k,C}-I}
 \le 2|S|\norm O e^{-L_k}.
\end{equation}

Fix $r\ge\max_{i\in S}R_i$ and take $L_m\le r<L_{m+1}$.
By the definition of $R_i$, $\max_{i\in S}R_i\le L_m$.
Since $\sum_{k>m}e^{-L_k}<2e^{-r}$,
from \eqref{iv:step} we obtain
\begin{equation}\label{iv:tail}
 \sup_{\Lambda\supseteq S}
 \norm{\alpha_\Lambda^\pm(O)-\alpha_{m,\Lambda}^\pm(O)}
 \le 2|S|\norm O\sum_{k>m}e^{-L_k}
 \le 4|S|\norm O e^{-r}.
\end{equation}

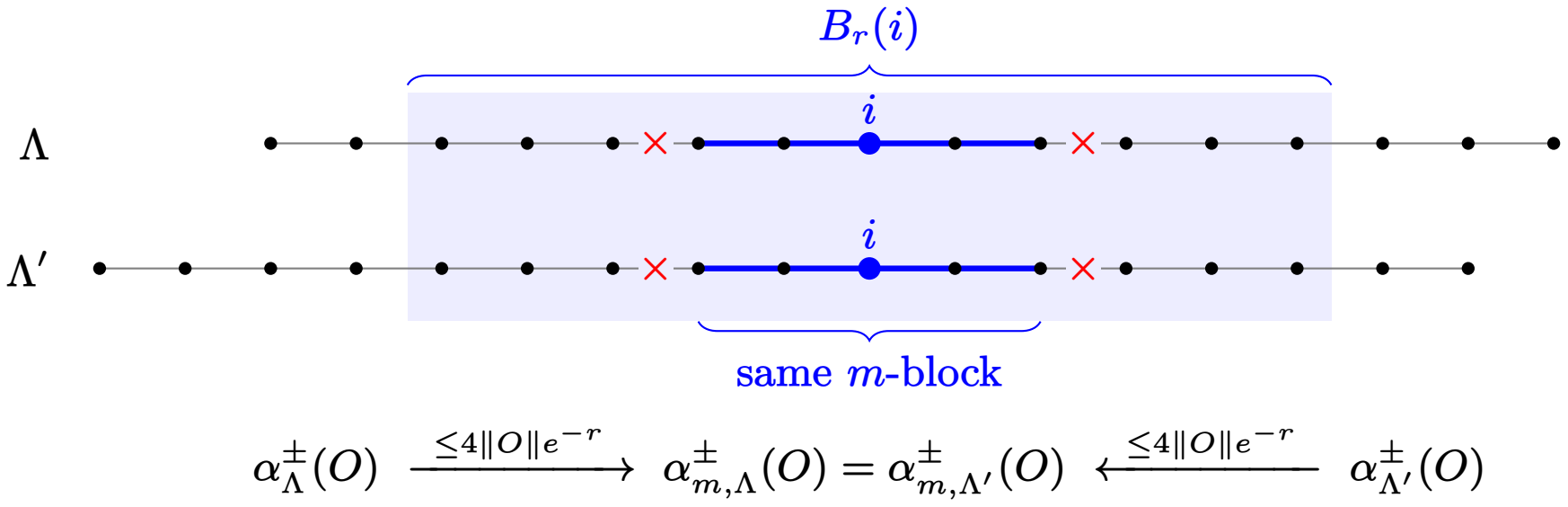
\begin{figure}[htbp]
\centering
\begin{tikzpicture}[x=.63cm,y=.78cm,font=\small]
 \definecolor{ivblue}{RGB}{0,0,255}
 \definecolor{ivred}{RGB}{255,0,0}
 
 \fill[ivblue!7] (-5.4,-1.67) rectangle (5.4,.48);

 \draw[decorate,decoration={brace,amplitude=4pt},ivblue]
  (-5.4,.55)--(5.4,.55)
  node[midway,above=4pt] {$B_r(i)$};

 \foreach \y/\a/\b/\name in
 {0/-7/8/\Lambda,-1.18/-9/7/\Lambda'}{
  \node[anchor=east] at (-9.4,\y) {$\name$};
  \draw[gray] (\a,\y)--(\b,\y);
  \draw[ivblue,very thick] (-2,\y)--(2,\y);

  \foreach \x in {\a,...,\b}
   \fill (\x,\y) circle(1.35pt);

  \fill[ivblue] (0,\y) circle(2.35pt)
   node[above=1pt] {$i$};

  \foreach \x in {-2.5,2.5}
   \node[ivred,fill=ivblue!7,inner sep=0pt]
   at (\x,\y) {$\times$};
 }

 \draw[decorate,
 decoration={brace,mirror,amplitude=4pt},ivblue]
  (-2,-1.68)--(2,-1.68)
  node[midway,below=4pt] {same $m$-block};

 \node at (0,-2.98)
  {$\alpha_\Lambda^\pm(O)\
    \xrightarrow{\ \le 4\norm O e^{-r}\ }\
    \alpha_{m,\Lambda}^\pm(O)=\alpha_{m,\Lambda'}^\pm(O)\
    \xleftarrow{\ \le 4\norm O e^{-r}\ }\
    \alpha_{\Lambda'}^\pm(O)$};
\end{tikzpicture}
\caption{For $S=\{i\}$, the two cuts determine the same block
in both volumes. The arrows show the bounds in \eqref{iv:tail}.}
\label{iv:fig}
\end{figure}

Let $\Lambda,\Lambda'\supseteq B_r(S)$.
Fix $i\in S$.
If $[a,b]$ is the $m$-block of $i$ in $\Lambda$,
by \eqref{iv:regular},
\[
 b-a+1\le L_m\le r,\qquad
 [a-1,b+1]\subseteq B_r(i)
 \subseteq\Lambda\cap\Lambda'.
\]
In particular, $J_{a-1},J_b\le a_m$ and
$J_j>a_m$ for $a\le j<b$.
Hence $[a,b]$ is the $m$-block of $i$ in both volumes
(Figure~\ref{iv:fig}).
All cuts and bases in $[a,b]$ agree up to step $m$.

By \eqref{eq:kstep-diagonal} and \eqref{iv:maps},
we obtain
\begin{equation}\label{iv:agree}
 \alpha_{m,\Lambda}^\pm(O)
 =\alpha_{m,\Lambda'}^\pm(O)
 \in\mathcal A_{B_r(S)}.
\end{equation}
By \eqref{iv:tail} and \eqref{iv:agree}, we obtain the Cauchy estimate
\begin{equation}\label{iv:compare}
 \begin{aligned}
 \norm{\alpha_\Lambda^\pm(O)-\alpha_{\Lambda'}^\pm(O)}
 &\le \norm{\alpha_\Lambda^\pm(O)-\alpha_{m,\Lambda}^\pm(O)}
 +\norm{\alpha_{\Lambda'}^\pm(O)-\alpha_{m,\Lambda'}^\pm(O)}\\
 &\le 8|S|\norm O e^{-r}.
 \end{aligned}
\end{equation}

\subsubsection{Infinite-volume limit}

By \eqref{iv:compare}, for $O\in\mathcal A_S$ we have
\begin{equation}\label{iv:cauchy}
 \lim_{r\to\infty}\ \sup_{\Lambda,\Lambda'\supseteq B_r(S)}
 \norm{\alpha_\Lambda^\pm(O)-\alpha_{\Lambda'}^\pm(O)}=0.
\end{equation}
Thus $\{\alpha_\Lambda^\pm(O)\}_\Lambda$
is Cauchy in $\mathcal A$.
By \eqref{iv:algebra} and \eqref{iv:cauchy},
we can define on $\mathcal A_{\rm loc}$
\begin{equation}\label{iv:local-limits}
 \alpha(O)=\lim_{\Lambda\uparrow\Z}\alpha_\Lambda^+(O),
 \qquad
 \beta(O)=\lim_{\Lambda\uparrow\Z}\alpha_\Lambda^-(O).
\end{equation}
Every increasing exhaustion of $\Z$ contains $B_r(S)$ eventually.
Hence \eqref{iv:local-limits} is independent of the exhaustion.

Identify $U_\Lambda$ with
$U_\Lambda\otimes I_{\Z\setminus\Lambda}$.
By \eqref{iv:local-limits},
$\alpha$ and $\beta$ are linear isometries.
Extend both to $\mathcal A$ by \eqref{iv:algebra}.

For $O\in\mathcal A$, $P\in\mathcal A_{\rm loc}$,
\begin{equation}\label{iv:density}
 \limsup_{\Lambda\uparrow\Z}
 \norm{\alpha_\Lambda^+(O)-\alpha(O)}
 \le 2\norm{O-P}
 +\lim_{\Lambda\uparrow\Z}
 \norm{\alpha_\Lambda^+(P)-\alpha(P)}
 =2\norm{O-P}.
\end{equation}
The same estimate holds for $\alpha_\Lambda^-$ and $\beta$.
Taking the infimum over $P$ in \eqref{iv:density}, we obtain
\begin{equation}\label{iv:limits}
 \alpha_\Lambda^+(O)\longrightarrow\alpha(O),
 \qquad
 \alpha_\Lambda^-(O)\longrightarrow\beta(O)
 \qquad(O\in\mathcal A).
\end{equation}

Since
$\alpha_\Lambda^+(OP^*)=\alpha_\Lambda^+(O)\alpha_\Lambda^+(P)^*$,
by \eqref{iv:limits} we have
$\alpha(OP^*)=\alpha(O)\alpha(P)^*$.
Applying \eqref{iv:limits} to $\beta(O)$ and $O$, we obtain
\begin{equation}\label{iv:inverse}
 \norm{\alpha(\beta(O))-O}
 =\lim_{\Lambda\uparrow\Z}
 \norm{\alpha_\Lambda^+(\beta(O))-O}
 =\lim_{\Lambda\uparrow\Z}
 \norm{\beta(O)-\alpha_\Lambda^-(O)}=0.
\end{equation}
Interchanging $+$ and $-$, we have $\beta(\alpha(O))=O$.
Since $\alpha(I)=I$,
$\alpha$ is a $*$-automorphism with $\alpha^{-1}=\beta$.

Taking $\Lambda=[-n,n]$ in \eqref{iv:limits},
we get the measurability of $\alpha^{\pm1}(O)$.

\subsubsection{Locality}

Fix finite $F\subseteq T$ and $O\in\mathcal A_T$.
Let $V_\eta |u\rangle:=|u\rangle\otimes |\eta\rangle$,
where $\{|\eta\rangle\}_{\eta\in\{\pm1\}^{T\setminus F}}$ is the $Z$-product basis on $T\setminus F$.
On identifying $P\in\mathcal A_F$ with
$P\otimes I_{T\setminus F}$, we have
\begin{equation}\label{iv:partial}
 \Ex_F O
 =2^{-|T\setminus F|}\Tr_{T\setminus F}(O)
 =2^{-|T\setminus F|}\sum_\eta V_\eta^*OV_\eta
 \in\mathcal A_F.
\end{equation}
Adding one site to $T$ doubles both the sum
and the number of terms.
Since $V_\eta^*V_\eta=I$, $\norm{\Ex_F O}\le\norm O$.
Thus $\Ex_F$ extends to $\mathcal A$.

For $P\in\mathcal A_F$, $V_\eta^*PV_\eta=P$.
By \eqref{iv:partial}, for any $O\in\mathcal A$ we obtain
\begin{equation}\label{iv:contract}
 \norm{O-\Ex_F O}
 =\norm{(O-P)-\Ex_F(O-P)}
 \le2\norm{O-P}.
\end{equation}

Fix $O\in\mathcal A_S$ and
$\max_{i\in S}R_i\le L_m\le r<L_{m+1}$.
By \eqref{iv:regular} and \eqref{eq:kstep-diagonal},
$\alpha_{m,\Lambda}^\pm(O)\in\mathcal A_{B_r(S)}$
for every $\Lambda\supseteq S$.

Take $F=B_r(S)$ and $P=\alpha_{m,\Lambda}^\pm(O)$
in \eqref{iv:contract}.
By \eqref{iv:tail} and \eqref{iv:limits}, we obtain
\begin{equation}\label{iv:local}
 \norm{\alpha(O)-\Ex_{B_r(S)}\alpha(O)}
 \le 8|S|\norm O e^{-r}
 \qquad(\alpha=\alpha_\Lambda^\pm\ \text{or }\alpha^{\pm1}).
\end{equation}

For $r<\max_{i\in S}R_i$, use the bound $2\norm O$. Recalling $C_i=\max\{K,2e^{R_i}\}\ge 2e^{R_i}$, by \eqref{iv:radius} and \eqref{iv:local} we obtain
\begin{align}
 \norm{\alpha(Z_i)-\Ex_{B_r(i)}\alpha(Z_i)}
 &\le C_i e^{-r}, 
 \qquad
 \sup_i\E[(\log C_i)^q]<\infty
 \quad(q>0),
 \label{iv:site}\\
 \E\norm{\alpha(O)-\Ex_{B_r(S)}\alpha(O)}
 &\le 8|S|\norm O e^{-r}
 +2\norm O\sum_{i\in S}\Pp(R_i>r)
 \le K|S|\norm O e^{-c\sqrt r}.
 \label{iv:mean}
\end{align}

\subsubsection{Conservation and completeness}

Let $\tau_i=\alpha(Z_i)$.
By \eqref{iv:limits},
\begin{equation}\label{iv:lioms}
 \tau_i=\lim_{\Lambda\uparrow\Z}\tau_{i,\Lambda},
 \qquad
 \tau_i^*=\tau_i,\quad
 \tau_i^2=I,\quad
 [\tau_i,\tau_j]=0.
\end{equation}

The interaction in \eqref{eqn:H} is bounded and of finite range.
Using the infinite-volume dynamics $\sigma_t$ constructed in \cite[Theorem~3.1]{nachtergaele2010lieb},
for $O\in\mathcal A$ and $t\in\R$,
\begin{equation}\label{iv:dynamics}
 \sigma_t^\Lambda(O)
 =e^{\mathrm i tH_\Lambda}Oe^{-\mathrm i tH_\Lambda}
 \xrightarrow[\Lambda\uparrow\Z]{\ \norm{\cdot}\ }
 \sigma_t(O).
\end{equation}

Since $[H_\Lambda,\tau_{i,\Lambda}]=0$,
$\sigma_t^\Lambda(\tau_{i,\Lambda})=\tau_{i,\Lambda}$.
By \eqref{iv:lioms} and \eqref{iv:dynamics}, we obtain
\begin{equation}\label{iv:conserve}
 \norm{\sigma_t(\tau_i)-\tau_i}
 \le\norm{\sigma_t(\tau_i)-\sigma_t^\Lambda(\tau_i)}
 +2\norm{\tau_i-\tau_{i,\Lambda}}
 \longrightarrow0.
\end{equation}
By \eqref{iv:site} and \eqref{iv:conserve}, we obtain
$\sigma_t(\tau_i)=\tau_i$ and
$\norm{\tau_i-\Ex_{B_r(i)}\tau_i}\le C_i e^{-r}$.

Let $\mathcal D=C^*(Z_i:i\in\Z)$, and let $O\in\mathcal A$ be such that $[O,Z_i]=0$ for all $i$.
For finite $F\subset\Z$, by \eqref{iv:partial} and continuity,
\begin{equation}\label{iv:partial-Z}
 [\Ex_F O,Z_i]=\Ex_F[O,Z_i]=0
 \qquad(i\in F).
\end{equation}

Let $Z_i |\eta\rangle=\eta_i |\eta\rangle$ on $F$.
For $\eta\ne\xi$, choose $i\in F$ with $\eta_i\ne\xi_i$.
By \eqref{iv:partial-Z},
\begin{equation}\label{iv:entry}
 (\xi_i-\eta_i)\langle \eta|\Ex_F O)|\xi\rangle
 =\langle \eta|[\Ex_F O,Z_i]|\xi\rangle=0.
\end{equation}
Thus $\Ex_F O\in C^*(Z_i:i\in F)$.
By \eqref{iv:algebra} and \eqref{iv:contract},
\begin{equation}\label{iv:masa}
 O=\lim_{n\to\infty}\Ex_{[-n,n]}O\in\mathcal D,
 \qquad
 \{O\in\mathcal A:[O,Z_i]=0\ \forall i\}=\mathcal D.
\end{equation}

Applying $\alpha$ to \eqref{iv:masa},
by \eqref{iv:lioms} we obtain
\begin{equation}\label{iv:complete}
 \{O\in\mathcal A:[O,\tau_i]=0\ \forall i\}
 =\alpha(\mathcal D)
 =C^*(\tau_i:i\in\Z).
\end{equation}

Under $Z_i\mapsto(\eta\mapsto\eta_i)$,
finite diagonal matrices correspond isometrically to
functions of finitely many signs.
By Stone--Weierstrass,
$\mathcal D\cong C(\{-1,1\}^{\Z})$. \qed

\section{Imbrie's Multi-Scale Renormalization Group}\label{sec:ir-rg}

We formally verify Imbrie's
Theorem~1.1~\cite{imbrie_many-body_2016} in Lean, see theorem statements in App.~\ref{app:Imbrie}. Here, we reproduce the core arguments in Imbrie's proof following the five
steps of Definition~\ref{def:intro-imbrie-rg}. We first try
to remove each transition by a small rotation. When this fails,
we set aside a region for exact diagonalization. To keep a
dressed spin local, we must control both how far the small
rotations spread it and how often it encounters a large
resonant block. Changes to Imbrie's estimates and hypotheses
appear in red.

We work with the pinned MFIM of Definition~\ref{def:intro-mfim}.
The $h_i,g_i,J_i$, including the two exterior bonds, are independent,
supported on $[-1,1]$ and have densities bounded by $\rho_0$. All estimates are
uniform in $L$. Full LLA first enters in step~4.
References to Imbrie's results follow Ref.~\cite{imbrie_many-body_2016}.

\subsection{Choose the initial basis}\label{ir:basis}

At $\gamma=0$ the Ising configurations diagonalize the chain.
Turning on the transverse field connects each configuration
to at most $L$ others. For a flip at $i$, only the two neighbors
affect the magnitude of the energy difference. At fixed bonds
there are therefore at most four intervals of $h_i$ of length
$\eta$ in which the flip is resonant~\cite[Sec.~2.1, Eqs.~(2.1)--(2.3)]{imbrie_many-body_2016}.

\begin{thm}[Single-spin transitions]\label{ir:one}
In the Ising basis the only off-diagonal entries of $H_L^+(\gamma)$
connect $s$ to $s^{(i)}$ and have amplitude $\gamma g_i$.
With $s_0=s_{L+1}=1$, the corresponding unperturbed energy
difference is
\begin{align}
 \Delta_i(s)&=2s_i(h_i+J_{i-1}s_{i-1}+J_i s_{i+1}).
 \label{ir:flip}
\end{align}
Call $i$ resonant at resolution $\eta>0$ if
$\min_s|\Delta_i(s)|<\eta$. For every interval $I$,
\begin{align}
 \P\{i\text{ is resonant for every }i\in I\}
 &\le (4\rho_0\eta)^{|I|}.
 \label{ir:run}
\end{align}
\end{thm}

At a nonresonant site the generator has norm at most
$|\gamma|/\eta$. For $|\gamma|\ll\eta\ll1/(4\rho_0)$ the
rotation is small and, by \eqref{ir:run}, long runs of
resonant sites are exponentially rare.

\subsection{Select the terms}\label{ir:select}

Removing a single-spin flip creates new transitions. The
generator at $i$ depends on $s_{i+1}$ through \eqref{ir:flip},
so its commutator with the transverse field at $i+1$ can flip
both spins. Their energy costs can nearly cancel even when
neither spin is resonant on its own. Several sequences of flips
can also connect the same states. We add their amplitudes at
each order on each interval before testing the transition.

We label a transition by its order $k$, its interval $I$ and
the nonempty set $S\subseteq I$ of spin labels it changes.
Inside a diagonalized block these labels specify block levels.
Write $V_{n,I}$ for the remaining interaction and $E_{n,I}$
for the diagonal correction assigned to order $n$ and interval $I$.
Terms meeting an unresolved resonant core are frozen.

Once a block is diagonalized, a single transition can change
its entire state. Following Imbrie~\cite[Sec.~4.1]{imbrie_many-body_2016},
we count each maximal resolved block with its collars as one
cell, and each remaining site as one cell. Let $n_k(I)$ count
the cells meeting $I$ after resolving blocks of scales $t\le k$.
To recover the physical range we must control the sizes of
these cells.

A block of scale $t$ has a core $b$ and three successive
enlargements $\bar b\subseteq Y_1\subseteq Y$. The added widths
on each side are at least $5t,t,t$, respectively, up to the
ends of the chain, and $|Y|\le21t$. The interior $B$ is $\bar b$
without its two end spins, retaining an end at a chain boundary.

In an admissible family the scales are at
least $1000$ and distinct scales differ by factors of at least
$1000$. At equal scale the outer intervals are at least $8t$ apart.
A smaller $Y'$ of scale $t'$ misses every larger core and stays
at least $4t'$ from each new boundary except at chain ends.
Let $w_k(I)$ sum the scales $t\le k$ of all blocks whose $Y$
meets $I$, counting nested blocks. To control the number of
sites hidden in the cells we require
\begin{align}
 w_k(I)&\le \frac{1000}{999}k+\frac{|I|}{20000}.
 \label{ir:density}
\end{align}

Restoring the contracted blocks adds at most $21w_k(I)$ sites.
Thus \eqref{ir:density} converts a bound on the number of cells
into a bound on the physical range.

For the multiscale estimates we use
\begin{align}
 \varepsilon&=|\gamma|^{1/N},\qquad N={270000},\qquad
 0<\varepsilon\le 2^{-50000}.
 \label{ir:eps}
\end{align}
We explain the change from Imbrie's $N=20$ in the discussion
of long transitions in Sec.~\ref{ir:next}.

\begin{thm}[Range and size of the selected interactions]\label{ir:det}
Fix an admissible family. After resolving the blocks scheduled
at order $k$, every nonzero $V_{n,I}$ with $n<k$ is frozen.
For $V_{k,I}\ne0$ we have
\begin{align}
 n_k(I)&\le k,\qquad |I|\le23k.
 \label{ir:range}
\end{align}
The interaction changes labels only in $I$ and depends on
the exterior spins only through the two neighbors of $I$.
With the cutoffs of steps~3 and~4, the following bounds hold
at every site $x$ and order $n\ge1$,
\begin{align}
 \sum_{I\ni x}\norm{V_{n,I}}&\le\varepsilon^{(N-31)n},\qquad
 \sum_{I\ni x}\norm{E_{n,I}}\le\varepsilon^{(N-32)n}.
 \label{ir:err}
\end{align}
\end{thm}

\begin{rmkno}[Multiplicity in Eq.~(2.10)]
Imbrie's bound~\cite[Eq.~(2.10)]{imbrie_many-body_2016} applies
to a single product. Collecting identical products introduces
a factor ${\binom nb}$ when $b$ of the $n$
generators act to the right of the initial flip.
\end{rmkno}

\subsection{Test for resonances}\label{ir:resonance}

By Theorem~\ref{ir:det}, a transition selected at order $k$
spans at most $23k$ sites, while the total strength of the
order-$k$ terms at a site decreases exponentially in $k$.
Long transitions are therefore weak. They can still mix two
levels strongly if the energy difference is even smaller.

We follow Imbrie~\cite[Eqs.~(3.1)--(3.2) and (4.8)]{imbrie_many-body_2016}
and test both the energy difference and the size of the
rotation. The second test accounts for small denominators
already present in the amplitude.

Consider an unfrozen $(k,I,S)$ with $n_k(I)\le k$.
The interval $I$ must contain each resolved $\bar b$ it meets
and cannot lie inside a diagonalized interior. For $F\supseteq I$,
let $D_F$ be the energy before flipping $S$ minus the energy
afterwards, using the current block levels, the remaining Ising
terms and all diagonal corrections of order below $k$ in $F$.

Divide the grouped amplitude for $(k,I,S)$ by $D_F$ as in
Eq.~\eqref{eq:intro-rg-generator}. To define this quotient
even when $D_F=0$, use the regularized inverse
\begin{align}
 \frac{1}{D_F}&\longmapsto
 \frac{D_F}{\max\{D_F^2,\tau^2\}},\qquad
 \tau=\varepsilon^{k+2w_k(I)}.
 \label{ir:inverse}
\end{align}
A diagonal correction can extend the range of this quotient
to the left or right. Separate the contributions according to
the farthest correction on each side. Denote their sum at
order $n$ on $I'\supseteq I$ by $Q_{n,I'}$. At most two
corrections enter the order, so $k\le n\le3k$.

We accept the transition in a box $J$ if, for every configuration
and every indicated interval in $J$,
\begin{align}
 |D_F|&\ge 2\tau
 &&(I\subseteq F\subseteq J), \label{ir:den}\\
 |Q_{n,I'}|&\le \tfrac14\varepsilon^{(N-1)n-22w_k(I')}
 &&(n_k(I')\ge{\tfrac{2800}{2801}}n). \label{ir:nr}
\end{align}
We cap each tested part at four times the right side of
\eqref{ir:nr}. Only parts reaching nearly as many cells as
their order allows need this test. For the others, repeated
visits supply enough powers of $\gamma$ to bound the rotation
directly.

A failure can be detected locally. Enlarge $I$ to include the
lower-order corrections that reach it and the earlier blocks
they meet. Let $\mathcal R(J,k)$ be the event that some
eligible order-$k$ transition fails a test in $J$. We allow
any admissible family of blocks in $J$ of scales $t\le k$.
Each block must pass the spacing test of step~4 and all
eligible tests of orders below $t$ in its own $Y$.

\begin{thm}[Probability of a resonant transition]\label{ir:res-law}
Every failed order-$k$ test in the construction can be detected
in an interval $J$ of at most $200k$ sites. For each prescribed
such $J$ and $\varepsilon$ sufficiently small depending on $\rho_0$,
\begin{align}
 \P\{\mathcal R(J,k)\}&\le \varepsilon^{k/{52}}.
 \label{ir:res}
\end{align}
The estimate holds with the disorder outside $J$ and the bonds
joining $J$ to the rest of the chain fixed. At a chain end the
bond to the pinned spin is integrated over. No LLA assumption
is needed.
\end{thm}

The estimate \eqref{ir:res} uses a fractional moment of the
inverse energy differences. For one spin we vary $h_i$.
For a block we vary its fields and bonds together. In both
cases we need to control how long two levels can remain close
as the disorder varies.

\begin{rmkno}[Earlier blocks in Proposition~3.1]
For Imbrie's second step we obtain Eq.~(3.4) with $c=25600$
and ordinary lattice distance for length-two and length-three
graphs with bare energies and no earlier blocks~\cite[Eq.~(3.4)]{imbrie_many-body_2016}. With an earlier block,
an outside flip can offset its spacing $\Delta E$ by $u$.
Equation~(3.6) then needs a bound on
$\mathbb E[|\Delta E-u|^{-2/7}]$ uniform in $u$, beyond the
control of spacings near zero supplied by LLA.
\end{rmkno}

\begin{rmkno}[Variation of block levels in Proposition~4.3]
The derivative bound in A1 can fail near a degeneracy.
We retain Imbrie's radial variation~\cite[Prop.~4.3 and Sec.~5]{imbrie_many-body_2016}
and use the spacing test of step~4. For a maximal resolved block
of scale $t$, rescale the fields and internal bonds of $Y_1$
by $c\in[1/2,2]$, including any bond to a pinned spin and
respecting the original parameter bounds. If $S$ changes a
level in $B$ and leaves the spins in $Y\setminus B$ fixed,
then for $\bar b\subseteq F\subseteq J$,
\begin{align}
 |D_F(c)-D_F(1)|&\ge{\varepsilon^t}|c-1|.
 \label{ir:speed-bound}
\end{align}
The collar limits boundary corrections to half the variation
guaranteed by the gap. This finite-difference estimate replaces
the joint Jacobian bound.
\end{rmkno}

\begin{rmkno}[Repeated denominators]
An individual ordering can violate Imbrie's
bound~\cite[Eq.~(4.30)]{imbrie_many-body_2016} even when the
sum over orderings vanishes. We group amplitudes and raise
the fraction of distinct cells in \eqref{ir:nr} from $7/8$
to $2800/2801$. Four families of denominators with up to three
copies each require $12s<1$ in H\"older's inequality. Replacing
$2/7$ by $s={1/13}$ gives $\varepsilon^{n/26}$
at order $n\ge k$ and, after summation, \eqref{ir:res}.
\end{rmkno}

\subsection{Change the basis}\label{ir:rotate}

By Theorem~\ref{ir:res-law}, an order-$k$ resonance is rare
in a prescribed interval. Still, a long chain can still contain many
such resonances. Since each failure can be isolated in at most
$200k$ sites, we can continue rotating the spins elsewhere.

Where the tests pass, the cutoffs are inactive and the
generator is the quotient in Eq.~\eqref{eq:intro-rg-generator}.
Conjugating by $e^A$ cancels the transition to leading order.
For example, at the first step the remainder per starting site
has norm at most $12|\gamma|^2/\eta$ when $6|\gamma|/\eta\le1/2$.

Where a test fails, we freeze $J$ until we can diagonalize
the surrounding block. A block rotation can mix levels that
the selected transition never coupled. We now need the
minimum spacing of the entire block.

At scale $t=1000^j$, $j\ge1$, consider a frozen core of at
most $t$ sites. Enlarge it as in Sec.~\ref{ir:select}.
For each $B\subseteq X\subseteq Y$ cutting no earlier $\bar b$, let
$H_X^{s,s'}$ be the original Hamiltonian on $X$ with exterior
spins $s,s'$. Test
\begin{align}
 \gap H_X^{s,s'}&\ge 2\varepsilon^t
 \label{ir:gap}
\end{align}
for all allowed signs, keeping the pinned spins fixed.
On success diagonalize $B$ at fixed end spins. On failure
freeze $Y$ and try again at a larger scale.

Full LLA bounds the probability of a small gap in the original
Hamiltonian with both exterior spins pinned up. We need this
bound after the earlier rotations and for every allowed pair
of exterior spins. The rotations preserve the spectrum in
boxes that cut no resolved block. We allow the two exterior
spins to change in turn, lowering the gap threshold from
$4\varepsilon^t$ to $3\varepsilon^t$ and then to $2\varepsilon^t$.

Let $\mathcal G(Y,t)$ be the event that an admissible block
of scale $t$ with outer interval $Y$ fails \eqref{ir:gap}
despite passing every eligible transition test below $t$ in $Y$.
Each smaller block in $Y$ must have passed its own spacing
and lower-order tests.

\begin{thm}[Exact rotations and the probability of a small gap]\label{ir:law}
Suppose the earlier transition and block tests in a box have
succeeded and its boundary cuts no resolved block. The current
Hamiltonian in the box is unitarily equivalent to the original
one at the same exterior spins. In particular, \eqref{ir:gap}
bounds the gap of the matrix we diagonalize on $B$.

Under full LLA$(\nu,C)$, for $\varepsilon$ sufficiently small
depending on $\rho_0,\nu,C$, each prescribed $Y,t$ satisfies
\begin{align}
 \P\{\mathcal G(Y,t)\}&\le\varepsilon^{ut},\qquad
 u={\tfrac9{10}\min\{\nu,999/1000\}}.
 \label{ir:gprob}
\end{align}
\end{thm}

Theorem~\ref{ir:law} lets us apply LLA directly to the block
spectrum, avoiding the comparison of energy derivatives in
Imbrie's Theorem~5.1~\cite[Eqs.~(5.3)--(5.6)]{imbrie_many-body_2016}.
For a prescribed $Y$, the probability that the earlier tests
pass but the spacing test fails is exponentially small in $t$.

\begin{rmkno}[Polarization in Proposition~2.1]
A spin just outside a frozen core can still undergo a weak
rotation. Including this contribution preserves Imbrie's
conclusion~\cite[Eq.~(2.19)]{imbrie_many-body_2016}. For
$\eta=|\gamma|^{1/20}$ and a measurable choice of the
first-step basis $\{\psi_\alpha^{(1)}\}$,
\begin{align}
 2^{-L}\sum_\alpha\mathbb E\!\left[
 \big|\langle\psi_\alpha^{(1)}|\sigma_i^z|\psi_\alpha^{(1)}\rangle\big|
 \right]&\ge1-12\rho_0\eta-{2|\gamma|/\eta}.
 \label{ir:pol-bound}
\end{align}
The first loss accounts for a resonance within one site of
$i$. The added term bounds the weak rotation elsewhere.
\end{rmkno}

\begin{rmkno}[Collars in Lemmas~4.1 and~4.2]
A single-site core has zero diameter but a nonzero collar.
Under Imbrie's size and separation conditions~\cite[Lemmas~4.1 and~4.2]{imbrie_many-body_2016}
with $m_0\ge12$ and $L_j=(15/8)^j$, we obtain
\begin{align}
 \operatorname{diam}(\bar{\bar b}^{(j)})
 &\le\operatorname{diam}(b^{(j)}){{}+7L_{j-1}}.
 \label{ir:diam}
\end{align}
The factor eight in Lemma~4.1 follows for core diameters at
least $L_{j-1}$. The factor six in Lemma~4.2 is unchanged at
contracted distances of at least $L_j$.
\end{rmkno}

\subsection{Pass to the next scale}\label{ir:next}

After a successful block rotation, the spin configurations in
$B$ label its exact levels. A diagonal interaction crossing
the boundary can now change a block level. The collar keeps
this effect small. For a term of order $k_0<t$ the new
off-diagonal matrix elements are at most
$\tfrac12\varepsilon^{(N-29)(t+k_0)}$, so we can postpone
them to order $t+k_0$.

After the rotations at order $k$, add the unfrozen diagonal
terms of that order to the energies. Use the updated energies
and block levels in the next resonance test. Before block
scale $t=1000^j$, freeze the failures at orders $t/1000\le k<t$
one at a time. Merge cores separated by less than
$40000\cdot2000^j$ sites, absorbing the intervening sites
and any blocks they contain, until no such pair remains.
Cores longer than $t$ wait. For a final block filling the
chain, simple spectrum suffices.

\begin{rmkno}[Jump steps in Proposition~4.6]
After compression into jump steps~\cite[Eq.~(4.43)]{imbrie_many-body_2016},
a closed sequence can have length less than twice its span.
This invalidates the range estimate used in Eq.~(4.50).
We keep diagonal corrections in the denominators and use
the following bound for $n_k(I')<(2800/2801)n$,
\begin{align}
 |Q_{n,I'}|&\le\varepsilon^{(N-{46})n}
 \le|\gamma|^{n'},\qquad n'=n-{\lceil n/5600\rceil}.
 \label{ir:long}
\end{align}
The loss of $46$ powers of $\varepsilon$ per order includes
up to three denominators. Absorbing this loss in $n'$ requires
$N\ge5600\cdot46$, explaining the change in \eqref{ir:eps}.
\end{rmkno}

Once all blocks are resolved, \eqref{ir:err} bounds the
remaining interaction at orders $k$ and above by
$2L\varepsilon^{(N-31)k}$. At fixed $L$ this tends to zero.
A convergent subsequence of the rotations thus gives an exact
eigenbasis.

Locality requires more. A succession of failures can join
many small cores into a single large block. To bound the
probability of such a merger, we use Theorem~\ref{ir:res-law}
at fixed boundary bonds. This lets us combine the transition
and gap estimates even when neighboring intervals share a bond.

Under full LLA, take $\varepsilon$ small enough that
$p=\varepsilon^{\min\{1/52,u\}}\le e^{-5200}$, with $u$ from
\eqref{ir:gprob}. For pairwise disjoint intervals $J_a,Y_b$ with
no two $Y_b$ adjacent, steps~3 and~4 give
\begin{align}
 \P\!\left\{\bigcap_a\mathcal R(J_a,k_a)\cap
              \bigcap_b\mathcal G(Y_b,t_b)\right\}
 &\le p^{\sum_a k_a+\sum_b t_b}.
 \label{ir:prob}
\end{align}
The larger the merged core, the greater the total order or
scale of the disjoint failures needed to produce it. This is
the quantity in the exponent of \eqref{ir:prob}.

A spin may already have spread before a nearby block is
diagonalized. We therefore count blocks that it can reach,
including those that do not contain its center $i$. Let $R_i$
be the least integer $m\ge0$ such that for every $r\ge m$,
each selected block $(Y,t)$ within distance $r$ of $i$ has
$1000t\le r$. At these radii the blocks meeting $B_r(i)$,
including their collars, occupy at most $r/40$ sites. To
leave the ball the spin must cover the remaining distance
by weak rotations.

\begin{thm}[Localization in the exact eigenbasis]\label{ir:obs}
Assume full LLA$(\nu,C)$. For sufficiently small $0<|\gamma|$,
the pinned MFIM satisfies \linftyliom. Almost surely, a single
diagonalizer gives dressed spins with
\begin{align}
 \operatorname{tail}(\tau_i^a,i,r,L)&\le 2\varepsilon^{946r}
 \qquad(r\ge R_i,\ a=x,y,z).
 \label{ir:loc}
\end{align}
The radii can be chosen so that, for every site $i$ and integer
$m\ge0$,
\begin{align}
 \P^*\{R_i>m\}
 &\le p^{[1+\log^2(e+m)/1000]/100000}.
 \label{ir:tail}
\end{align}
Here $\P^*$ denotes outer probability. For each fixed support
radius $R$, the polarization and both clustering estimates
of Theorem~\ref{thm:intro-lla-infty} hold for sufficiently
small $0<|\gamma|$, uniformly in $L$.
\end{thm}

Theorem~\ref{ir:obs} separates the two effects introduced
in Definition~\ref{def:fgliom}. The weak rotations set the
spatial decay $f(r)=\varepsilon^{946r}$. Nearby resonant
blocks can delay its onset until $R_i$. This delay enters
the prefactor $C_i=2\varepsilon^{-946R_i}$, and \eqref{ir:tail}
bounds every moment of $\log(1+C_i)$ uniformly in $i,L$.
If necessary, we use a measurable majorant of $R_i$ with
the same tail bound.

\begin{rmkno}[Block probabilities in Propositions~4.4 and~4.5]
Imbrie bounds the probability that two sites belong to the
same block~\cite[Eqs.~(4.31)--(4.33)]{imbrie_many-body_2016}.
For the dressed spin we instead bound the probability that a
large block lies within reach of $i$,
\begin{align}
 \P^*\{\exists\,(Y,t)\text{ selected with }t\ge m,\
 {\operatorname{dist}(i,Y)\le1000t}\}
 &\le p^{[1+\log^2(1+m)]/50000}.
 \label{ir:near}
\end{align}
The event $R_i>m$ requires such a block at scale $t>m/1000$.
\end{rmkno}

\begin{rmkno}[Polarization in Proposition~3.2]
Imbrie's second-step estimate~\cite[Eq.~(3.24)]{imbrie_many-body_2016}
requires Proposition~3.1 with earlier blocks. This case remains
open. We obtain the polarization estimate (1.4) of Imbrie's
Theorem~1.1 directly in the exact eigenbasis~\cite{imbrie_many-body_2016}.
\end{rmkno}

\begin{rmkno}[Clustering in Theorem~1.1]
In (1.5) and (1.6) we require disjoint neighborhoods
as in Definition~\ref{def:intro-cluster}. Otherwise both
observables can measure the same spin, whose variance can be
of order one. For separation $d$ and support radius $R$, we
obtain decay $|\gamma|^{s_R d}$ in (1.5) with
\begin{align}
 s_R&={\frac{946}{4N(36+4R)}}.
 \label{ir:corr-rates}
\end{align}
We truncate the dressed spins in place of the expansion in
Sec.~4.4 of Ref.~\cite{imbrie_many-body_2016}. The exponent
$1/3$ remains open.
\end{rmkno}

\emph{Scope of the spacing assumption.}
Imbrie's Theorem~5.1 and Corollary~5.2 use two formulations
of the spacing assumption~\cite[Sec.~5]{imbrie_many-body_2016}.
In the notation of Eq.~\eqref{eq:intro-gap-probabilities},
assumption A2 is
\begin{align}
 F(n,v^n)&\le v^{\nu n}\qquad(0<v\le v_0\le1).
 \label{ir:a2-test}
\end{align}
A2 gives full LLA with $C=v_0^{-\nu}$. Conversely, full LLA
gives A2 for any $0<\nu'<\nu$ with $v_0=C^{-1/(\nu-\nu')}$.
Thus either assumption suffices for Theorem~\ref{ir:obs}.

\begin{rmkno}[The exponent in Imbrie's Eq.~(5.7)]
The gap threshold in Eq.~(5.3) uses the block size $n$, while
A2 applies to the enlarged box of size $\ell\le mn$. Taking
$v=\eta^{s\kappa n/\ell}$ gives the failure bound
$\eta^{s\nu\kappa n}$. The exponent per site of the enlarged
box in Eq.~(5.7) is therefore $s\nu\kappa\,{\tfrac1m}$.
The bound remains exponential.
\end{rmkno}

A different multiscale construction gives finite-volume
\qliom\ under A2 for sufficiently small positive $\gamma$. The infinite-volume limit is dealt with separately.

The weaker spacing assumption in Imbrie's Eq.~(5.8) is treated
separately in Sec.~\ref{subsec:main-imbrie}.

\section{Proofs of LIOM Properties}\label{sec:consequences}

We prove the implications in Fig.~\ref{fig:intro-liom}.

\subsection{Eigenstate area law}\label{subsec:iv-area}

In this section, we prove the eigenstate area law in Lemma~\ref{lem:ib-entropy}. 
Recall for a cut location $x\in\Lambda$, that $S(\psi;x)$ denotes the von Neumann entropy for the reduced state of an eigenvector $\psi$. We show that if we have $L_k$-LIOM with $k>1$, then there is a constant $K=K_{k,\mu,M_k}$ independent of $\Lambda$ and $x$ such that
\begin{align}
\E \max_{\substack{\psi\text{ joint eigenvector}\\\text{of $H_\Lambda$, $\{\tau_i\}$}}}S(\psi;x)&\le K.
\end{align}

\begin{proof}[Proof of Lemma~\ref{lem:ib-entropy}]
\emergencystretch=2em
We bound the entanglement entropy $S(\psi;x)$ by the classical Shannon entropy $H(q):=-\sum_b q(b)\log q(b)$ for a set of LIOM measurement outcomes on the left side of the system.
For projective measurements, the inequality $S(\psi;x)\le H(q)$, where $q$ is the probability distribution of the measurement outcomes, is given by \cite[Theorem 11.9]{nielsen2010quantum}. We will have more general POVMs, but as we show they will satisfy the same inequality.
Then we bound $H(q)$ using the exponential decay of LIOMs. 
Since $H(q)$ represents the uncertainty of the LIOM measurement outcome due to only measuring the LIOMs on the left side of the system, the exponential decay of the LIOMs will show there is not much uncertainty due to the cut; in particular, only the LIOMs right near the cut can contribute to the uncertainty non-negligibly.

Letting $L_x:=\{i\in\Lambda:i\le x\}$ be all the sites to the left of $x$, we will want to measure the signs of all the LIOMs $\tau_i$ for $i\in L_x$.
For each sequence of signs $b\in\{\pm1\}^{L_x}$, define the projection 
\begin{align*}
P_b:=\prod_{i\in L_x}\frac{I+b_i\tau_i}{2},
\end{align*}
which projects onto states where the LIOM signs for $i\in L_x$ are given by $b$, i.e. $\tau_i|\varphi\rangle=b_i|\varphi\rangle$ for all $i\in L_x$.
Recalling that $\Ex_\Gamma[\rho]:={2^{-|\Gamma^c|}}\Tr_{\Gamma^c}[\rho]$ denotes the normalized partial trace of $\rho$ over $\Gamma^c$, define the positive operator-valued measure (POVM) 
\begin{align*}
M_b:=\Ex_{L_x}[P_b],\quad b\in\{\pm1\}^{L_x},
\end{align*}
on the left side Hilbert space on sites $L_x$. Then $M_b\ge0$ and $\sum_b M_b=I_{L_x}$. Additionally, $\Tr_{L_x}M_b=1$.

Define the reduced state $\rho_{L}:=\Tr_{L_x^c}|\psi_s\rangle\langle\psi_s|$, for the (joint basis) eigenstate $|\psi_s\rangle$ with LIOM eigenvalues $s\in\{\pm1\}^\Lambda$, i.e. $\tau_i\psi_s=s_i\psi_s$ for all $i\in\Lambda$.
Let $q(b):=\Tr_{L_x}(\rho_{L}M_b)$ be the probability of the measurement outcome $b$. Writing $\rho_L:=\sum_j\lambda_j|v_j\rangle\langle v_j|$, then
\begin{align}
q(b)=\sum_j \lambda_j\langle v_j|M_b|v_j\rangle.
\end{align}
Since $\Tr M_b=\sum_j\langle v_j|M_b|v_j\rangle=1$ and $f(u):=-u\log u$ is concave, Jensen's inequality followed by the identity $\sum_bM_b=I_{L_x}$ gives 
\begin{align}
H(q)=\sum_b f(q(b))\ge \sum_b\sum_jf(\lambda_j)\langle v_j|M_b|v_j\rangle=\sum_jf(\lambda_j)=S(\rho_L).
\end{align}

To estimate $H(q)$, we consider the signs in $b=(b_i)_{i\in L_x}$ one at a time. The standard conditional entropy argument for subadditivity of Shannon entropy \cite[Theorem 11.3]{nielsen2010quantum} implies
\begin{align}\label{eqn:sh}
S(\rho_L)\le H(q)=H((b_i)_{i\in L_x})\le\sum_{i\in L_x}H(b_i)= \sum_{i\in L_x}h_2(p_i),
\end{align}
where $h_2(u):=-u\log u-(1-u)\log(1-u)$ and $p_i:=\sum_{b:b_i\ne s_i}q(b)$ is the probability of a sign disagreement between the measurement and $|\psi\rangle$'s LIOM eigenvalue $s_i$ for site $i$.
We calculate
\begin{align*}
p_i=\sum_j\lambda_j\sum_{b:b_i\ne s_i}\langle v_j|\Ex_{L_x}(P_b)|v_j\rangle&=\sum_j\lambda_j\langle v_j|\Ex_{L_x}((I-s_i\tau_i)/2)|v_j\rangle\\
&=\langle \psi_s|\Ex_{L_x}((I-s_i\tau_i)/2)|\psi_s\rangle\\
&=\langle \psi_s|\Ex_{L_x}((I-s_i\tau_i)/2)-(I-s_i\tau_i)/2|\psi_s\rangle\\
&\le\frac12\|\tau_i-\Ex_{L_x}\tau_i\|\le \|\tau_i-\Ex_{B_{|x-i|}(i)}(\tau_i)\|\le  C_ie^{-\mu|x-i|},\numberthis\label{eqn:pi}
\end{align*}
using in the last line the triangle inequality, that $\Ex_B$ is a contraction and $B_{|x-i|}(i)\subseteq L_x$, and the exponential decay from $L_k$-LIOM.

Since $h_2$ is increasing on $[0,1/2]$ and has maximum $h_2(1/2)=\log2$, applying \eqref{eqn:pi} in \eqref{eqn:sh} gives
\begin{align}
\max_{s\in\{\pm1\}^\Lambda} S(\psi_s;x)\le \sum_{i\in L_x}h_2(\op{min}\{1/2,C_ie^{-\mu|x-i|}\}).
\end{align}
To take the expectation value, note without loss of generality we may assume $C_i\ge1$. 
By the log-moment tail bound on the $C_i$ from $L_k$-LIOM with $k>1$, we have $\P[C_i>e^{\mu|x-i|/2}]\le M_k(\mu|x-i|/2)^{-k}$. On this event, use the upper bound $h_2(u)\le\log2$, otherwise use $h_2(u)\le2\sqrt{u}$. Then
\begin{align}\label{eqn:es}
\E \max_{s\in\{\pm1\}^\Lambda} S(\psi_s;x)&\le (\log 2)M_k(\mu/2)^{-k}\sum_{d=1}^\infty d^{-k}+2\sum_{d=1}^\infty e^{-\mu d/4}+\log2=: K_{k,\mu,M_k}<\infty,
\end{align}
since $k>1$.
\end{proof}

\subsection{Bounded energy transport}\label{subsec:transport}
To prove bounded mean energy transport in Theorem~\ref{thm:ib-transport}, we use the exponential decay of the LIOMs to show only the sites near the boundary of the cut can contribute, using a similar idea though different construction as \cite[\S3.2]{de_roeck_rigorous_2023}.

For $x\in \Lambda$, let $H_L:=\sum_{j\le x}h_j$, and let $j_x^E:=i[H,H_L]$ be the energy current across the cut at $x$. Letting $j_x^E(s):=e^{isH}j_x^Ee^{-isH}$, we show that with $L_k$-LIOM for $k>2$, we obtain
\begin{align}
\sup_{\Lambda,x}\E\sup_{t\in\R}\left\|\int_0^t j_x^E(s)\,ds\right\|\le K',
\end{align}
for a constant $K'$ depending only on $\mu,\ell,k,M_k,J$.

\begin{proof}[Proof of Theorem~\ref{thm:ib-transport}]
Since $H_L=\sum_{j\le x}h_j$, then 
\begin{align}
H_L(t)-H_L=\int_0^t j_x^E(s)\,ds
\end{align} 
gives the total energy transfer across the cut up through time $t$.
We will use the LIOMs $\tau_i$ to construct a conserved operator $\wt H_L$ which is close $H_L$, i.e.~$[H,\wt H_L]=0$ and $\E\|H_L-\wt H_L\|\le c_1$, for a system-size independent $c_1$. This will imply $H_L$ does not change much, in particular it implies
\begin{align}\label{eqn:hltime}
\E\|H_L(t)-H_L\|&\le \E\|H_L(t)-\wt H_L\|+\E\|\wt H_L-H_L\|\le 2c_1.
\end{align}

To construct $\wt H_L$, we project $H_L$ onto the space of operators commuting with all the $\tau_i$, $i\le x$.
Define the dephasing channel $\Phi_i(A):=\frac12(A+\tau_iA\tau_i)$ for each $i\in\Lambda$, which projects an operator $A$ onto the subspace which commutes with $\tau_i$. Note that $\Phi_i^2(A)=\Phi_i(A)$ and $\|\Phi_i(A)\|\le\|A\|$.
We take
\begin{align}
\wt H_L:=\left(\prod_{i\in\Lambda}\Phi_i\right)(H_L),
\end{align}
which commutes with all $\tau_i$, $i\in\Lambda$, and is thus diagonal in the (complete) joint LIOM basis and so commutes with $H$.

Write $H=H_L+H_R$, and let $D_L:=\prod_{i\le x}\Phi_i$ and $D_R:=\prod_{i>x}\Phi_i$. Then $\wt H_L=D_LD_RH_L$, and
\begin{align*}
\|H_L-\wt H_L\|&\le \|(I-D_R)H_L\|+\|D_R(I-D_L)H_L\|\\
&\le \|(I-D_R)H_L\|+\|(I-D_L)H_R\|, \numberthis\label{eqn:dl}
\end{align*}
using in the last inequality the identity $(I-D_L)H_L=-(I-D_L)H_R$ since $D_LH=D_L(H_L+H_R)=H$.
Since the LIOMs decay exponentially, the terms in \eqref{eqn:dl} will be bounded, since most projections in $D_L$ have little effect on $H_R$, and similarly for $D_R$ and $H_L$. We peel off the $\Phi_i$ in $D_R$ or $D_L$ one at a time, then use $A-\Phi_i(A)=\frac12[A,\tau_i]\tau_i$, to obtain e.g.
\begin{align}\label{eqn:tau-comm}
\|(I-D_R)H_L\|\le \sum_{i>x}\|H_L-\Phi_i(H_L)\|=\frac12\sum_{i>x}\|[\tau_i,H_L]\|\le\frac12\sum_{i>x}\sum_{j\le x}\|[\tau_i,h_j]\|,
\end{align}
and similarly for $\|(I-D_L)H_R\|$.
Continuing from \eqref{eqn:dl}, we obtain
\begin{align}\label{eqn:hl-comm}
\|H_L-\wt H_L\|&\le\frac12\sum_{i,j\text{ on opposite sides}}\|[\tau_i,h_j]\|.
\end{align}
To bound each $\|[\tau_i,h_j]\|$, let $r:=|i-j|-\ell-1$ and for $r>0$ consider $\Ex_{B_r(i)}[\tau_i]$, which commutes with $h_j$.  Then using the exponential decay bound of $L_k$-LIOM,
\begin{align}
\|[\tau_i,h_j]\|&= \|[\tau_i-\Ex_{B_r(i)}[\tau_i],h_j]\|\le 2J\|\tau_i-\Ex_{B_r(i)}[\tau_i]\|\le 2JC_ie^{-\mu r}.
\end{align}
Without loss of generality we may assume $C_i\ge1$; then considering the event $C_i>e^{\mu r/2}$ with the log-moment tail bounds from $L_k$-LIOM for $k>2$, as used in \eqref{eqn:es}, we obtain from \eqref{eqn:hl-comm},
\begin{align}\label{eqn:ehl}
\E\|H_L-\wt H_L\|&\le O(\ell^2)J+2J\sum_{r=1}^\infty 2(r+\ell+1)\left( M_k(\mu/2)^{-k}r^{-k}+e^{-\mu r/2}\right)=:K'<\infty.
\end{align}
The first term accounts for terms near the cut where $r=|i-j|-\ell-1\le 0$, the second from the event of large $C_i$, and the third for $C_i\le e^{\mu r/2}$, using that there are at most $2r$ pairs $(i,j)$ on opposite sides of the cut at distance $r$.
From \eqref{eqn:ehl} we thus obtain \eqref{eqn:hltime} for any $t\in\R$, with constants independent of $\Lambda$ and $x$, which gives the result.
\end{proof}

\subsection{Logarithmic light cone}\label{subsec:iv-cone}

In this section, we prove Theorem~\ref{thm:ib-cone} on the logarithmic light cone for operator spreading.
Ref.~\cite{kim2014local} established a logarithmic light cone under a different type of exponential localization LIOM condition. We will establish a logarithmic light cone under $L_k$-LIOM for $k>1$, by deriving commutator estimates combined with an estimate from Ref.~\cite{kim2014local}. 

\begin{proof}[Proof of Theorem~\ref{thm:ib-cone}]
We start by decomposing $H=\sum_j h_j$ into commuting, approximately local terms. (The $h_j$ are local but not commuting.)
For this we use the dephasing channels $\Phi_i(A):=\frac12(A+\tau_i A\tau_i)$ and $D:=\prod_{i\in\Lambda}\Phi_i$ used in the proof of part (ii) in Section~\ref{subsec:transport}. Recall $D$ projects onto operators which are diagonal in the complete LIOM basis. Defining $\tilde h_j:=D(h_j)$, then since $D(H)=H$, we have
\begin{align}
H=\sum_{j\in\Lambda}\tilde h_j,\quad [\tilde h_i,\tilde h_j]=0,\quad \|\tilde h_j\|\le J.
\end{align}
For commuting and approximately local $\tilde h_j$, the logarithmic light cone will follow quickly, from e.g.~Ref.~\cite{kim2014local}.

We use the exponential decay of LIOMs to show the $\tilde h_j$ are approximately local, quantified by bounding $\|[\tilde h_j,B]\|$ for an operator $B$ supported far away from $j$. Let $r\le \op{dist}(j,\op{supp}B)$, and split the indices into near indices $N:=\{i:|i-j|\le r/2\}$ and far indices $F:=\{i:|i-j|>r/2\}$. Define the dephasing channels $D_N:=\prod_{i\in N}\Phi_i$ and $D_F:=\prod_{i\in F}\Phi_i$, which commute and satisfy $D=D_ND_F$. Using the same argument used to obtain \eqref{eqn:tau-comm} gives
\begin{align}\label{eqn:far}
\|\tilde h_j-D_N(h_j)\|=\|D_ND_F(h_j)-D_N(h_j)\|\le \|D_F(h_j)-h_j\|\le \frac12\sum_{i\in F}\|[\tau_i,h_j]\|.
\end{align}
This means we can mostly ignore $D_F$, which is intuitive since the LIOMs corresponding to $F$ are localized far away from $j$.

For LIOMs corresponding to the near set $N$, we bound $\|[D_N(h_j),B]\|$ by first estimating for a single dephasing channel $\Phi_i$,
\begin{align*}
\|[\Phi_i(Q),B]\|&\le \frac12\|[Q,B]\|+\frac12\|[\tau_iQ\tau_i,B]\|\\
&\le \|[Q,B]\|+\|Q\|\|[\tau_i,B]\|,\numberthis
\end{align*}
where in the last line we used the relation $[\tau_iQ\tau_i,B]=\tau_iQ[\tau_i,B]+\tau_i[Q,B]\tau_i+[\tau_i,B]Q\tau_i$.
For $D_N(h_j)$ and $r>\ell$, iterating over $i\in N$ gives
\begin{align*}
\|[D_N(h_j),B]\|&\le \|[h_j,B]\|+\|h_j\|\sum_{i\in N}\|[\tau_i,B]\|
\le J\sum_{i\in N}\|[\tau_i,B]\|,\numberthis \label{eqn:near}
\end{align*}
using that $h_j$ and $B$ have disjoint supports for $r>\ell$ so commute.
Combining \eqref{eqn:far} and \eqref{eqn:near}, we obtain
\begin{align}
\|[\tilde h_j,B]\|&\le \|B\|\sum_{i\in F}\|[\tau_i,h_j]\|+J\sum_{i\in N}\|[\tau_i,B]\|,
\end{align}
and applying exponential decay of LIOMs in $L_k$-LIOM gives for $\ell < r\le \op{dist}(j,\op{supp}B)$,
\begin{align}\label{eqn:tildeh}
\|[\tilde h_j,B]\|&\le KJ\|B\|\left(\sum_{|i-j|>r/2}C_ie^{-\mu|i-j|}+\sum_{|i-j|\le r/2}C_ie^{-\mu(r-|i-j|)}\right).
\end{align}

Now suppose $A$ is an operator supported on $(-\infty,x]$ and $B$ an operator supported on $[x+d,\infty)$. 
Let $m:=x+\lfloor d/2\rfloor$ be the midpoint, and split the Hamiltonian as $H_-:=\sum_{j\le m}\tilde h_j$ and $H_+:=\sum_{j>m}\tilde h_j$, which commute since the $\tilde h_j$ commute. 
Applying this with \cite[Appendix A, Lemma 2]{kim2014local} to $A,B$ which satisfy $[A,B]=0$, gives
\begin{align*}
\|[A(t),B]\|&\le 2|t|(\|A\|\|[H_-,B]\|+\|B\|\|[H_+,A]\|).\numberthis\label{eqn:commutator-bound}
\end{align*}
Intuitively, both commutators should be small due to the operators' supports.
For $r_j:=x+d-j$, Eq.~\eqref{eqn:tildeh} then gives for $d\ge c_1\ell$,
\begin{align}\label{eqn:Hm}
\|[H_-,B]\|\le\sum_{j\le m}\|[\tilde h_j,B]\|&\le KJ\|B\|\sum_{j\le m}\left(\sum_{|i-j|>r_j/2}C_ie^{-\mu|i-j|}+\sum_{|i-j|\le r_j/2}C_ie^{-\mu(r_j-|i-j|)}\right).
\end{align}
Similarly, for $s_j:=j-x$,
\begin{align}\label{eqn:Hp}
\|[H_+,A]\|&\le KJ\|A\|\sum_{j>m}\left(\sum_{|i-j|>s_j/2}C_ie^{-\mu|i-j|}+\sum_{|i-j|\le s_j/2}C_ie^{-\mu(s_j-|i-j|)}\right).
\end{align}

Let $D:=\mu d/4-\log(1+K'J|t|)$ for some large $K'$ be the distance outside the logarithmic light cone. We may consider $D\ge1$ and $d\ge c_1\ell$, otherwise the bound is trivial.
Without loss of generality we may assume $C_i\ge1$. Let $y:=x+d/2$, and let $\rho_i:=||i-y|-d/4|$, and consider the good event $G$ where $C_i\le e^{D/2}e^{\mu\rho_i/4}$ for all $i\in\Lambda$. By the log-moment tail bound from $L_k$-LIOM for $k>1$, we have
\begin{align*}
\P[G^c]&\le \sum_{i\in\Lambda}\P[C_i>e^{D/2}e^{\mu\rho_i/4}]\le M_k\sum_{i\in\Lambda}\left(\frac{D}2+\frac{1}{4}\mu\rho_i\right)^{-k}\le M_k'D^{-k+1}.\numberthis
\end{align*}
On the good event, using $\rho_i\le||i-j|-r/2|+\frac32|j-y|$ with $r=r_j$ for $j\le y$, \eqref{eqn:tildeh} gives
\begin{align*}
\|[\tilde h_j,B]\|&\le e^{D/2-\mu d/4-\mu|j-y|/8}K_1J\|B\|,
\end{align*}
and similarly for $A$ with $r=s_j$ for $j>y$.
Combining with Eqs.~\eqref{eqn:commutator-bound}, \eqref{eqn:Hm}, and \eqref{eqn:Hp}, and using the trivial commutator bound $2\|A\|\|B\|$ on the bad event, we obtain for sufficiently large $K'$,
\begin{align*}
\E\|[A(t),B]\|&\le \|A\|\|B\|\left(K'J|t| e^{D/2-\mu d/4} + 2M_k'D^{-k+1}\right)\\
&\le K''\|A\|\|B\|(1+D)^{-k+1},
\end{align*}
by the definition of $D$.
\end{proof}

\subsection{Entanglement growth after a quench}\label{subsec:iv-quench}

For a product initial state, the spin directions fixed at $t=0$
play the role of the dressed spins in Sec.~\ref{subsec:iv-area}.
We evolve the corresponding observables with the state and bound
the entropy by the probabilities of spin flips. The polynomial
decay in Eq.~\eqref{eq:intro-cone} suffices. For bounds with
exponential decay outside the cone, see
Refs.~\cite[Sec.~IV.C, Eq.~(24)]{kim2014local}
and~\cite[Sec.~II, Theorem~1, Eq.~(7)]{toniolo2026dynamicsmanybodylocalizedsystems}.
For continuity bounds on conditional entropy, see
Refs.~\cite{alicki2004continuity,winter2016tight}.

\begin{proof}[Proof of Corollary~\ref{cor:ib-growth}]
Write $\varphi=\bigotimes_i\varphi_i$ with unit vectors $\varphi_i$, set $V=e^{-\mathrm i tH_L}$ and put $\psi=V\varphi$.
Let $Q_i=2|\varphi_i\rangle\langle\varphi_i|-\mathbf1$ act at site $i$ and put $F_i=VQ_iV^\dagger=Q_i(-t)$ in the convention of Eq.~\eqref{eq:heisenberg}.
The $F_i$ are commuting Hermitian involutions with one-dimensional joint eigenspaces, and $F_i\psi=\psi$ for all $i$.
Let $Y=\{x+1,\ldots,L\}$ and let $\Pi$ average conjugation by all
Pauli strings $B$ on $Y$, including identity factors. At each site in
$Y$ this average fixes the identity and annihilates the traceless Pauli matrices, so
\begin{align}
 \Pi(X)=2^{-|Y|}\Tr_Y(X)\otimes\mathbf1_Y,\qquad \rho:=\Pi(|\psi\rangle\langle\psi|)=\rho_{\le x}\otimes 2^{-|Y|}\mathbf1_Y.
\end{align}

Measure the $F_i$ jointly in $\rho$. Write $p$ for the outcome
distribution and $p_i$ for the probability of a minus sign at $i$.
As in Sec.~\ref{subsec:iv-area}, concavity of $-u\log u$ bounds the
entropy of $\rho$ by the outcome entropy. Subadditivity then gives
\begin{align}
 S(\psi;x)+|Y|\log 2\le -\sum_s p(s)\log p(s)\le\sum_{i=1}^L h(p_i),\qquad h(u)=-u\log u-(1-u)\log(1-u).
\end{align}
Bounding $h(p_i)$ by $\log 2$ for $i>x$ leaves $S(\psi;x)\le\sum_{i\le x}h(p_i)$.

Fix $i\le x$ and write $\delta_i=\|F_i-\Pi(F_i)\|$.
For every string $B$ on $Y$, the operator $\Pi(F_i)$ commutes with $B$, whence
\begin{align}
 \left\|\frac{\mathbf1-F_i}{2}B\psi\right\|=\tfrac12\|[B,F_i]\psi\|\le\delta_i.
\end{align}
Averaging the square over $B$ gives $p_i\le\delta_i^2$.
Since $-u\log u\le(2/e)\sqrt u$ and $-(1-u)\log(1-u)\le u$ on $[0,1]$,
we have $h(p_i)\le(1+2/e)\sqrt{p_i}\le(1+2/e)\delta_i$.

Averaging over Pauli strings gives $\delta_i\le\operatorname{av}_B\|[Q_i(-t),B]\|$.
Both $Q_i$ and $B$ are independent of the disorder. Apply Theorem~\ref{thm:ib-cone}
at time $-t$ with the cut after site $i$, separation $d=x+1-i$
and $m=k-1>1$. Writing $K_{\rm cone}$ for the constant $K$ in
Eq.~\eqref{eq:intro-cone} and $K'=(1+2/e)K_{\rm cone}$, we obtain
\begin{align}
 \mathbb{E}[h(p_i)]\le\min\left\{\log 2,\frac{K'}{(1+[cd-\log(1+J|t|)]_+)^m}\right\}.
\end{align}
There is one left spin at each separation $1\le d\le x$.
For $d\le D=\lceil c^{-1}\log(1+J|t|)\rceil$ use $\log 2$, and for $d=D+r$ with $r\ge1$ use $K'(1+cr)^{-m}$.
Consequently
\begin{align}
 \mathbb{E}[S(e^{-\mathrm i tH_L}\varphi;x)]\le D\log 2+K'\sum_{r\ge1}(1+cr)^{-m}\le K\log(2+J|t|).
\end{align}
The series converges because $k>2$, and all constants are independent of $L,x,t$ and $\varphi$.
\end{proof}

\subsection{Clustering in eigenstates}\label{subsec:iv-cluster}

We derive the bounds in Definition~\ref{def:intro-cluster}
at order $m=k-1$ for Imbrie's criteria~(vi) and~(vii)%
~\cite[Sec.~1.2, Theorem~1.1, Eqs.~(1.5)--(1.6)]{imbrie_many-body_2016}.
As in Sec.~\ref{subsec:iv-area}, choose $U$ measurably for the given
prefactors. Even at degenerate energies we use the eigenstates
$|E_s\rangle=U^\dagger|s\rangle$ of Eq.~\eqref{eq:iomlabels}.

\begin{proof}[Proof of Theorem~\ref{thm:ib-cluster}]
Fix the two balls and Pauli products before sampling the disorder, as in Definition~\ref{def:intro-cluster}.
The supports are disjoint, so $A$ and $B$ commute. Exchanging them
if necessary, take $x<y$ and $d=y-x$.
Take $R$ integral, replacing it by $\lfloor R\rfloor$ if necessary.
Write $O_x=A$, $O_y=B$ and $\widehat O_u=UO_uU^\dagger$ for $u=x,y$.
In the product state $|s\rangle$, the connected correlation of $\widehat O_x,\widehat O_y$ equals $C_s(A,B)$.
To bound this correlation we approximate the two operators on disjoint sets of spins, adapting the argument in Ref.~\cite[Eq.~(2) and the following estimate, arXiv version]{bravyi2006lieb}.

Assign each site to its nearer center, breaking ties in favor of $x$, and denote the two sets by $S_x,S_y$.
For a set $S$ let $\Pi_S$ be normalized partial trace over $S^c$ with the identity reinserted there.
Set $D_u=\Pi_{S_u}(\widehat O_u)$ and $\delta_u=\|\widehat O_u-D_u\|$.
The $D_u$ are contractions and their expectations factor in $|s\rangle$ because their supports are disjoint.
The connected correlation of $X,Y$ is bilinear and bounded in modulus by $2\|X\|\|Y\|$.
Applying this to $(\widehat O_x-D_x,\widehat O_y)$ and $(D_x,\widehat O_y-D_y)$ gives
\begin{align}
 \max_s |C_s(A,B)|\le 2(\delta_x+\delta_y).
 \label{eq:ib-cluster-trunc}
\end{align}

To bound the errors, let $F_P(X)=(X+PXP)/2$ for a single-site Pauli matrix $P$.
Each $F_P$ is a contraction and $X-F_P(X)=[X,P]P/2$.
The composition $F_{\sigma_j^z}F_{\sigma_j^x}$ annihilates every Pauli product nontrivial at $j$ and fixes the rest.
Composing over $j\notin S$ thus gives $\Pi_S$.
Telescoping the product of these contractions gives
\begin{align}
 \|X-\Pi_S(X)\|\le \frac12\sum_{j\notin S}\sum_{a\in\{x,z\}}\|[X,\sigma_j^a]\|.
\end{align}
For each site define its distance to the farther ball by
\begin{align}
 r_j=\max\{|j-x|,|j-y|\}-R =d/2+|j-(x+y)/2|-R .
\end{align}
Disjointness gives $d\ge2R+1$, so $r_j\ge r_*:=\lceil d/2\rceil-R\ge1$, with at most two sites at each value of $r_j$.
For $j\notin S_u$ we have $|j-u|=r_j+R$, so $B_{r_j-1}(j)$ misses $B_R(u)$.
A best approximant to $\tau_j^a$ on $B_{r_j-1}(j)$ therefore commutes
with $O_u$. Subtracting it gives
\begin{align}
 \|[\widehat O_u,\sigma_j^a]\| =\|[O_u,\tau_j^a]\| \le 2\operatorname{tail}(\tau_j^a,j,r_j-1,L) \le 2C_j e^{-(r_j-1)/\xi}.
\end{align}
Here $\|O_u\|=1$ and we used the same $U$ for both observables and all sites.

Put $q=e^{-1/(2\xi)}$ and $G=\bigcap_j\{C_j\le e^{r_j/(2\xi)}\}$.
Each site occurs in just one of the two sums over the complements of
$S_x,S_y$. Summing over the two Pauli components cancels the factor
$1/2$ in the partial trace bound. By Eq.~\eqref{eq:ib-cluster-trunc},
almost surely on $G$,
\begin{align}
 \max_s |C_s(A,B)| \le 4e^{1/\xi}\sum_j q^{r_j} \le \frac{8e^{1/\xi}q^{r_*}}{1-q} \le C e^{-cd},
\end{align}
where $c=1/(4\xi)$ and $C=8e^{(R+2)/(2\xi)}/(1-q)$.
For $k>1$, a union bound using Eq.~\eqref{eq:intro-prob} and Table~\ref{tab:intro-spatial-test} yields
\begin{align}
 \P(G^c) &\le \sum_j\frac{K_k}{\log^k(1+e^{r_j/(2\xi)})} \le 2K_k(2\xi)^k\sum_{r=r_*}^{\infty}r^{-k} \le D_k(1+d)^{1-k}.
\end{align}
Keeping the first term and integrating $t^{-k}$ from $r_*$ to infinity
bounds the sum by $(1+1/(k-1))r_*^{1-k}$. Since $1+d\le(2R+3)r_*$,
we can take $D_k=2K_k(2\xi)^k(1+1/(k-1))(2R+3)^{k-1}$.
This proves Eq.~\eqref{eq:intro-cluster-prob} at order $m=k-1$.

On $G^c$ we use $|C_s(A,B)|\le2$, obtaining
\begin{align}
 2^{-L}\sum_s\mathbb{E}[|C_s(A,B)|] \le\mathbb{E}\!\left[\max_s|C_s(A,B)|\right] \le C e^{-cd}+2D_k(1+d)^{-m}.
\end{align}
Thus Eqs.~\eqref{eq:intro-cluster-prob} and~\eqref{eq:intro-cluster-mean} hold with $K_m=2D_k+C\sup_{t\ge0}(1+t)^m e^{-ct}<\infty$ in Definition~\ref{def:intro-cluster}.
All constants are uniform in $L$, the centers and the Pauli products at fixed $R$.
Under \linftyliom\ take $k=m+1$ for each $m>0$ with the same $U$, prefactors and $\xi$, so $C$ and $c$ are independent of $m$.
\end{proof}

\subsection{Comparing the localization bounds}\label{subsec:iv-hierarchy}

We compare the two hierarchies in Table~\ref{tab:intro-spatial-test}.
The same local approximation used for memory also allows us to
measure or flip a dressed spin.

\begin{proof}[Proof of Proposition~\ref{prop:ib-memory}]
We approximate a conserved spin by an observable in $B_r(i)$,
as suggested by Ref.~\cite[Sec.~3, item~(iv)]{imbrie2017local}.
Fix $L$, a site $i$ and an integer $r\ge1$ before sampling the disorder.
By Eq.~\eqref{eq:intro-prob} and Table~\ref{tab:intro-spatial-test},
\begin{align}
 \P\{C_i>e^{r/(2\xi)}\} \le \frac{K_k}{\log^k(1+e^{r/(2\xi)})} \le K_k(2\xi)^k r^{-k}.
\end{align}
Outside this event and the null set in Definition~\ref{def:fgliom},
take $T=\tau_i^z$. By Definition~\ref{def:iom}, $T$ is a conserved
traceless Hermitian involution.

Write $I=\mathbf1$ for the identity, put $S=B_r(i)$ and take
\begin{align}
 A=\Pi_S(T),\qquad \Pi_S(X)=2^{-|S^c|}\Tr_{S^c}(X)\otimes I_{S^c}.
\end{align}
As in Sec.~\ref{subsec:iv-cluster}, $\Pi_S$ averages conjugations
by Pauli strings on $S^c$. It preserves trace and adjoints, fixes
$\A_S$ and contracts the operator norm.
In particular, $A$ is a traceless Hermitian contraction supported in $S$.
For every $D\in\A_S$ we have $T-A=(T-D)-\Pi_S(T-D)$, so minimizing over $D$ in Eq.~\eqref{eq:spatial-tail} gives
\begin{align}
 \|T-A\|\le 2\operatorname{tail}(T,i,r,L) \le 2 C_i e^{-r/\xi}\le 2e^{-r/(2\xi)}.
\end{align}
Conservation and unitary evolution give $\|A(t)-T\|=\|A-T\|$ for all $t$.
As $|2^{-L}\Tr X|\le\|X\|$ and $A(t)A-I=(A(t)-T)A+T(A-T)$, we obtain
\begin{align}
 |C_A(t)-1|\le \|A(t)-T\|\,\|A\|+\|T\|\,\|A-T\| \le 4e^{-r/(2\xi)}.
\end{align}
Cyclicity of the trace gives $\overline{C_A(t)}=C_A(t)$, proving Eq.~\eqref{eq:ib-local-memory} for the same $A$ at every $t\ge0$.
The event that such an $A$ exists is measurable, since the inequalities at all $t\ge0$ are closed conditions on $(H_L,A)$ and the set of allowed $A$ is compact.
For real $r\ge1$ put $n=\lfloor r\rfloor$. Since $B_r(i)=B_n(i)$,
the same error bound follows on $C_i\le e^{(n-r/2)/\xi}$.
The failure probability is $O(r^{-k})$ uniformly in $L,i$,
since $n-r/2\ge r/4$ for $r\ge4$ and the bounded range $1\le r<4$
can be absorbed into the constant.
\end{proof}

\emph{The hierarchy in Fig.~\ref{fig:intro-liom}.}
In each implication we keep the diagonalizer of Definition~\ref{def:fgliom}.
For full LIOM localization take $C_i=C_*$, which gives \pliom$(1)$ with $\alpha=1$ and $K=C_*$.
Under \pliom$(1)$, for each $k>0$,
\begin{align}
 \sup_{M>0}\log^k(1+M)\min\{1,KM^{-\alpha}\}<\infty,
\end{align}
so the same $\xi$ and $C_i$ give \linftyliom.
Likewise $L_k$-LIOM gives $L_h$-LIOM for $0<h<k$ by splitting at $\log(1+M)=1$ and taking $K_h=\max\{1,K_k\}$.
For the exceptional events in Fig.~\ref{fig:intro-liom} we have
\begin{align}
 p(r)=\sup_{L,i}\P\{C_i>e^{r/(2\xi)}\}\le K_k(2\xi)^k r^{-k},\qquad r\ge1.
\end{align}
Thus $\sum_{r\ge1}p(r)$ converges for $k>1$ and $\sum_{r\ge1}r\,p(r)$ for $k>2$.

For the spatial profiles in Table~\ref{tab:intro-spatial-test},
suppose $f\le b f'$ with $b>0$. Replacing $f$ by $f'$ then replaces
$C_i$ by $bC_i$ and $K$ by $b^\alpha K$ in the power-law probability bound.
For $0<\beta<1$, $r^\beta\le r$ at every nonnegative integer $r$, so \pliom$(1)$ gives \pliom$(\beta)$ with $\mu=1/\xi$.
Since $\log^2(1+r)=o(r^\beta)$, the ratio $e^{-\mu r^\beta}/e^{-\mu\log^2(1+r)}$ is bounded, giving \qliom.
For each real $m\ge1$, completing the square gives
\begin{align}
 (1+r)^m e^{-\mu\log^2(1+r)}\le e^{m^2/(4\mu)}.
\end{align}
Hence \qliom\ gives \wliom\ with a common probability exponent $\alpha$.

To pass from \linftyliom\ to \wliom, put $R_i=\xi\log(1+C_i)$ and $b_m=\sup_{t\ge0}(1+t)^m e^{-t/\xi}<\infty$.
Bound the tail by one for $r\le R_i$ and by $C_i e^{-r/\xi}\le e^{-(r-R_i)/\xi}$
for $r>R_i$. In the second case $1+r\le(1+R_i)(1+r-R_i)$, so in both cases
\begin{align}
 (1+r)^m\operatorname{tail}(\tau_i^a,i,r,L) \le b_m(1+R_i)^m=:C_{i,m}.
\end{align}
For $M>2^m b_m$, the event $C_{i,m}>M$ implies $R_i>(M/b_m)^{1/m}/2$.
Since $\P\{R_i>t\}\le K_m(\xi/t)^m$ for $t>0$, we obtain
\begin{align}
 \P\{C_{i,m}>M\}\le b_m\max\{2^m,K_m(2\xi)^m\} M^{-1}
\end{align}
for all $M>0$, using the bound by one at smaller $M$.
Thus $\alpha=1$ works simultaneously for all $m\ge1$.

\emph{Incomparability of \linftyliom\ and \qliom.}
Both examples use the general class of Definition~\ref{def:famH}
and couple the endpoints directly. For $L\ge2$ let
\begin{align}
 D_L=\sum_{j=1}^L2^{-j}\sigma_j^z,\qquad P_L=\sigma_1^x\sigma_L^x,\qquad W=e^{\mathrm i\theta P_L},\qquad H_L=W D_L W^\dagger,
\end{align}
where $0\le\theta\le\pi/4$ and we specify $\lambda_L=\sin(2\theta)$ below.
At $L=1$ take $H_1=D_1$, $U=I$ and zero prefactors.
The spectrum is simple because each coefficient of $D_L$ exceeds the sum of all later ones.
For $U=W^\dagger$, a single-site Pauli operator $S$ commuting with $P_L$ is unchanged, while for $S$ anticommuting with $P_L$,
\begin{align}
 WSW^\dagger=\cos(2\theta)S+\mathrm i\lambda_L P_L S .
\end{align}
Only endpoint spins can change, and their tails are at most $\lambda_L$ for $r<L-1$ and zero thereafter.

Conversely, fix any diagonalizer and let $t$ be obtained from a spin
configuration $s$ by reversing the two endpoint spins.
Since the spectrum is simple, $W|s\rangle,W|t\rangle$ have distinct labels.
Some $\tau_i^z$ thus has opposite signs on these eigenvectors. On the
span of $|s\rangle,|t\rangle$, $P_L$ interchanges the two vectors and
$\tau_i^z=W(\pm\operatorname{diag}(1,-1))W^\dagger$ in that basis.
Hence $|\langle s|\tau_i^z|t\rangle|=\lambda_L$ for every labeling
and choice of phases.
For $n=\lfloor(L-2)/2\rfloor$ every ball $B_n(i)$ misses at least one endpoint, so every operator supported there has zero matrix element between $s$ and $t$.
Taking the matrix element of the approximation error between these two states gives
\begin{align}
 f(n)\max_{1\le i\le L} C_i\ge\lambda_L .
 \label{eq:ivf-endpoint}
\end{align}
The site detecting the rotation may depend on the sample, so we use a union bound over all $L$ sites.

First take $\lambda_L=\mathbf1_{\{\omega_1<p_L\}}$ with $p_L=\exp[-(\log L)^{3/2}]$.
For $U=W^\dagger$ take $\xi=1$ and $C_i=e^{L-2}\lambda_L$ at the endpoints,
zero elsewhere. The probability of exceeding $M>0$ at either endpoint
is $p_L$ for $M<e^{L-2}$ and zero otherwise. Thus \linftyliom\ holds,
since for every $k>0$
\begin{align}
 \sup_{L\ge2}p_L\log^k(1+e^{L-2}) \le\sup_{L\ge2}e^{k\log L-(\log L)^{3/2}}<\infty .
\end{align}
If \qliom\ held, Eq.~\eqref{eq:ivf-endpoint} and the threshold $M=e^{\mu\log^2(1+n)}/2$ would give
\begin{align}
 p_L\le 2^\alpha L K e^{-\alpha\mu\log^2(1+n)}=o(p_L),
\end{align}
a contradiction since $\log(1+n)=\log L+O(1)$.

Next take $\lambda_L=e^{-\log^2 L}$ deterministically.
For $r<L-1$ this is at most $e^{-\log^2(1+r)}$, so \qliom\ holds with $\mu=\alpha=K=1$ and prefactors one.
If \linftyliom\ held, Eq.~\eqref{eq:ivf-endpoint} would force $\max_i C_i\ge e^{n/\xi-\log^2 L}$ almost surely.
Taking half this threshold and using just order two gives
\begin{align}
 1\le \frac{L K_2}{\log^2(1+\tfrac12 e^{n/\xi-\log^2 L})}=O(L^{-1}),
\end{align}
a contradiction since $n/\xi-\log^2 L$ grows linearly in $L$.

\emph{Local measurements and spin flips.}
The dressed $z$ and $x$ spins read and reverse a label, respectively~\cite[arXiv version, Eqs.~(3)--(4)]{huse_phenomenology_2014}.
Under $L_k$-LIOM with $k>0$, fix $i$ and an integer $r\ge1$ before sampling the disorder.
As in the proof of Proposition~\ref{prop:ib-memory}, almost surely on
$C_i\le e^{r/(2\xi)}$ the local Hermitian contractions
$D_a=\Pi_{B_r(i)}(\tau_i^a)$ satisfy $\|D_a-\tau_i^a\|\le\eta:=2e^{-r/(2\xi)}$
for both $a=x$ and $a=z$.
Round each eigenvalue of $D_a$ to the nearer of $\pm1$, taking zero to $+1$, and write $V_a$ for the resulting Hermitian unitary on the ball.
With the measurable choice of $U$ from Sec.~\ref{subsec:iv-cluster}, these operators are measurable by Borel functional calculus.
For any normalized eigenvector $v$ of $D_a$ with eigenvalue $\lambda$, the reverse triangle inequality gives $1-|\lambda|\le\|(\tau_i^a-D_a)v\|\le\eta$.
Hence $\|V_a-D_a\|\le\eta$ and $\|V_a-\tau_i^a\|\le2\eta$.
In $|E_s\rangle$ the probability that measuring $V_z$ gives the wrong sign is
\begin{align}
 \left\|\frac{I-s_iV_z}{2}|E_s\rangle\right\|^2 =\tfrac14\|(V_z-\tau_i^z)|E_s\rangle\|^2\le\eta^2.
\end{align}
Let $s^{(i)}$ denote $s$ with $s_i$ reversed. By Definition~\ref{def:iom},
$\tau_i^x|E_s\rangle=|E_{s^{(i)}}\rangle$. Projecting
$(V_x-\tau_i^x)|E_s\rangle$ onto the orthogonal complement of this state gives
\begin{align}
 1-|\langle E_{s^{(i)}}|V_x|E_s\rangle|^2\le4\eta^2.
\end{align}
Both estimates hold for all labels at once outside a disorder event of probability at most $K_k(2\xi)^kr^{-k}$.
Including the measurement or flip error adds at most $4\eta^2=16e^{-r/\xi}$ to this failure probability, still giving $O(r^{-k})$.

\emph{Mean clustering under \wliom.}
Use the partition and distances of Sec.~\ref{subsec:iv-cluster}, with
$r_j\ge r_*=\lceil d/2\rceil-R\ge1$ and at most two sites at each distance.
To choose $U$ measurably as in Sec.~\ref{subsec:iv-area}, impose the
closed constraints in Table~\ref{tab:intro-spatial-test} simultaneously
for all positive integer powers. For real $h\ge1$, use the prefactor
and probability constant for $\lceil h\rceil$.
For $m>0$ choose an integer $p$ with $p\min\{1,\alpha\}\ge2(m+1)$ and denote the prefactors at power $p$ by $C_{j,p}$.
Let $G_p=\bigcap_j\{C_{j,p}\le r_j^{p/2}\}$.
On $G_p$ the tail at radius $r_j-1$ is at most $C_{j,p}r_j^{-p}\le r_j^{-p/2}$ almost surely.
The commutator estimate and Eq.~\eqref{eq:ib-cluster-trunc} then give $\max_s|C_s(A,B)|\le8\sum_{r\ge r_*} r^{-p/2}$, while the union bound gives $\P(G_p^c)\le2K_p\sum_{r\ge r_*}r^{-p\alpha/2}$.
Using $|C_s(A,B)|\le2$ on $G_p^c$ and summing as before gives
\begin{align}
 \mathbb{E}\!\left[\max_s |C_s(A,B)|\right] \le (8+4K_p)\left(1+\frac1m\right)(2R+3)^m(1+d)^{-m}.
\end{align}
This proves the uniform-weight version of criterion~(vii)~\cite[Sec.~1.2, Theorem~1.1, Eq.~(1.6)]{imbrie_many-body_2016} for every $m>0$.

\emph{Eigenstate area law under \wliom.}
Let $\alpha>0$ be the common probability exponent in Table~\ref{tab:intro-spatial-test}.
Choose $0<q<\min\{1,\alpha\}$ and an integer $m>1/q$.
Use the same measurable diagonalizer as for mean clustering and
write $C_{i,m}$ for the prefactor at order $m$.
Integrating its tail gives
\begin{align}
 \mathbb{E}\big[(C_{i,m})^q\big] =q\int_0^\infty t^{q-1}\P\{C_{i,m}>t\}\,dt \le 1+qK_m\int_1^\infty t^{q-1-\alpha}\,dt =1+\frac{qK_m}{\alpha-q}.
\end{align}
For $i\le x$, set $n_i=1+x-i$ and $T_i=\min\{1,C_{i,m}n_i^{-m}\}$.
The mismatch estimate in the proof of Lemma~\ref{lem:ib-entropy} gives $\epsilon_i(s)\le T_i$ simultaneously for all $s$.
By Eq.~\eqref{eqn:sh}, the entropy is bounded by the sum of
$h_2(\epsilon_i(s))$. Since $\epsilon_i(s)\le T_i$, we have
\begin{align*}
 h_2(\epsilon_i(s))\le T_i(1-\log T_i)
 \le \frac{T_i^q}{1-q},
\end{align*}
where the case $T_i=0$ is understood by continuity.
Taking the maximum before averaging and counting each distance once proves Eq.~\eqref{eq:intro-area},
\begin{align}
 \sup_{L,x}\mathbb{E}\!\left[\max_s S(|E_s\rangle;x)\right] \le \frac{1+qK_m/(\alpha-q)}{1-q}\sum_{n=1}^\infty n^{-mq} <\infty .
\end{align}

\emph{Bounded energy transport under \wliom.}
Suppose that $(H_L)$ satisfies \wliom\ and that $H_L=\sum_j\mathfrak h_j$ has measurable Hermitian local energies satisfying Eq.~\eqref{eq:intro-energy-density} with fixed $\ell,J$.
Choose an integer $m>2(1+\alpha)/\alpha$ and put $q=m\alpha/(1+\alpha)>2$,
where $\alpha$ is the probability exponent in Table~\ref{tab:intro-spatial-test}.
The prefactors $C_i=C_{i,m}$ satisfy $\P\{C_i>M\}\le K_m M^{-\alpha}$
for $M>0$, uniformly in $L,i$. Almost surely
$\operatorname{tail}(\tau_i^z,i,s,L)\le C_i(1+s)^{-m}$ for every site
$i$ and integer $s\ge0$.
As in Sec.~\ref{subsec:transport}, use $[\tau_i^z,H_L]=0$ to express
the bound in terms of pairs across the cut,
\begin{align}
 \sup_{t\in\R}\|H_{\le x}(t)-H_{\le x}\| &\le \sum_{(i,j)\in\mathcal P_x}\|[\tau_i^z,\mathfrak h_j]\|,
\end{align}
with $\mathcal P_x$ as in that section.
Write $R=\lfloor\ell\rfloor$ and $r=|i-j|$.
Each commutator has norm at most $2J$. For $r>R$, subtract a best
approximant to $\tau_i^z$ on $B_{r-R-1}(i)$. This ball is disjoint
from $B_R(j)$, improving the bound to $2J\min\{1,C_i(r-R)^{-m}\}$.
Splitting at $C_i=(r-R)^{m/(1+\alpha)}$ gives
\begin{align}
 \mathbb{E}\min\{1,C_i(r-R)^{-m}\} &\le (r-R)^{-q}+\P\{C_i>(r-R)^{m/(1+\alpha)}\} \le (1+K_m)(r-R)^{-q}.
\end{align}
Since at most $2r$ ordered pairs at distance $r$ cross a fixed cut, we obtain Eq.~\eqref{eq:intro-transport},
\begin{align}
 \sup_{L,x}\mathbb{E}\!\left[\sup_{t\in\R}\|H_{\le x}(t)-H_{\le x}\|\right] &\le 4J\left(\sum_{r=1}^{R}r+(1+K_m)\sum_{r>R}r(r-R)^{-q}\right)<\infty .
\end{align}

\begin{ex}[Sharpness of the area-law threshold]\label{ex:ib-area}
Fix $0<k\le1$ and let $N=\lfloor(1-\omega_0)^{-1/k}\rfloor$ with $\omega_0$ as in Definition~\ref{def:famH}.
Then $\P\{N\ge j\}=j^{-k}$ for every integer $j\ge1$.
For each $L$, set $x=\lfloor L/2\rfloor$ and $m=\min\{N,x\}$.
On each of the disjoint pairs $(x-j+1,x+j)$, $1\le j\le m$, map the computational basis in a fixed order to the four Bell states
\begin{align}
 \frac{|{+}{+}\rangle\pm|{-}{-}\rangle}{\sqrt2}, \qquad \frac{|{+}{-}\rangle\pm|{-}{+}\rangle}{\sqrt2}.
\end{align}
Let $U^\dagger$ be the tensor product of these maps with the identity on all remaining sites, and define
\begin{align}
 H_L=U^\dagger\left(\sum_{i=1}^L 3^{-i}\sigma_i^z\right)U.
\end{align}
This family is measurable and has simple spectrum, since the first differing sign at site $i$ contributes $2\cdot3^{-i}>2\sum_{h>i}3^{-h}$ in absolute value to the energy difference.

Each $\tau_i^a$ acts only on site $i$ and, if paired, its partner at distance $2j-1<2m$.
Its tail vanishes for $r\ge2m$ and is at most one for smaller radii by taking the zero approximant.
Thus $\xi=1$ and $C_i=e^{2m}$ work simultaneously for all sites and axes.
Since $\log(1+C_i)\le (2+\log 2)N$ and $\P\{N>t\}=(\lfloor t\rfloor+1)^{-k}\le t^{-k}$ for $t>0$, these prefactors satisfy
\begin{align}
 \P\{C_i>M\}\le \frac{(2+\log 2)^k}{\log^k(1+M)} \qquad(M>0).
\end{align}
Each pair contributes the reduced state $I/2$ on the left, so every eigenstate has entropy $m\log 2$ at the central cut.
It follows that
\begin{align}
 \mathbb{E}\!\left[\max_s S(|E_s\rangle;x)\right] =(\log 2)\sum_{j=1}^x \P\{N\ge j\} =(\log 2)\sum_{j=1}^x j^{-k},
\end{align}
which diverges as $L\to\infty$.
This example uses the general class of Definition~\ref{def:famH}, in which the interaction range may grow with $L$.
\end{ex}

\subsection{Classical simulation of spin measurements}\label{subsec:iv-bpp}

We truncate the Hamiltonian around each measured site as in
Ref.~\cite[Sec.~IV.B, Eqs.~(19)--(23)]{kim2014local}.
Since the score in Definition~\ref{def:bpp} can depend on all outcomes,
we need the joint law and a simultaneous error bound for all measured
sites in one disorder configuration.

\begin{proof}[Proof of Corollary~\ref{cor:ib-bpp}]
Ehrenberg et al.%
~\cite[Sec.~II, Problem~1 and Sec.~IV, Theorem~1]{ehrenberg2022simulationcomplexitymanybodylocalized}
assume access to the factors of the diagonalizing unitary and the
diagonal couplings. Here the algorithm samples the local terms jointly
as in Definition~\ref{def:bpp}. The diagonalizer enters only in the error estimate.

\emph{A bound at fixed disorder.}
Integrating Eq.~\eqref{eq:intro-cone} would introduce a factor
of $|t|$ in front of the polynomial tail. We instead integrate
at fixed disorder before averaging.
Write $\lambda=1/(32\xi)$ and for a fixed site $i$ set
\begin{align}
 M_i=\max\{1,\max_j C_j e^{-\lambda|j-i|}\}.
\end{align}
In this proof $C$ may change from line to line and depends only
on $k$ and the uniform bounds. For $u\ge0$, a union bound and
Table~\ref{tab:intro-spatial-test} give
\begin{align}
 \P\{M_i>e^u\}\le 2K_k\sum_{r\ge0}\bigl[\log(1+e^{u+\lambda r})\bigr]^{-k}\le C(1+u)^{1-k}.
 \label{eq:ib-bpp-prefactor}
\end{align}
There are at most two sites at each distance. The last inequality
follows by integral comparison for $k>1$, using $\log(1+e^w)\ge c(1+w)$ for $w\ge0$ and some $c>0$.

Fix a disorder configuration admitting $U$ as in Definition~\ref{def:fgliom}.
For an observable $F$ write $\widehat F=UFU^\dagger$.
The partial trace estimate in Sec.~\ref{subsec:iv-cluster} implies
\begin{align}
 \|X-\Pi_S(X)\|\le\sum_{l\notin S}\max_{a=x,y,z}\|[X,\sigma_l^a]\|.
\end{align}

If $F$ is supported in $B_\ell(j)$, then for every integer $r\ge0$,
\begin{align}
 \|\widehat F-\Pi_{B_r(j)}(\widehat F)\|\le C\|F\|M_i e^{\lambda |j-i|-31\lambda r}.
 \label{eq:ib-bpp-rotated}
\end{align}
We take $\ell$ integral by rounding up if necessary.
For $r\ge\ell$ and $u=|l-j|>r$, approximate $\tau_l^a$ on $B_{u-\ell-1}(l)$, disjoint from the support of $F$.
By Eq.~\eqref{eq:spatial-tail},
\begin{align}
 \|[\widehat F,\sigma_l^a]\|=\|[F,\tau_l^a]\|\le 2\|F\|C_l e^{-(u-\ell-1)/\xi}\le C\|F\|M_i e^{\lambda|j-i|-31\lambda u}.
\end{align}
Summing the geometric series proves Eq.~\eqref{eq:ib-bpp-rotated}
for $r\ge\ell$. For $r<\ell$ use $2\|F\|$ and increase $C$.

Let $P$ be either outcome projector for a Pauli measurement at $i$.
For $d=|j-i|\ge1$ and $s\in\R$, we claim that
\begin{align}
 \|[P(s),\mathfrak h_j]\|\le C J M_i(1+J|s|)e^{-2\lambda d}.
 \label{eq:ib-bpp-pair}
\end{align}
Put $b_0=\lfloor d/8\rfloor$, $S=B_{6b_0}(i)$, $A=\Pi_{B_{b_0}(i)}(\widehat P)$ and $B=\Pi_{B_{b_0}(j)}(\widehat{\mathfrak h}_j)$.
Write $D=\widehat H_L$, $D_1=\Pi_S(D)$ and $D_2=D-D_1$.
Both $D_1$ and $D_2$ are diagonal and Hermitian, so their evolutions commute.
Evolution by $D_1$ keeps $A$ supported in $S$, disjoint from the support of $B$ since $7b_0<d$.
Evolution by $D_2$ changes $A$ by at most $|s|\|[D_2,A]\|$, by integrating the Heisenberg equation.
Unitary invariance, $\|A\|\le1$ and $\|B\|\le J$ now give
\begin{align}
 \|[P(s),\mathfrak h_j]\|\le 2J\|\widehat P-A\|+2\|\widehat{\mathfrak h}_j-B\|+2J|s|\|[D_2,A]\|.
\end{align}

To estimate $[D_2,A]$, put $g_l=\widehat{\mathfrak h}_l$ and $u=|l-i|$.
For $u\le3b_0$, the ball $B_{3b_0}(l)$ lies in $S$.
Subtracting $\Pi_{B_{3b_0}(l)}(g_l)$, which $\Pi_S$ fixes, and using Eq.~\eqref{eq:ib-bpp-rotated} gives
\begin{align}
 \|[g_l-\Pi_S(g_l),A]\|\le4\|g_l-\Pi_{B_{3b_0}(l)}(g_l)\|\le C J M_i e^{-90\lambda b_0}.
\end{align}
For $u>3b_0$, the ball $B_{u-b_0-1}(l)$ misses the support of $A$.
Since exterior Pauli strings commute with $A$, we have $[g_l-\Pi_S(g_l),A]=(1-\Pi_S)[g_l,A]$.
Subtracting the approximation to $g_l$ on this disjoint ball gives
\begin{align}
 \|[g_l-\Pi_S(g_l),A]\|\le4\|g_l-\Pi_{B_{u-b_0-1}(l)}(g_l)\|\le C J M_i e^{-30\lambda u+31\lambda b_0}.
\end{align}
Summing over the at most $6b_0+1$ nearby sites and the geometric
tail for $u>3b_0$ gives $\|[D_2,A]\|\le C J M_i e^{-59\lambda b_0}$.
For the other two errors Eq.~\eqref{eq:ib-bpp-rotated} gives the
factors $e^{-31\lambda b_0}$ and $e^{\lambda d-31\lambda b_0}$,
respectively. Since $d\le8b_0+7$, this proves Eq.~\eqref{eq:ib-bpp-pair}.

\emph{Truncating the physical dynamics.}
For $R\ge\ell$ truncate $H_L$ to
$H_{i,R}=\sum_{|j-i|\le R-\ell}\mathfrak h_j$.
This operator is supported in the window $W_i=B_R(i)$.
Write $\alpha_s^G$ for Heisenberg evolution under $G$.
Differentiating $\alpha_{t-s}^{H_{i,R}}(\alpha_s^{H_L}(P))$
in $s$, integrating from $0$ to $t$ and using unitary invariance gives
\begin{align}
 \|P(t)-\alpha_t^{H_{i,R}}(P)\|&\le\int_0^{|t|}\sum_{|j-i|>R-\ell}\|[P(\operatorname{sgn}(t)s),\mathfrak h_j]\|\,ds \le C M_i J|t|(1+J|t|)e^{-2\lambda R},
\end{align}
where we summed Eq.~\eqref{eq:ib-bpp-pair} over the omitted centers.
This uses only the LIOM bound on the full chain.

Set $\delta=1/[1024(L+1)]$ and $R=A_0\lceil\log_2(n+2)\rceil$ for a sufficiently large fixed integer $A_0$.
By Eq.~\eqref{eq:ib-bpp-prefactor}, the probability that $M_i>e^{\lambda R}$ at any measured site is at most $Cq(1+\lambda R)^{1-k}$.
Since $q=O((\log(n+2))^{k-1})$, we can make this at most $1/16$ by increasing $A_0$.
On the complementary event both projectors at every measured site have truncation error at most $C J|t|(1+J|t|)e^{-\lambda R}$.
As $|t|$ and $L$ are polynomially bounded, one choice of $A_0$ makes this at most $\delta$ and ensures $R\ge\ell$ for all inputs.
The algorithm need not test this event. We fix $A_0$ using only the
uniform bounds, including the polynomial bounds and the constant in the estimate for $q$.

\emph{Finite precision.}
Sample all local terms jointly as in Definition~\ref{def:bpp}, with
operator norm errors at most $2^{-b}$ simultaneously for one disorder
configuration. Keep this sample throughout. Taking Hermitian parts
preserves the error bound. Write $\widetilde H_{i,R}$ for the resulting
window Hamiltonian. For the rational time $t$, choose $b=O(\log(n+2))$
so that $2|t|L2^{-b}\le\delta$. Integrating the derivative of
$e^{-\mathrm i(t-s)H_{i,R}}e^{-\mathrm i s\widetilde H_{i,R}}$ bounds
the propagator error by $|t|\|H_{i,R}-\widetilde H_{i,R}\|\le |t|L2^{-b}$
and hence the error in each projector by $\delta$.

To retain exact unitarity when conditioning on rare outcomes, we use
matrices with rational real and imaginary parts. For $X=t\widetilde H_{i,R}$ set
\begin{align}
 V_i=\left[(\mathbf1+\mathrm i X/(2N))^{-1}(\mathbf1-\mathrm i X/(2N))\right]^N.
\end{align}
On an eigenvalue $z$ of $X$ this acts by $e^{-2\mathrm iN\arctan(z/(2N))}$.
Integrating $u^2/(1+u^2)$ gives $|y-\arctan y|\le |y|^3/3$, whence $\|V_i-e^{-\mathrm i X}\|\le\|X\|^3/(12N^2)$.
Since $\|X\|\le |t|L(J+1)$, a polynomially bounded integer $N$ makes the error at most $\delta/2$.
Thus the two rational projectors $Q_i^\pm=V_i^\dagger P_i^\pm V_i$, where $P_i^\pm$ are the specified single-site projectors, satisfy
\begin{align}
 \|Q_i^\pm-P_i^\pm(t)\|\le3\delta
\end{align}
simultaneously on the event above.

The window dimension is at most $D_*=2^{2R+1}$, polynomial in $n$.
Clearing denominators gives a matrix of Gaussian integers of polynomial
bit length. If the entries have modulus at most $2^B$, the determinant
expansion bounds each minor of order $d$ by $d!\,2^{dB}$.
Gaussian elimination with pivoting and reduced fractions uses ratios of
such minors, as seen by bordering the pivot block with one row and one column.
Thus we can compute the determinant and cofactors in polynomial time
and use a common denominator for the inverse.
For powers with a common denominator, each multiplication by the fixed matrix adds at most its entry and denominator bit lengths plus $O(\log(2D_*))$ bits.
The polynomial number of multiplications thus preserves polynomial bit length.

\emph{Sampling overlapping windows.}
Process the measured sites from left to right and restore the input
order when evaluating the score. The exact Heisenberg projectors at
distinct sites commute, so measuring them sequentially in the initial
state gives the requested joint law. We measure the $Q_i^\pm$ in the
same order, without assuming that they commute.
For mixed product inputs, purify each factor separately for this comparison and let all projectors act trivially on the purifying systems.
For any pair of complementary projectors $T^\pm$, the map $w\mapsto\sum_{\epsilon=\pm}|\epsilon\rangle\otimes T^\epsilon w$ is an isometry recording the outcome.
At each site replacing the exact pair by the rational pair changes this isometry by at most $3\sqrt2\,\delta$ in norm.
Telescoping the product of isometries therefore changes its output unit vector by at most $3\sqrt2\,q\delta$.
The same bound holds for total variation distance. For unit vectors
$u,w$ with outcome components $u_z,w_z$, Cauchy--Schwarz gives
\begin{align}
 \tfrac12\sum_z\bigl|\|u_z\|^2-\|w_z\|^2\bigr|\le\tfrac12\left(\sum_z\|u_z-w_z\|^2\right)^{1/2}\left(\sum_z(\|u_z\|+\|w_z\|)^2\right)^{1/2}\le\|u-w\|.
\end{align}

Store the unnormalized density matrix $\rho$ on the current window.
Initialize it with the product of the one-site input states on the
first window. A nonzero rational vector $z$ gives the one-site
density matrix $zz^\dagger/(z^\dagger z)$ in polynomial time.
For each sign form $\rho_\pm=Q_i^\pm\rho Q_i^\pm$ and choose the plus sign with probability $\Tr(\rho_+)/\Tr(\rho)$, keeping the corresponding $\rho_\pm$.
To move to the next window, trace out sites no longer in it and tensor in the initial one-site states of the new sites.
Both window endpoints are nondecreasing. Discarded sites are never
used again, and new sites have not been acted on. For a product input
the update is therefore exact, even for disjoint windows.
If $q=0$, the score is evaluated on the empty record.

Scalar factors cancel from each probability ratio, so we can store $\rho$ up to scale as a matrix of Gaussian integers.
Clear a common denominator in the chosen projector. If the resulting
entries have at most $B$ bits, the update increases the entry lengths
of $\rho$ by at most $2B+O(\log(2D_*))$ bits.
Partial traces add at most $O(\log(2D_*))$ bits each and every input factor is inserted at most once.
Thus exact arithmetic along the sampled path takes polynomial time even if its probability is very small.
Round the plus probability down to a multiple of $2^{-w}$ with $2^{-w}\le\delta$ and $w=O(\log(n+2))$, and use $w$ fair bits.
This preserves probabilities zero and one.
Coupling the two samplers while their prefixes agree gives total variation error at most $q\delta$ from rounding.

\emph{Decision.}
On the event that all truncation errors are at most $\delta$, the total
variation error is at most $(3\sqrt2+1)q\delta$. Since the score lies in
$[-1,1]$, the error in its mean $v$ is at most twice this amount, less
than $1/32$. Evaluating the score to accuracy $1/128$ and clipping it
to $[-1,1]$ leaves a margin of at least $1/16$ from $\theta$ on the
correct side whenever the corresponding inequality for $v$ in
Eq.~\eqref{eq:decision-promise} holds.
Generate $4096$ records with fresh fair bits and the same sampled terms.
Answer Yes if the average score is at least $\theta$. Conditional on the
disorder and sampled terms, the scores are independent, each with
variance at most one. On the event above, provided $v$ lies on the
promised side of the threshold by at least $1/8$, Chebyshev's inequality
bounds the probability of a wrong decision by $16^2/4096=1/16$.
Allowing $1/8$ for the disorder configurations outside the promise
event and $1/16$ for failure of the truncation bound gives a total
error of at most $1/8+1/16+1/16=1/4<1/3$.
The running time is polynomial on every draw.

For \linftyliom\ take $k=a+1$ to allow any fixed power $a>0$ of
$\log(n+2)$. Under \pliom$(1)$ the union bound gives
$\P\{M_i>e^u\}\le 2K e^{-\alpha u}\sum_{r\ge0}e^{-\alpha\lambda r}$
for $u\ge0$, and under full LIOM localization $M_i$ is uniformly bounded.
Increasing $A_0$ therefore covers all $q\le L$ in both cases,
as in Fig.~\ref{fig:intro-liom}.
\end{proof}

\section{Robust localization and the minimum gap}\label{sec:robust-gap-proof}

We prove Theorem~\ref{thm:main-robust} by allowing a general bound
on the perturbation. A lower bound on the minimum spacing controls the change
of the entire eigenbasis uniformly in the number of levels.
For the converse we mix two eigenstates whose energies attain
the minimum spacing. Two
distant dressed spins detect this rotation for every labeling
and choice of phases in the perturbed basis.

\subsection{The gap criterion}

Write $E_1\le\cdots\le E_N$ for the energies of $H_L$ on
$I_{0,L}=\{1,\ldots,L\}$, counted with multiplicity across all
symmetry sectors, where $N=2^L$. As in Definition~\ref{def:intro-gap},
\begin{align}
 \Delta_L=\Delta_{0,L}=\min_{1\le j<N}(E_{j+1}-E_j).
\end{align}

In Definition~\ref{def:intro-robust} replace $e^{-aL}$ by a
deterministic $\eta_L>0$. We call $(H_L)$ robust at this scale
and order $k$ if $(H_L+V_L)$ satisfies $L_k$-LIOM for every measurable
family of Hermitian perturbations with $\|V_L\|\le\eta_L$ almost
surely for every $L$. The perturbations may depend on the disorder and act on
the entire chain. Each family may have its own diagonalizers and
locality bounds.

For $0<k<\infty$, robustness is equivalent to $L_k$-LIOM for
$(H_L)$ together with the following estimate for some $b>0$
and $B_k<\infty$,
\begin{align}
 \P\{\Delta_L<\eta_L e^{bL}\}\le B_k(1+L)^{-k} \qquad(L\ge1).
 \label{eq:rgap-criterion}
\end{align}
Outside the exceptional event, $\|V_L\|/\Delta_L\le e^{-bL}$.
For $k=\infty$ we require a single $b$ at all finite orders and,
for each family, a common choice of diagonalizers, decay length
and prefactors. The constants $B_k$ and $K_k$ may depend on the order.

For $\eta_L=e^{-aL}$ we may decrease $b$ to lie in $(0,a)$,
which only shrinks the exceptional event. Setting $s=a-b$ then
gives Eq.~\eqref{eq:main-robust-gap}, and conversely $0<s<a$ gives
$b=a-s>0$. For fixed boundary conditions, if the law of
$\Delta_{o,L}$ is independent of $o\ge0$, then
$F_+(L,\delta)=\P\{\Delta_L<\delta\}$. Thus for the stationary
disorder in Theorem~\ref{thm:main-robust} the gap bound is equivalent
to $\mathrm{LLA}_k(s)$, after adjusting the constant for finitely many
small lengths.

\subsection{A gap controls the whole eigenbasis}

\emph{Comparing the two eigenbases.}
Fix $L$ and a disorder configuration $\boldsymbol\omega$. Write
\begin{align}
 H=H_L=H(\boldsymbol\omega,L),\qquad \widetilde H=H+V,\qquad V=V_L(\boldsymbol\omega).
\end{align}
Set $\Delta=\Delta_L(\boldsymbol\omega)$ and $\epsilon=\|V\|$.
For the diagonalizer $U$ of Definition~\ref{def:iom}, the columns
of $W=U^\dagger$ are the eigenvectors $|E_s\rangle$.
If $\Delta>0$, we can order the eigenvectors of $\widetilde H$ and
choose their phases so that the corresponding unitary $\widetilde W$
satisfies
\begin{align}
 \|\widetilde W-W\|\le 8\epsilon/\Delta .
 \label{eq:rgap-basis}
\end{align}
This bound is independent of $N$. For perturbation bounds on
spectral subspaces, see Ref.~\cite{davis1970rotation}.

For $\epsilon\ge\Delta/2$ use $\|\widetilde W-W\|\le2$.
Otherwise order both bases temporarily by increasing energy, with
columns $w_j,\widetilde w_j$ and energies $E_j,\widetilde E_j$.
To see Weyl's bound $|\widetilde E_j-E_j|\le\epsilon$%
~\cite{bhatia1997matrix}, take a unit vector $v$ in the intersection
of the spans of the first $j$ eigenvectors of $H$ and the last
$N-j+1$ of $\widetilde H$. The dimensions sum to $N+1$, so such
a vector exists. Its Rayleigh quotients satisfy
\begin{align}
 \widetilde E_j\le\langle v,\widetilde H v\rangle \le\langle v,Hv\rangle+\epsilon\le E_j+\epsilon .
\end{align}
Interchanging the two matrices gives the reverse bound.

Let $Q=W^\dagger\widetilde W$ be the matrix of overlaps, so $Q_{ij}=\langle w_i,\widetilde w_j\rangle$.
Choose the phase of each $\widetilde w_j$ so that $Q_{jj}$ is real and nonnegative.
Taking the inner product of $(H+V)\widetilde w_j=\widetilde E_j\widetilde w_j$ with $w_i$ gives
\begin{align}
 (\widetilde E_j-E_i)Q_{ij}=B_{ij},\qquad B=W^\dagger V\widetilde W .
\end{align}
Since consecutive energies of $H$ are separated by at least $\Delta$,
Weyl's bound gives, for $i\ne j$,
\begin{align}
 |\widetilde E_j-E_i|\ge |E_j-E_i|-\epsilon \ge |i-j|\Delta-\epsilon\ge\tfrac12|i-j|\Delta .
\end{align}

Let $D$ be the off-diagonal part of $Q$. For $v\in\C^N$,
Cauchy--Schwarz applied to row $i$ gives
\begin{align}
 |(Dv)_i|^2 &=\left|\sum_{j\ne i}\frac{B_{ij}v_j}{\widetilde E_j-E_i}\right|^2 \le\frac{4}{\Delta^2}\left(\sum_{j\ne i}|i-j|^{-2}\right)\sum_{j\ne i}|B_{ij}v_j|^2 \le\frac{16}{\Delta^2}\sum_{j\ne i}|B_{ij}v_j|^2.
\end{align}
We used $\sum_{j\ne i}|i-j|^{-2}\le2\sum_{n\ge1}n^{-2}\le4$.
Summing over $i$ and writing $e_j$ for the $j$th coordinate
vector in this ordering gives
\begin{align}
 \|Dv\|^2 \le\frac{16}{\Delta^2}\sum_j|v_j|^2\|Be_j\|^2 \le\frac{16\epsilon^2}{\Delta^2}\|v\|^2 ,
\end{align}
since $\|B\|=\epsilon$. Thus $\|D\|\le4\epsilon/\Delta$.

Each column of $Q$ has norm one and $0\le Q_{jj}\le1$, so
\begin{align}
 1-Q_{jj}\le\sqrt{1-Q_{jj}^2}=\|De_j\|\le\|D\|.
\end{align}
The diagonal and off-diagonal parts of $Q-I$ each have norm at most $\|D\|$, so
$\|\widetilde W-W\|=\|Q-I\|\le2\|D\|$. Permuting the columns
of both bases back to the original spin labels of $W$ preserves
this norm and proves Eq.~\eqref{eq:rgap-basis}.

\emph{Transferring the locality bound.}
Assume $(H_L)$ satisfies $L_k$-LIOM and Eq.~\eqref{eq:rgap-criterion}.
Fix an allowed perturbation family $(V_L)$. In the original spin labeling set
\begin{align}
 \tau_i^\alpha=W\sigma_i^\alpha W^\dagger,\qquad T_{L,i}(r)=\max_{\alpha\in\{x,y,z\}}\operatorname{tail}(\tau_i^\alpha,i,r,L).
 \label{eq:rgap-tail}
\end{align}
The minimum in Eq.~\eqref{eq:spatial-tail} is taken separately for
each component. Replacing $W$ by $\widetilde W$ defines
$\widetilde\tau_i^\alpha$ and $\widetilde T_{L,i}(r)$.

By $L_k$-LIOM we can choose $W$, a decay length $\xi>0$ and random prefactors $C_i=C_i(\boldsymbol\omega,L)$ such that
\begin{align}
 T_{L,i}(r)\le C_i e^{-r/\xi}\quad\text{almost surely},\qquad \P\{\log(1+C_i)>t\}\le K_k t^{-k}\quad(t>0).
 \label{eq:rgap-locality}
\end{align}
The same $W$ works for all sites and radii, with $\xi,K_k$ independent
of $L,i$. The probability bound uses $M=e^t-1$ in Table~\ref{tab:intro-spatial-test}.

Outside the event $\mathcal E_L=\{\Delta_L<\eta_L e^{bL}\}$, choose $\widetilde W$ as in Eq.~\eqref{eq:rgap-basis}.
Each Pauli matrix has norm one, so changing the basis on the two sides of $\sigma_i^\alpha$ gives
\begin{align}
 \|\widetilde\tau_i^\alpha-\tau_i^\alpha\| \le 2\|\widetilde W-W\| \le 16\|V_L\|/\Delta_L\le16 e^{-bL}.
\end{align}
Minimizing over local approximants and then maximizing over $\alpha$
gives, for $0\le r\le L$,
\begin{align}
 \widetilde T_{L,i}(r)\le C_i e^{-r/\xi}+16e^{-bL} \le (C_i+16)e^{-mr},\qquad m=\min\{1/\xi,b\}.
\end{align}

On $\mathcal E_L$ choose any orthonormal eigenbasis of $H_L+V_L$.
The zero approximant gives $\widetilde T_{L,i}(r)\le1$,
and the tail vanishes for $r\ge L$. Combining the two cases gives
\begin{align}
 \widetilde T_{L,i}(r)\le\widetilde C_i e^{-mr},\qquad \widetilde C_i=C_i+16+e^{mL}\mathbf1_{\mathcal E_L}.
\end{align}
Taking logarithms gives
\begin{align}
 \log(1+\widetilde C_i)\le\log18+\log(1+C_i)+mL\mathbf1_{\mathcal E_L}.
\end{align}
By Eq.~\eqref{eq:rgap-criterion}, for $t>0$,
\begin{align}
 \P\{mL\mathbf1_{\mathcal E_L}>t\} \le\mathbf1_{\{mL>t\}}B_k(1+L)^{-k}\le B_k m^k t^{-k}.
\end{align}
For $t>2\log18$, the sum can exceed $t$ only if one of its two
random terms exceeds $t/4$. A union bound and Eq.~\eqref{eq:rgap-locality} give
\begin{align}
 \P\{\log(1+\widetilde C_i)>t\}\le\widetilde K_k t^{-k} \qquad(t>0),
\end{align}
where we increase $\widetilde K_k$ to cover small $t$.
This proves $L_k$-LIOM for the perturbed family with decay length $1/m$.
If the spacing estimate has exponent $p>0$ instead of $k$, the same calculation gives $L_{\min\{k,p\}}$-LIOM.
At order $\infty$ the construction of the perturbed basis, decay length and prefactors works simultaneously at every finite order.

\subsection{A rotation that every labeling detects}

Assume robustness at scale $\eta_L$. Taking $V_L=0$ gives an
eigenbasis $W$ satisfying Eq.~\eqref{eq:rgap-locality}. Since the
perturbation will depend on $W$, choose $W=U^\dagger$ measurably
as in Sec.~\ref{subsec:iv-area}. The same argument applies to the
perturbed family once its prefactors are given.

\emph{Mixing the closest pair.}
For a spin configuration $z\in\{\pm1\}^L$ write $e_z=|z\rangle$,
so $We_z=|E_z\rangle$. Order the labels by energy, breaking ties
by a fixed ordering of the configurations. Take the first consecutive
pair $x,y$ attaining $\Delta_L$, in that order. Leaving the other
coordinate vectors fixed, replace $e_x,e_y$ by
\begin{align}
 x'=c e_x+h e_y,\qquad y'=-h e_x+c e_y,\qquad h=\frac{\eta_L}{2\max\{\eta_L,\Delta_L\}},\qquad c=\sqrt{1-h^2}.
 \label{eq:rgap-rotation}
\end{align}
Here $0<h\le1/2$ even for a degenerate pair.
Assign $x'$ and $y'$ the original energies of $e_x$
and $e_y$, respectively. The change in the two-dimensional block is
\begin{align}
 \Delta_L\begin{pmatrix}h^2&-hc\\-hc&-h^2\end{pmatrix}.
\end{align}
Its square is $\Delta_L^2h^2 I$, so the rotation costs
$h\Delta_L\le\eta_L/2$ in operator norm. To separate repeated
levels, add $j\eta_L/[2(N+1)]$ to the energy of the rotated basis
vector of original rank $j$, $1\le j\le N$. These shifts are strictly
increasing and smaller than $\eta_L/2$, so the perturbed Hamiltonian
has simple spectrum. Conjugating the total change by $W$ gives a measurable
Hermitian perturbation $V_L$ with $\|V_L\|\le\eta_L$.

By robustness, $H_L+V_L$ has a localized eigenbasis $\widetilde W$
with decay length $\widetilde\xi$, prefactors $\widetilde C_i$ and
constants $\widetilde K_k$ as in Eq.~\eqref{eq:rgap-locality}.
Since the perturbed spectrum is simple, the columns of
$W^\dagger\widetilde W$ are the rotated basis vectors up to
permutation and phases.

\emph{A lower bound independent of the labeling.}
For large $L$ we compare a perturbed spin flip near the left end
with an unperturbed one near the right end. For $i=1,2$ write
the perturbed spin flip in the original eigenbasis as
\begin{align}
 A_i=W^\dagger\widetilde\tau_i^x W =W^\dagger\widetilde W\sigma_i^x\widetilde W^\dagger W .
\end{align}
Each $A_i$ permutes the rotated basis vectors up to phases.
Whatever label $\widetilde W$ assigns to $x'$, flipping its first
or second sign gives two distinct labels, both different from the
original. At most one of $A_1x',A_2x'$ can therefore be proportional
to $y'$. Choose $i$ so that $A=A_i$ sends $x'$ to an unchanged
coordinate vector $e_u$, $u\notin\{x,y\}$, up to phase.

Since $e_y=h x'+c y'$ and $Ay'$ is orthogonal to $Ax'$, we have
\begin{align}
 |A_{uy}|=|\langle e_u,Ae_y\rangle| =h|\langle e_u,Ax'\rangle|=h .
\end{align}
Outside the rows and columns indexed by $x,y$, every entry of $A$
has modulus zero or one.

In these coordinates an unperturbed spin flip at $j$ is $F=\sigma_j^x$.
Write $F e_z=e_{F(z)}$, where $F(z)$ reverses the $j$th sign of $z$.
Since $F(y)\ne y$, keeping $F(u)$ and $F(y)$ outside $\{x,y\}$
requires excluding only the three images
\begin{align}
 u\mapsto x,\qquad u\mapsto y,\qquad y\mapsto x .
\end{align}
Each excludes at most one site, since flips at different sites give different images of a fixed configuration.
We can therefore choose $j$ among the last four sites so that
\begin{align}
 |(F^\dagger AF)_{uy}|=|A_{F(u),F(y)}|\in\{0,1\}.
\end{align}
Applying the reverse triangle inequality to the $(u,y)$ entry gives
\begin{align}
 \|[A,F]\|=\|F^\dagger AF-A\| \ge\min\{h,1-h\}=h .
 \label{eq:rgap-commutator}
\end{align}

\emph{An upper bound from locality.}
In physical coordinates let $\widehat A=WAW^\dagger=\widetilde\tau_i^x$
and $\widehat F=WFW^\dagger=\tau_j^x$. Set $r=\lfloor L/4\rfloor$ and take
best approximants $A_r,F_r$ on $B_r(i),B_r(j)$, respectively.
The centers are at least $L-5$ sites apart, so $[A_r,F_r]=0$ for
all sufficiently large $L$. Also $\|A_r\|\le2$ since the zero
approximant has error one.

Let $M_L$ be the largest of the six relevant prefactors and $\nu$ the slower of the two spatial decay rates,
\begin{align}
 M_L=\max\{\widetilde C_1,\widetilde C_2,C_{L-3},C_{L-2},C_{L-1},C_L\}, \qquad \nu=\min\{1/\xi,1/\widetilde\xi\}.
\end{align}
Both errors are at most $M_L e^{-\nu r}$. Expand the commutator as
$[\widehat A-A_r,\widehat F]+[A_r,\widehat F-F_r]$ and use
Eq.~\eqref{eq:rgap-commutator} to obtain
\begin{align}
 h&\le\|[\widehat A,\widehat F]\| \le2\|\widehat A-A_r\|+4\|\widehat F-F_r\| \le6M_L e^{-\nu r}.
\end{align}

\emph{Recovering the gap probability.}
With the perturbation family and both decay lengths fixed, choose
$0<b<\nu/4$. On $\{\Delta_L<\eta_L e^{bL}\}$,
Eq.~\eqref{eq:rgap-rotation} gives $h\ge e^{-bL}/2$. It follows that
\begin{align}
 M_L\ge \tfrac1{12}e^{\nu r-bL},\qquad \log(1+M_L)\ge(\nu/4-b)L-\nu-\log12 .
\end{align}
For sufficiently large $L$ this last expression exceeds $u_L=(\nu/4-b)L/2$.

Although $i,j$ depend on the disorder, the six candidate sites
are fixed. A union bound using Eq.~\eqref{eq:rgap-locality}
in both bases gives
\begin{align}
 \P\{\Delta_L<\eta_L e^{bL}\} \le\P\{\log(1+M_L)>u_L\} \le(2\widetilde K_k+4K_k)u_L^{-k}.
\end{align}
Since $u_L$ is proportional to $L$, this proves Eq.~\eqref{eq:rgap-criterion} after increasing the constant for finitely many small lengths.
At order $\infty$ the two decay lengths, and hence $\nu$ and $b$,
are common to all finite orders. This proves Theorem~\ref{thm:main-robust}.

\subsection{Scope of the criterion}

\subsubsection{Why the strict margin matters}

Take a Hamiltonian diagonal in the product basis with energies
$j d_L$, $1\le j\le 2^L$, where $d_L>0$. The spins are strictly
local for $U=I$ and the minimum spacing is $d_L$.
For $d_L=2e^{-aL}$ the gap test at $s=a$ passes at every length.
Yet $\Delta_L/e^{-aL}=2<e^{bL}$ for all sufficiently large $L$
at any fixed $b>0$, so Eq.~\eqref{eq:rgap-criterion} fails at every
positive order. For $d_L=e^{-L^2/2}$ the family is robust at every
order for $\eta_L=e^{-L^2}$ and fails robustness at every fixed
exponential scale.

\subsubsection{The pinned mixed-field Ising model}

To prove Corollary~\ref{thm:intro-robust-mfim}, take $H_L=H_L^+(\gamma)$
on $I_{0,L}$. Under the hypotheses of Theorem~\ref{thm:intro-bounded},
$\mathrm{LLA}_k(s)$ gives $L_k$-LIOM for $0<k\le\infty$. For $k=\infty$
the same diagonalizers, decay length and prefactors work at every
finite order.

Fix any $a>s$ and set $\eta_L=e^{-aL}$ and $b=a-s>0$.
Take $q=k$ for finite $k$ and any finite $q>0$ for $k=\infty$.
Write $K_q^{\mathrm{gap}}$ and $n_0(q)$ for the constants at order $q$
in Definition~\ref{def:intro-lla}. Since $F_+$ includes offset zero,
\begin{align}
 \P\{\Delta_L<\eta_L e^{bL}\} =\P\{\Delta_{0,L}<e^{-sL}\} \le F_+(L,e^{-sL})\le K_q^{\mathrm{gap}} L^{-q} \qquad(L\ge n_0(q)).
\end{align}
Since $L^{-q}\le 2^q(1+L)^{-q}$, increasing the constant for the
remaining lengths gives Eq.~\eqref{eq:rgap-criterion}. The same $b$
works at every required order, so the pinned MFIM satisfies
$RL_k$-LIOM$(a)$ for every $a>s$ without assuming stationarity.

Conversely, if the gap law is independent of the offset, then
$RL_k$-LIOM$(a)$ implies $\mathrm{LLA}_k(t)$ for some $0<t<a$
by Eq.~\eqref{eq:rgap-criterion} and the definition of $F_+$.

\subsubsection{General matrices}

The argument also applies to measurable Hermitian matrices $H_L$ of arbitrary finite size $N=N_L\ge2$.
Let $W$ map the standard basis of $\C^N$ to an orthonormal eigenbasis
of $H_L$. Replace the sites by a finite nonempty index set $\mathcal I_L$.
For each $i\in\mathcal I_L$ fix a nonempty collection $\mathcal S_i$
of matrices of norm at most one. For integers $r\ge0$ take linear
subspaces $\mathcal A_{i,r}\subseteq M_N(\C)$ with
$\mathcal A_{i,r}=M_N(\C)$ for $r\ge L$. Use the same locality
and robustness bounds with
\begin{align}
 T_{L,i}(r)=\sup_{S\in\mathcal S_i}\inf_{B\in\mathcal A_{i,r}}\|WSW^\dagger-B\|.
\end{align}
The proof of sufficiency still applies, since the estimate on the change of $WSW^\dagger$ is uniform over $\|S\|\le1$.

For necessity, at each sufficiently large $L$ choose in advance
six permutation matrices from the collections $\mathcal S_i$,
retaining the index of each choice. Designate two as left and four
as right. For each label, the permutations on a given side must send
it to distinct labels different from itself. Fix $0<\rho<1$ and set
$r=\lfloor\rho L\rfloor$. Assume every matrix in each chosen left
subspace commutes with every matrix in each chosen right subspace.
The same argument gives Eq.~\eqref{eq:rgap-criterion} for every
$0<b<\rho\nu$, where $\nu$ is the smaller of the two decay rates.

One may also replace the distance from $O=WSW^\dagger$ to $\mathcal A_{i,r}$ by $\|O-P_{i,r}(O)\|$.
Here $P_{i,r}:M_N(\C)\to M_N(\C)$ is linear, satisfies $\|P_{i,r}(O)\|\le\|O\|$ for all $O$, and is the identity for $r\ge L$.
For necessity impose the same commutation condition on the ranges of the maps.
The error is then $2$-Lipschitz in $O$ and at most two for $\|O\|\le1$, changing only numerical constants.

\section{Numerical results on Imbrie's model}\label{sec:numerics}
In this section, we perform a numerical study of the MFIM.
Under the assumption of limited level attraction, we have formalized, in Lean, proofs of MBL for the MFIM at sufficiently weak transverse field values. 
The disorder in the bonds is necessary for the proof to work. 
As noted by the original proof of MBL by Imbrie, restricting to constant interactions may require additional assumptions beyond LLA \cite{imbrie_many-body_2016}. 
This suggests that additional disorder in the bonds may play an important role in localizing a many-body system.
While the MFIM, with disorder in \emph{both} the onsite fields and the bonds has been numerically tackled in the literature~\cite{abanin_distinguishing_2021, biroli_large-deviation_2024,peto2025Random,scardicchio2026Rare,padhan2026Broad}, the distinction between uniform and disordered bonds has not been carefully examined.
Furthermore, a pressing issue in the numerical study of MBL is the presence of strange finite-sized effects, which have been attributed to the presence of many-body resonances \cite{morningstar_avalanches_2022,laflorencie_cat_2025, biroli_large-deviation_2024, jiang_charge_2026}.
We are interested in probing the extent of these same finite-sized effects in the MFIM with both disordered bonds and onsite fields.

In this section, we consider the unpinned one-dimensional spin chain of $L$ sites with open boundary conditions and Hamiltonian
\begin{align} \label{eq:H_L_MFIM}
    \hat H = \gamma \sum_{i=1}^{L} g_i X_i + \sum_{i=1}^{L} h_i Z_i + \sum_{i=1}^{L-1} J_i Z_i Z_{i+1}
\end{align}
 Here, $h_i, g_i, J_i$ are independent random variables distributed according to 
 \begin{equation}
         g_i\sim \mathrm{Unif}\left[\frac{9}{11}, 1\right], \quad h_i\sim\mathrm{Unif}[-0.5, 0.5],\quad J_i\sim \mathrm{Unif}[0.4, 0.6].
 \end{equation}
Importantly, for these disorder distributions, our localization result extends to the unpinned chain at sufficiently small $\gamma>0$, provided that LLA holds.

In the following sections, we show that, as one increases $\gamma$,  we find numerical evidence for a localization-delocalization transition. 
Moreover, despite the existence of a rigorously established localized regime under LLA, the system continues to show strong finite-size effects, similar to those observed in the XXZ model~\cite{oganesyan_localization_2007, znidaric_many-body_2008}. 
This highlights the inherent challenges of numerically studying many-body localization.

\subsection{Level spacing statistics}
 A standard probe of ergodicity breaking is the mean adjacent-gap ratio $\bar r$ \cite{oganesyan_localization_2007}. 
 For a given disorder realization, let $E_n$ denote the energy eigenvalues in ascending order and $\delta_n=E_n-E_{n-1}$ the spacing between consecutive energy levels. The adjacent-gap ratio is defined as
\begin{align}
    r_n = \frac{\min{(\delta_{n}, \delta_{n-1})}}{\max{(\delta_{n}, \delta_{n-1})}}~.
\end{align}
We obtain $ \bar r$ by averaging $r_n$ over a system size dependent number of eigenstates within an energy window centered at the middle of the spectrum\footnote{Specifically, we take 8 states for $L=6$, 32 states for $L=8$, 75 states for $L=10$, 125 states for $L=12$, and 190 states for both $L=14$ and $L=16$.} and subsequently over disorder realizations.
This ratio is a detector of level statistics: For an ergodic Hamiltonian with Wigner-Dyson level statistics, $\bar r\approx 0.5307$. 
On the other hand, for a Hamiltonian with extensively many conserved quantities and thus Poisson level statistics, $ \bar r\approx 0.3863$.
The averaged gap ratio is thus a common numerical probe of the localization-delocalization transition.

\begin{figure*}[t]
    \centering
    \includegraphics[width=\linewidth]{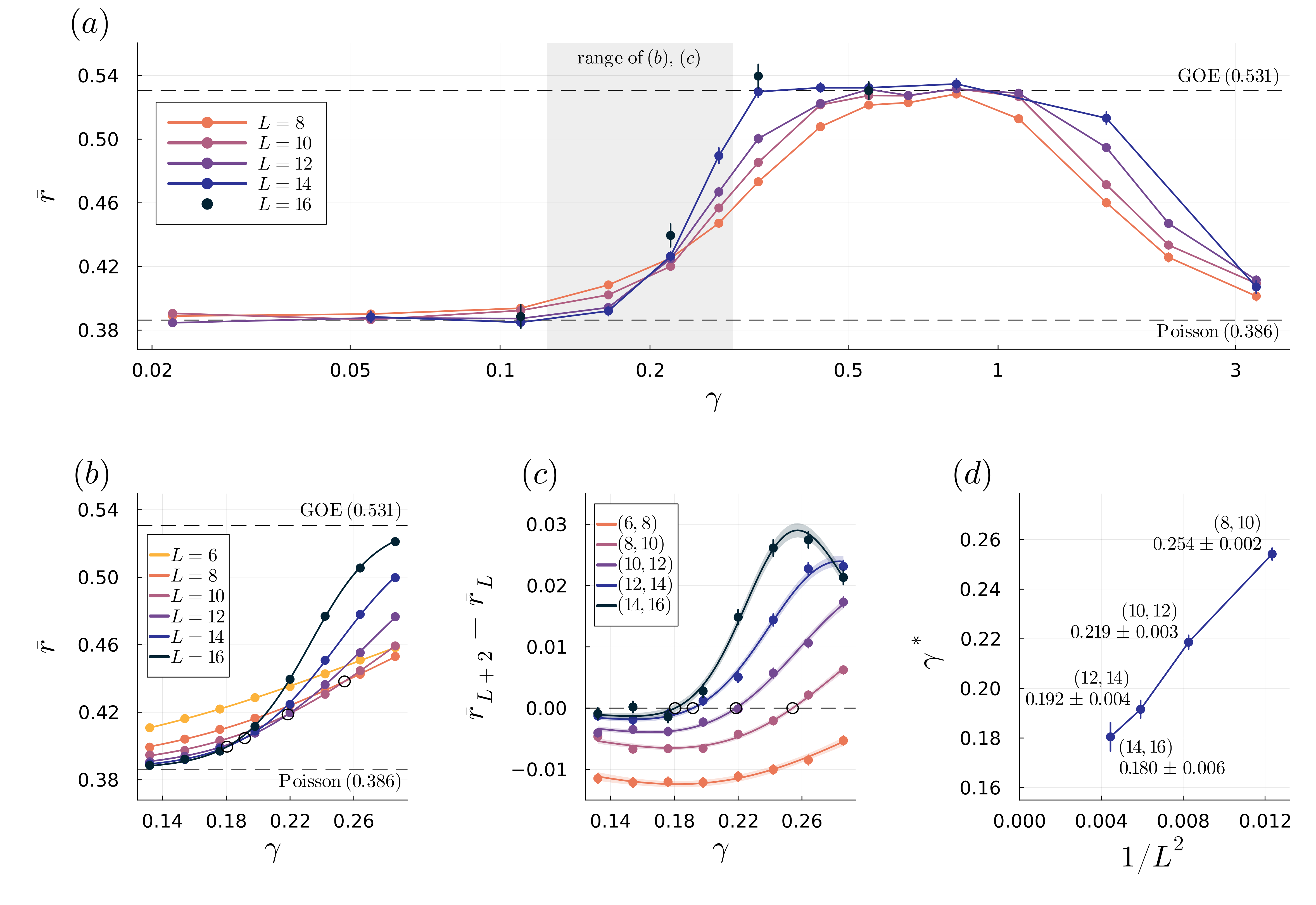}
    \caption{\textbf{Level spacing statistics.} (a) Mean gap ratio $\bar r$ as function of the transverse field strength $\gamma$ for various system sizes $L$, represented by different colored curves. Dashed lines indicate the $r$-value corresponding to Poisson and Wigner-Dyson statistics. (b) A zoomed in verison of (a) with more disorder realizations, showing the crossing points of the curves in unfilled circles. (c) Difference of mean gap ratios $\bar r$ between consecutive system sizes as a function of $\gamma$. For a pair of consecutive system sizes, the crossing is extracted at the value for which $\bar r_{L+2}-\bar  r_L=0$. Solid lines are differences between fits of the form
$\bar r_L(\gamma) = r_{\mathrm{P}} + (r_{\mathrm{GOE}} - r_{\mathrm{P}})/(1 + e^{-q_L(\gamma)})$,
where $q_L$ is a second-order polynomial in $\gamma$ fitted separately for each $L$,
$r_{\mathrm{P}} \approx 0.386$ and $r_{\mathrm{GOE}} \approx 0.531$.
Shaded bands show one standard deviation, from bootstrap resampling of the disorder realizations. (d) Dependence of the crossing point $\gamma^*_L$ with system size. Data in (a) have been obtained by averaging over $800$, $400$, $200$, $48$ and $14$ disorder
realizations, and approximately $32$, $64$, $120$, $185$ and $185$ eigenstates in the middle of the
spectrum, for $L = 8, 10, 12, 14$ and $16$, respectively. Data in (b)--(d) have been obtained by
averaging over $40{,}000$, $18{,}000$, $7{,}200$, $3{,}250$, $2{,}000$ and $1{,}000$ disorder
realizations, and approximately $8$, $32$, $75$, $125$, $190$ and $190$ eigenstates in the middle of
the spectrum, for $L = 6, 8, 10, 12, 14$ and $16$, respectively. 
    }
\label{fig:level_spacing_statistics}
\end{figure*}

Figure~\ref{fig:level_spacing_statistics}(a) shows the averaged gap ratio $\bar r$ over different disorder realizations as a function of the tuning parameter $\gamma$ and for various system sizes $L\in [6,16]\cap 2\mathbb{Z}$. 
For $\gamma \lessapprox 0.12$ we find $\bar r \approx 0.39$, consistent with Poisson level statistics, while for $\gamma \in (0.3,1)$ the gap ratio becomes $\bar r \approx 0.53$ for $L=16$.
Hence, we find numerical evidence of a localization-delocalization transition for intermediate values of $\gamma$. To characterize this transition and quantify its finite-size effects, we look at the crossing of $\\bar r$ between consecutive system sizes in Fig.~\ref{fig:level_spacing_statistics}(b). For two consecutive system sizes, the crossing point $\gamma^*_L$ corresponds to the value of $\gamma$ (obtained from a polynomial extrapolation of the data) where $\bar r_{L+2}- \bar r_L=0$. Figure~\ref{fig:level_spacing_statistics}(c) shows that $\gamma^*_L$ decreases consistently with system size, although we do not attempt to extrapolate its thermodynamic limit, defering that analysis to future numerical work.
Nonetheless, beyond identifying the transition point, our result show that even in for a model where MBL can be rigorously established (though further assuming LLA), strong finite-size effects are observed as in previous works~\cite{panda_can_2020,abanin_distinguishing_2021}.
In the following section, we explore the presence of many-body resonances as a possible cause for this drift.

\subsection{Energy transport capacity and many-body resonances}

It is known that a key player in the (slow) drift of the critical point arises from the growing probability of larger and larger many-body resonances (MBRs). 
Various numerical methods have been introduced to detect them \cite{morningstar_avalanches_2022, laflorencie_cat_2025,vanoni_resonance_2026, jiang_charge_2026}. 
One quantity recently introduced to probe the presence of MBRs in systems with global charge conservation is the charge transport capacity (CTC)~\cite{jiang_quasiconservation_2025}. This provides an absolute upper bound on the maximal charge transport that can occur on the left side of the lattice, over all possible times and initial conditions.
Since the MFIM model lacks such a $U(1)$ symmetry, we introduce here the \emph{energy transport capacity} (ETC), which is an energy analog of the CTC (we note that a similar quantity was considered in Ref. \cite{deroeck2025absencenormalheatconduction} to establish abnormal heat conductivity in strongly disordered spin chains, though the quantity has not been studied numerically in detail).

Consider a general local Hamiltonian $\hat H =\sum_r h_{r}$, where $h_r$ are Pauli strings on support $r$. To define energy transport, we split the chain across the bond between sites $i_0$ and $i_0+1$. 
The locality of the Hamiltonian allows us to split the Hamiltonian into left and right parts, relative to $i_0$, such that $\hat H = \hat H_R+\hat H_L$.
Here, $\hat H_L=\sum_{r:\min(r)\leq i_0} h_r$ and $\hat H_R= \sum_{r:\min(r)> i_0} h_r$.
We diagonalize $\hat H= \sum_m E_m |m\rangle \langle m |$ and then define the energy transport capacity (ETC) operator via
\begin{align}
\hat M_E\equiv\hat H_R - [\hat H_R]_{\text{diag}}~,
\end{align}
where $[\hat H]_{\text{diag}}=\sum_m \langle m |\hat H_R|m\rangle |m\rangle \langle m |$. 
The energy transport capacity  $\Lambda(\hat M_E)$ is then defined as the difference between the largest and the smallest eigenvalues of the ETC transport operator $\Lambda(\hat M_E)\equiv \lambda_{\text{max}}(\hat M_E)-\lambda_{\text{min}}(\hat M_E)$.

The operational meaning of $\Lambda(\hat M_E)$ is that it is an upper bound on the integrated energy current $ \hat J_E=i[\hat H_L, \hat H_R] = d \hat M_E /dt$ up to any time $t$ and for \emph{any} initial condition:
\begin{equation}
\left| \int_0^t ds\, \langle \hat J_E(s)\rangle  \right| =\left| \langle \hat M_E(t) \rangle - \langle \hat M_E(0) \rangle\right| \leq \Lambda(\hat M_E). 
\end{equation}
A physical argument show that for localized models with sufficiently localized LIOMs (in particular $L_\infty$LIOM rigorously proved for MFIM under LLA), $\Lambda_E\sim O(1)$ in the thermodynamic limit at all times.
Since $\hat H_R$ is an operator with support only to the right of the lattice, it can be expressed in terms of LIOMs which have significant weight on the right of the lattice.
The diagonal part of $\hat H_R$, then, involves LIOMs whose support is further away from the cut $i_0$, and so $\hat H_R-[\hat H_R]_{\text{diag}}$ must be an operator which is quasilocal around $i_0$.
The ETC is then an upper bound on the operator norm of this quantity which is quasilocal around $i_0$, and hence should be $O(1)$. On the other hand, one would expect $\Lambda_E\sim O(L)$ for an ergodic system.
Indeed, in the Anderson model, where one can prove localization rigorously, the disorder averaged $\Lambda(\hat M_E)$ is $O(1)$ (see Fig.~\ref{fig:energy_ctc_anderson} in Appendix~\ref{app:anderson}).

\begin{figure*}[t]
    \centering
    \includegraphics[width=\linewidth]{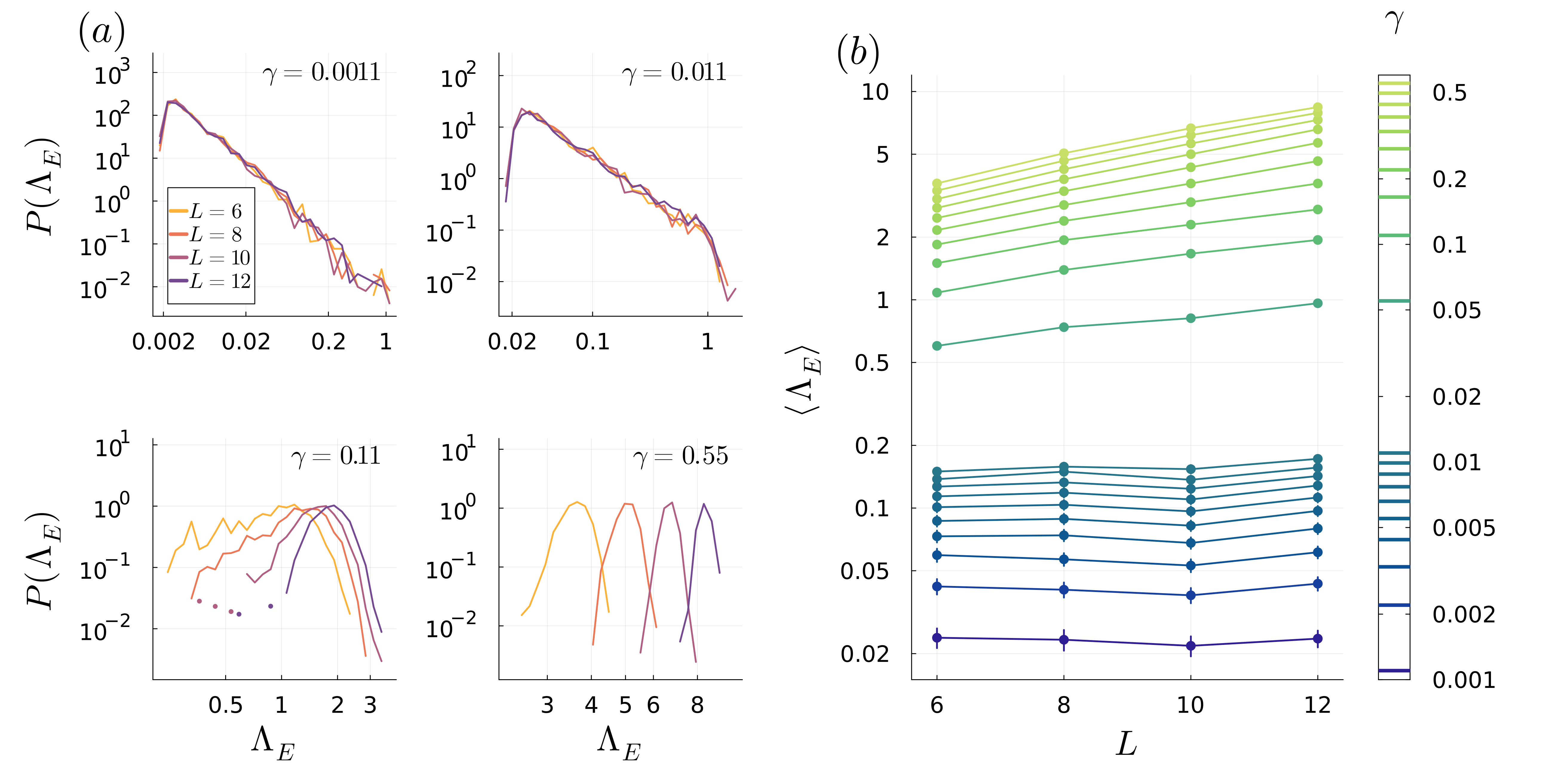}
    \caption{Calculations of the energy transport capacity in the MFIM model.
    Here, smaller values of $\gamma$ trend towards stronger localization.
    (a) The probability distributions of $\Lambda_E$, $P(\Lambda_E)$. Each panel represents a different disorder strength $\gamma$. 
    (b) The disorder-averaged CTC as a function of $L$. Each colored curve represents a different disorder strength $\gamma$. 
    }
\label{fig:energy_ctc_imbrie}
\end{figure*}

We now provide numerical data for the ETC in the MFIM in Fig.~\ref{fig:energy_ctc_imbrie}. At large values of $\gamma$, the ETC appears to increase linearly with system size, consistent with the expectation that, in models which obey ETH, the energy transport should be extensive in the system size. 
Interestingly, the disorder-averaged ETC even at very small values of $\gamma\approx 0.001$ appears to consistently increase between the largest system sizes we were able to reach, $L=10$ and $L=12$, showing no signs of saturation even at extremely small $\gamma$.
On the other hand, in the regime of small $\gamma$, the distributions of the ETC appear to exponentially decay for large values of $\Lambda_E$, with no signs of anomalous peaks that suggest the presence of many-body resonances.
This is qualitatively similar to those of the noninteracting Anderson model.
One possibility is that, in the MFIM, the system sizes are far too small for many-body resonances to be clearly distinguished from the energy transport alone. 
However, the consistent increase of $\Lambda_E$ with $L$, in a manner seemingly independent of $\gamma$ at very small $\gamma$, suggests that the finite-sized effects suffer from similar  as in the XXZ chain (i.e. difficult to converge at finite system sizes even for very small $\gamma$). 

\section{Summary and Outlook}\label{sec:outlook}

In this work, we presented Lean formalizations of proofs of MBL under the assumption of LLA, in three relevant spin chains: the disordered MFIM, the XXZ model, and the XYZ model. While the core structure of the MFIM proof was already present in Ref.~\cite{imbrie_many-body_2016}, its human verification for the past decade and even by LLMs has presented a substantial challenge. By formalizing the result in Lean, we reduced the uncertainty in the truth of the theorem to simply checking the Lean definitions and theorem statements in App.~\ref{app:leanlean} and compiling the accompanying Lean files. 

Additionally, we reevaluated the role of the limited level attraction assumption. By considering a weak link MFIM, we prove an unconditional proof, without requiring an LLA assumption, of MBL in an iid interacting spin chain. For such a heavy-tailed weak bond distribution, we provided a simple multiscale block diagonalization scheme that leads to a complete set of exponentially decaying LIOMs.

Moreover, by studying the implication structure of these conditions, we discovered a sharp if and only if condition, linking the limited level attraction assumption to robustness of many-body localization phenomena. Given the proof of MBL up to \linftyliom~, the robust equivalence constitutes a directly verifiable prediction of LLA, and allowed us to construct non-trivial counter-examples. The definitions of localization alone do not guarantee this stability, which suggests that LLA may be stronger than what MBL requires.

The most important remaining question for future rigorous results in MBL is to achieve an unconditional proof of MBL without LLA, in the models highlighted in this work.
One important direction, motivated by the discussion above, is to establish weaker conditions on level spacing and other operator statistics.

Another interesting future direction lies in numerical studies of MBL. In the course of this verification, we notably found that we were not able to establish any $L_k$-LIOM condition for the XXZ model with uniform bonds while this was possible for its random-bond counterpart.
Given the extensive work on the XXZ model with only disorder in the onsite fields and not the bonds, this suggests an interesting possibility whereby both the failure to verify MBL in models with uniform bonds\cite{suntajs_quantum_2020,suntajs_ergodicity_2020,sels_dynamical_2021} and the proof of MBL in our models can coexist.

\section*{Data and code availability}
The Lean~4 formalization, including the proofs, is archived on Zenodo at
\href{https://doi.org/10.5281/zenodo.25610129}{doi.org/10.5281/zenodo.25610129}.
A preliminary version is available at
\href{https://github.com/sonnerm/imbrie}{github.com/sonnerm/imbrie}.

Appendices~\ref{app:leanlean}--\ref{app:Imbrie} reproduce four files from the archive.
\hyperref[app:leanlean]{\texttt{ImbrieStatement\_short.lean}} states the localization
result for uniform disorder. \hyperref[app:leandef]{\texttt{Definitions.lean}} and
\hyperref[app:leanprop]{\texttt{Propositions.lean}} give the definitions and
statements from Sec.~\ref{sec:introduction}.
\hyperref[app:Imbrie]{\texttt{ImbrieRepair.lean}} records the estimates used
in the corrections to Imbrie's argument.

\begin{acknowledgments}
We thank Christopher Baldwin, Vir Bulchandani, Ionut-Dragos Potirniche, Ivan Khaymovich, Nicolas Laflorencie, Olexei Motrunich, Joaquin Rodriguez-Nieva, and Ruben Verresen for insightful discussions.

Work by D. S. B. and J. E. Moore was supported by the Low-Energy AI-Informed Phase Transitions (UC-LEAP) project as part of the University of California AI Science at Scale initiative.
A.V.G.~was supported in part by the DoE ASCR Quantum Testbed Pathfinder program (award No.~DE-SC0024220), NSF RQS (award No.~2553574), NSF STAQ program, and NQVL:QSTD:Design:FTL. A.V.G.~also acknowledges support from the U.S.~Department of Energy, Office of Science, National Quantum Information Science Research Centers, Quantum Systems Accelerator (award No.~DE-SCL0000121) and from the U.S.~Department of Energy, Office of Science, Accelerated Research in Quantum Computing, Fundamental Algorithmic Research toward Quantum Utility (FAR-Qu). 
J.K.J. is supported by the U.S. Department of Energy, Office of Science, Office of Advanced Scientific Computing Research, Department of Energy Computational Science Graduate Fellowship under Award Number(s) DE-SC0025528. 
W.L. was supported in part by NSF grant DMS-2246031 and by the 2026--2027 AMS Centennial Fellowship.
PS acknowledges the support of the Grant RYC2024-049169-I funded by MICIU/AEI/10.13039/501100011033 and by the ESF+.
L.S.~was supported by the NRC Research Associateship Program at the National Institute of Standards and Technology (NIST). 
M.S.~was supported by the Swiss National Science Foundation (SNSF) through a Postdoc.Mobility fellowship (Grant No. P500PT\_225372).
Part of this work was conducted while M.F.~was a research fellow and W.L.~ was a visiting scientist at the Simons Institute for the Theory of Computing.

This project used GPT-6/6.3 Astra, Fable 5.2, Opus 5.5, and Gemini 4 Neon for assisting with developing theory and proofs, carrying out Lean formalization, and drafting parts of the manuscript.
GPT use was supported in part by a grant of access to OpenAI models through the ChatGPT for Academic Researchers program.

\end{acknowledgments}

\vspace{2mm}
\textit{Note added}: During the final preparation of this manuscript, we learned of an independent related work Ref.~\cite{deroeck2026proof}.

\bibliography{mbl,references}
\appendix
\begingroup
\definecolor{leancomment}{RGB}{58,99,82}
\newcommand{\leanback}[2]{%
  \label{lean:#2}\hyperref[#2]{#1~\ref*{#2}}}
\newcommand{\leanheading}[2]{%
  \Needspace{13\baselineskip}\medskip
  \phantomsection\noindent
  \pdfbookmark[2]{#1}{lean.\thesection.\leanlinenumber}%
  {\normalfont\small\textbf{#1}\hfill #2}\par\nobreak\smallskip}

\makeatletter
\ExplSyntaxOn
\prop_new:N \g_lean_headings_prop
\int_new:N \l_lean_line_int
\bool_new:N \l_lean_comment_bool
\cs_new:Npn \leanlinenumber { \int_use:N \l_lean_line_int }
\NewDocumentCommand{\leanat}{o m m}
  {
    \IfNoValueTF{#1}
      {\prop_gput:Nnn \g_lean_headings_prop {#2} {\leanheading{#2}{#3}}}
      {\prop_gput:Nnn \g_lean_headings_prop {#1} {\leanheading{#2}{#3}}}
  }
\cs_new_protected:Npn \lean_print:n #1
  {
    \ifPDFTeX
      \str_set_convert:Nnnn \l_tmpa_str {#1} {utf8} {utf16be/hex}
    \else
      \str_set_convert:Nnnn \l_tmpa_str {#1} {} {utf16be/hex}
    \fi
    \noindent
    \BeginAccSupp{method=hex,unicode,ActualText=\l_tmpa_str}
    \makebox[20pt][r]{\normalfont\sffamily\scriptsize\color{gray}
      \leanlinenumber \hspace{6pt}}
    \bool_if:NTF \l_lean_comment_bool {\textcolor{leancomment}{#1}} {#1}
    \EndAccSupp{}\par
  }
\cs_new_protected:Npn \lean_line:n #1
  {
    \int_incr:N \l_lean_line_int
    \tl_if_empty:nTF {#1}
      { 
        \vskip .5\baselineskip
        \bool_if:NF \l_lean_comment_bool {\vfil\penalty-100\vfilneg}
      }
      {
        \prop_map_inline:Nn \g_lean_headings_prop
          {
            \str_if_in:nnT {#1} {##1}
              { \prop_gremove:Nn \g_lean_headings_prop {##1} ##2 \prop_map_break: }
          }
        \str_if_in:nnT {#1} {/-} {\bool_set_true:N \l_lean_comment_bool}
        \lean_print:n {#1}
        \str_if_in:nnT {#1} {-/} {\bool_set_false:N \l_lean_comment_bool}
      }
  }
\newcommand{\leanfile}[1]
  {
    \group_begin:
      \footnotesize
      \cs_set_protected:Npn \verbatim@processline
        { \exp_args:No \lean_line:n {\the\verbatim@line} }
      \IfFileExists{#1}
        {\verbatiminput{#1}}
        {\PackageError{lean-appendix}{Missing~Lean~source~file~#1}
          {Upload~#1~alongside~the~main~TeX~file.}}
    \group_end:
    \prop_map_inline:Nn \g_lean_headings_prop
      { \PackageWarning{lean-appendix}{Missing~heading~in~#1:~##1} }
    \prop_gclear:N \g_lean_headings_prop
  }
\ExplSyntaxOff
\makeatother

\NewDocumentCommand{\leannamed}{O{\nameref*{#4}} m m m O{}}{%
  \leanat[#2]{\texorpdfstring{\nameref*{#4}}{#1}}{\leanback{#3}{#4}#5}}

\newcommand{\leanpart}[3]{\leanat[#1]{#2}{\texttt{#3}}}

\clearpage
\section{Lean statement of Imbrie's theorem}\label{app:leanlean}
\texttt{ImbrieStatement\_short.lean} states the localization result for
the pinned Ising chain with uniform disorder. It imports only Mathlib.
In this appendix and Appendix~\ref{app:Imbrie}, the names on the right
identify the main Lean declarations in each subsection.
\begin{rmk}
    Notice the character $\sqcap$ is not a product, rather an infimum over the target index, e. g. $\inf_{n\in\N}$. 
\end{rmk}
\begin{rmk}
    The limited level attraction defined below is for the headline formalization of Imbrie's original thoerem, but
\end{rmk}

\leanpart{Spin-1/2 chain and Pauli operators}{Spin chains and Pauli operators}{pauli}
\leanpart{Independent uniform disorder}{Independent uniform disorder}{uniformDraw}
\leanpart{Hamiltonian and Limited Level Attraction}{Imbrie's Hamiltonian with pinned boundaries}{imbrieChain}
\leanpart{for a translated spin-chain family}{Limited level attraction on translated intervals}{LLA}
\leanpart{Local integrals of motion (LIOM)}{Local integrals of motion and localization bounds}{LIOMWitness}
\leanpart{exponential spatial localization with all-order}{Exponential localization with logarithmic moments of all orders}{islmLIOM}
\leanpart{quasi-polynomial spatial localization}{Quasi-polynomial localization}{isQLIOM}
\leanpart{5. Imbrie's theorem}{Imbrie's localization theorem}{imbrieStatement}
\leanfile{ImbrieStatement_short.lean}

\clearpage
\section{Lean definitions}\label{app:leandef}
\texttt{Definitions.lean} gives the definitions used in Sec.~\ref{sec:introduction}.
In this appendix and the next, the line numbers follow the source files.
The linked headings use the numbering of the main text, which can differ
from the numbering in the Lean comments.

\leannamed{Hamiltonian families}{Definition}{def:famH}
\leannamed{Dressed spins}{Definition}{def:iom}
\leannamed{Spatial tails}{Definition}{def:spatial-tail}
\leannamed[(f,g)-LIOM localization]{Full and profile localization}{Definition}{def:fgliom}
\leannamed{The tail vanishes}{Definition}{def:intro-bounded-lioms}
\leannamed[L\string_k-LIOM, \linftyliom, PLIOM, QLIOM, and WLIOM]{Localization classes}{Definition}{def:hierarchy}
\leannamed{Local memory}{Definition}{def:intro-memory}
\leanat[Clustering in eigenstates]{Eigenbases and local Pauli products}{Definition~\ref{def:intro-cluster}}
\leannamed{Criterion (vi). One exponential threshold}{Definition}{def:intro-cluster}
\leannamed{Entanglement entropy}{Definition}{def:intro-entropy}
\leannamed{Eigenstate area law}{Definition}{def:intro-area}
\leannamed{Bounded energy transport}{Definition}{def:intro-current}
\leannamed{Logarithmic light cone}{Definition}{def:intro-cone}
\leannamed{Entanglement growth}{Definition}{def:intro-growth}
\leanat[Spin measurements]{Measurement probabilities and scores}{Definition~\ref{def:bpp}}
\leanat{Polynomial time and binary encodings}{Definition~\ref{def:bpp}}
\leannamed{The promise problem}{Definition}{def:bpp}
\leannamed[Spin chain of range at most R]{Finite-range spin chains}{Definition}{def:intro-general-range}
\leanat{Boundary conditions and Ising energies}{Eqs.~\eqref{eq:intro-diagonal} and~\eqref{eq:intro-plus}}
\leannamed{Mixed-field Ising model}{Definition}{def:intro-mfim}
\leannamed{open scoped Topology in}{Remark}{rmk:weak-bond-mfim}
\leannamed{XXZ chain with bond disorder}{Definition}{def:intro-xxz}
\leannamed{XYZ chain with on-site fields}{Definition}{def:intro-xyz}
\leanat{MFIM and XXZ as special cases of XYZ}{Definition~\ref{def:intro-xyz}}
\leannamed{Minimum spacing and gap probabilities}{Definition}{def:intro-gap}
\leannamed{Limited level attraction}{Definition}{def:intro-lla}
\leanat{The LLA hierarchy}{Definition~\ref{def:intro-lla}}
\leanat[Imbrie (5.8)]{Imbrie's weaker spacing assumption and full LLA}{Eqs.~\eqref{eq:hierarchy-weak-lla} and~\eqref{eq:intro-lla}}
\leannamed{Robust localization}{Definition}{def:intro-robust}
\leanat[A fixed bounded interaction]{Bounded interactions and their restrictions}{Definition~\ref{def:intro-extensions}}
\leannamed{open Filter Topology in}{Definition}{def:intro-extensions}
\leanat{Uniform disorder and pinned chains}{Definitions~\ref{def:intro-mfim} and~\ref{def:intro-xxz}}
\leanfile{Definitions.lean}

\clearpage
\section{Lean propositions}\label{app:leanprop}
\texttt{Propositions.lean} states the results as propositions in Lean.
The corresponding proofs have the same names in the namespace
\texttt{ImbriePropositions.Check}. The bounds on $k$ in the headings
refer to the $L_k$-LIOM hypothesis in Sec.~\ref{subsec:localization}.

\newcommand{\leanorder}[1]{\texorpdfstring{$k>#1$}{k > #1}}
\leanat[Local memory]{Local memory for \leanorder{0}}{\leanback{Proposition}{prop:ib-memory}}
\leanat[Criteria (vi) and (vii)]{Clustering bounds for \leanorder{1}}{\leanback{Theorem}{thm:ib-cluster}}
\leanat[Entropy sum]{Entropy bound at a cut for \leanorder{0}}{\leanback{Lemma}{lem:ib-entropy}}
\leanat[Eigenstate area law]{Eigenstate area law for \leanorder{1}}{\leanback{Theorem}{thm:ib-area}}
\leanat[Bounded energy transport]{Bounded energy transport for \leanorder{2}}{\leanback{Theorem}{thm:ib-transport}}
\leanat[Logarithmic light cone]{Logarithmic light cone for \leanorder{1}}{\leanback{Theorem}{thm:ib-cone}}
\leanat[Logarithmic entanglement growth]{Logarithmic entanglement growth for \leanorder{2}}{\leanback{Corollary}{cor:ib-growth}}
\leanat[Spin measurements in BPP]{Uniform localization over inputs}{Corollary~\ref{cor:ib-bpp}}
\leanat[The number of distinct readout sites]{Spin measurements in BPP}{\leanback{Corollary}{cor:ib-bpp}}
\leannamed{Without LLA, for all sufficiently large}{Theorem}{thm:main-rare}
\leannamed{The bond law with}{Corollary}{cor:intro-recursive-law}
\leannamed{Only the order-one constants}{Theorem}{thm:intro-dyadic}%
  [ and Theorem~\ref{thm:intro-bounded} at $k=\infty$]
\leanat[Both clustering criteria]{\texorpdfstring{\nameref*{thm:intro-lla-infty}}{Imbrie, Theorem 1.1} --- polarization and clustering}%
  {\leanback{Theorem}{thm:intro-lla-infty}}
\leannamed{Matching orders at}{Theorem}{thm:intro-bounded}%
  [ (\hyperref[lean:thm:intro-dyadic]{$k=\infty$ above})]
\leannamed{Robust localization for the pinned chain}{Corollary}{thm:intro-robust-mfim}
\leannamed{Spin exchange.}{Theorem}{thm:intro-exchange}
\leannamed[Exact LIOMs at range R]{The interval starting at site one}{Theorem}{thm:intro-xyz-upgrade}
\leannamed[Range R without LLA]{The interaction array}{Theorem}{thm:range-window}
\leannamed{The converse for robust MBL}{Theorem}{thm:main-robust}
\leannamed{Centering the uniform Anderson potentials}{Example}{ex:intro-anderson}
\leannamed{Finite chains without LLA}{Proposition}{prop:intro-twenty}
\leanat[Pinned chain at origin zero]{\linftyliom{} and \qliom{} under full LLA}{Eq.~\eqref{eq:intro-lla}}
\leanfile{Propositions.lean}

\clearpage
\section{Lean statements for Imbrie's construction}\label{app:Imbrie}
\texttt{ImbrieRepair.lean} records the finite-volume estimates and corrections
to Imbrie's argument. The references in the code follow Imbrie's original
paper~\cite{imbrie_many-body_2016}.

\leanpart{Basis and transitions}{The pinned Hamiltonian and single-spin flip energies}{chainIdentification, flipEnergy}
\leanpart{The multiscale cutoff satisfies}{Multiscale cutoff, full LLA and block notation}{rgCutoff, fullLLA}
\leanpart{The second step uses connected components}{Resonant blocks at the second step}{secondStep}
\leanpart{section Transitions}{Nonresonance tests and energy differences}{difference}
\leanpart{Replacement for the Jacobian bound}{Block rescaling and resonance probabilities}{rescaling, resonanceProbability}
\leanpart{Rotations and geometry}{The first rotation and its remainder}{firstRotation}
\leanpart{Explicit bound for Imbrie}{Polarization after the first rotation}{firstPolarization}
\leanpart{Exponent for the probability}{Decay rates and polarization in the exact eigenbasis}{exactPolarization}
\leanpart{Correction to Imbrie}{Block collars and the contracted metric}{collarBound, metricComparison}
\leanpart{section Blocks}{Probability of a failed spacing test}{spacingProbability}
\leanpart{Induction, exceptional sets}{Bounds on grouped amplitudes}{groupedAmplitudes}
\leanpart{Each unfrozen eligible transition}{Interaction bounds and a localized eigenbasis}{deterministicEstimates}
\leanpart{Joint failure bound}{Joint failures of resonance and spacing tests}{jointFailures}
\leanpart{A selected block of scale}{Large blocks and the localization radius}{largeBlocks}
\leanpart{Connected correlations of Pauli words}{Polarization at site zero and clustering}{polarizationAndClustering}
\leanpart{Assumption A2, (5.1)}{Assumption A2 and full LLA}{spacingImplications}
\leanpart{A common length and common measurable prefactors}{Finite-volume localization under A2 and full LLA}{finiteVolumeA2, finiteVolumeLLA}
\leanfile{ImbrieRepair.lean}
\clearpage
\endgroup

\section{Anderson model energy transport capacity}
\label{app:anderson}
\begin{figure*}[t]
    \centering
    \includegraphics[width=\linewidth]{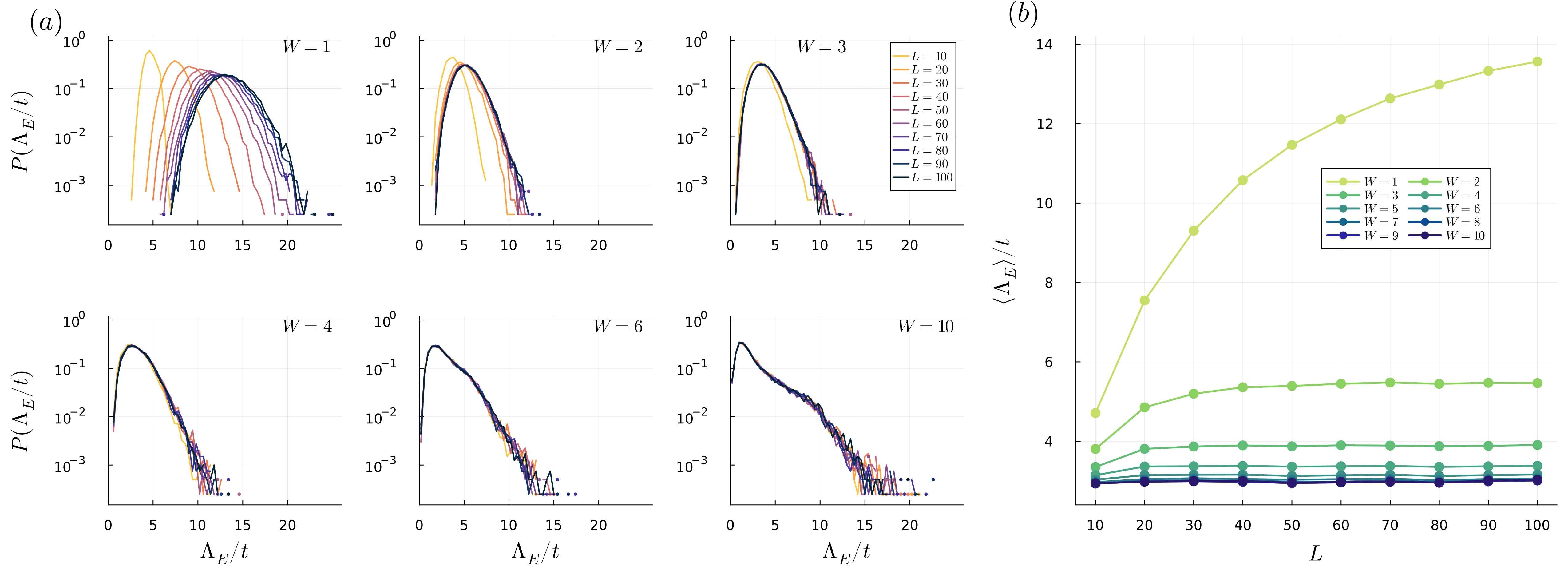}
    \caption{\textbf{The energy transport capacity.} (a) Probability distributions of $\Lambda_E/t$, where $t$ is the hopping parameter, for disorder strength $W$ between $W=1$ and $W=10$.
    Each color represents a different system size, from $L=10$ to $L=100$ in steps of 10. 
    The y-axis is on a log scale to clearly illustrate the presence of exponential tails in $P(\Lambda_E/t)$.
    }
\label{fig:energy_ctc_anderson}
\end{figure*}

In this Appendix, we provide numerical results on the energy transport capacity in the Anderson model:
\begin{align}
    \hat H = -t\sum_{i=1}^L c_i^\dagger c_i + h.c. + \sum_{i=1}^L h_i c^\dagger_i c_i~.
\end{align}
All of the energy eigenstates in this model are known to be localized \cite{anderson_absence_1958}. 
Thus, we expect that the ETC will also be $O(1)$ in the thermodynamic limit.
In Fig.~\ref{fig:energy_ctc_anderson}, we show the analysis of $\Lambda_E$ in the Anderson model, which shows qualitatively similar behavior to the charge transport capacity studied in Ref.~\cite{jiang_charge_2026}. 
The distributions of $\Lambda_E$, over different disorder realizations, show an exponentially decaying weight with $\Lambda_E$, with the distributions appearing to converge at large $L$.
Indeed, the mean of this distribution converges with $L$ as well.
This aligns with the expectation that the energy transport capacity operator should be quasi-local around $i_0$ in a localized model, and provides a reference for the behavior of the ETC in a well-studied system.

\end{document}